\documentclass[a4paper,11pt]{article}

\IfFileExists{lmodern.sty}{\usepackage[T1]{fontenc}\usepackage{lmodern}\usepackage{microtype}}{\usepackage[expansion=false]{microtype}}
\usepackage{amsmath,amsthm,amssymb,amsfonts}
\usepackage{mathtools,mathrsfs}
\usepackage{cite}
\usepackage{enumitem}
\usepackage{needspace}
\usepackage[english]{babel}
\usepackage[hidelinks]{hyperref}

\newcommand{\R}{\mathbb R}
\newcommand{\Sph}{\mathbb S^2}
\newcommand{\Z}{\mathbb Z}
\newcommand{\abs}[1]{\left\lvert#1\right\rvert}
\newcommand{\Sig}{\Sigma}
\newcommand{\XiC}{\Xi}
\newcommand{\Kc}{\mathcal K}
\newcommand{\Ring}{\mathcal R}
\newcommand{\Mcar}{\mathcal M_{\mathrm C}}

\theoremstyle{plain}
\newtheorem{theorem}{Theorem}[section]
\newtheorem{proposition}[theorem]{Proposition}
\newtheorem{lemma}[theorem]{Lemma}
\newtheorem{corollary}[theorem]{Corollary}
\theoremstyle{definition}
\newtheorem{definition}[theorem]{Definition}
\theoremstyle{remark}

\numberwithin{equation}{section}
\setlist[itemize]{leftmargin=2em}
\setlist[enumerate]{leftmargin=2em}
\hypersetup{bookmarksdepth=2}
\hypersetup{
 pdftitle={Continuous inextendibility of charged Kerr-Newman deformations},
 pdfauthor={Bobby Eka Gunara},
 pdfkeywords={continuous inextendibility, Kerr-Newman geometry, timelike and null completeness, conformal deformation, swept volume, ring singularity}
}

\begin{document}

\title{Global $C^0$-inextendibility of charged Kerr-Newman deformations}

\author{Bobby Eka Gunara\thanks{Theoretical Physics Laboratory, Theoretical High Energy Physics Research Division, Faculty of Mathematics and Natural Sciences, Institut Teknologi Bandung, Jl. Ganesha no. 10, Bandung 40132, Indonesia. Email: \texttt{bobby@fi.itb.ac.id}.}}
\date{}
\maketitle

\begin{abstract}
We prove global \(C^0\)-inextendibility for three classes of deformations of full charged rotating Kerr-Newman spacetimes and for their pullbacks to every connected cover. Along a timelike curve converging to a continuous extension endpoint, the four-volume swept out by fixed-endpoint timelike homotopies of late segments tends to zero. At a ring with expanding axial circles, arbitrarily late segments on a timelike path sweep infinite four-volume although the supremum of proper time in the same fixed-endpoint causal classes tends to zero. This separation and global inextendibility persist under a time-periodic change of the axial metric coefficient. We also characterize timelike completeness throughout a class of axially controlled deformations by the divergence of two time integrals.
\end{abstract}

{\small\noindent\textbf{2020 Mathematics Subject Classification.} Primary 53C50, 83C57. Secondary 53C22, 83C15.\par
\par}
\medskip\tableofcontents
\clearpage
\section{Introduction}\label{sec:introduction}

A continuous Lorentzian extension embeds a spacetime isometrically as a proper open subset of a connected manifold of the same dimension. The embedding is $C^1$ and the extended metric is continuous and nondegenerate, including at the added points (Definition~\ref{def:C0-extension}). Ruling out such an extension excludes every extension of higher regularity. Curvature need not be defined at a continuous boundary, and a timelike geodesic can reach a regular missing point in finite proper time. The regularity of the boundary matters for strong cosmic censorship, which concerns extensions of maximal globally hyperbolic developments of generic initial data~\cite[arXiv v2, Section~1]{SbierskiSchwarzschild}. For suitable interior data close to subextremal Kerr, the vacuum development extends continuously across part of the Cauchy horizon~\cite[Theorem~1]{DafermosLuk2025}.

In maximal Schwarzschild spacetime of positive mass, the intrinsic distances on spacelike slices near the singularity contradict the uniform spacelike diameter bound in an extension chart~\cite[arXiv v2, Theorems~4.9-4.11]{SbierskiSchwarzschild}. For warped spacelike ends, a related diameter argument gives global inextendibility of the canonical one-horizon Birmingham-Kottler spacetimes with positive mass, nonpositive cosmological constant and closed connected Einstein fiber~\cite[Theorems~A and~B]{GunaraWarped}.

Proper time gives a different comparison. Future divergence of Lorentzian distance, together with timelike homotopy of all future timelike paths having the same endpoints, excludes a future boundary~\cite[Theorem~2.5]{GallowayLing2017}. In the full positive-mass vacuum Kerr geometries considered in~\cite[Theorems~1.1 and~1.2]{GunaraKerr2026}, global inextendibility holds on every connected cover. At the ring, for each initial point of a timelike approach and every sufficiently late final point, the fixed-endpoint causal homotopy class contains paths of arbitrarily large proper time. This local conclusion survives positive continuous conformal rescaling. Timelike completeness itself precludes a continuous extension of a globally hyperbolic $C^2$ spacetime~\cite[Theorem~1]{GLS2018}. Without global hyperbolicity, boundary access follows from the existence of a maximizer of finite positive length tending to an added point. In a $C^2$ source its interior is a timelike geodesic after reparametrization~\cite[Lemma~2.2 and Theorems~2.3 and~3.1]{MinguzziSuhr}.

There are also obstructions based on volume. For a $C^2$ globally hyperbolic spacetime, failure of the chronological volume-distance ratio to approach its flat value along every future-ordered sequence exhausting a future boundary point rules out a local strongly causal, locally null-non-accumulating continuous extension of the chronological past there~\cite[Theorem~6.1]{LeVolume}. Infinite strip volume enters the analysis of corner extensions in two dimensions~\cite[Proposition~4.4]{CameronSbierski}. Here the sets whose volume we measure are swept out by a fixed-endpoint homotopy. Local homotopy classes in smooth convex neighborhoods are described in~\cite[Lemma~2.3]{GuntherHomotopy}; confinement for a continuous extension chart is proved in~\cite[Lemma~3.4]{GunaraKerr2026}.

Our aim is to uncover whether deformations near the rings of a full charged rotating Kerr-Newman spacetime admit continuous extensions. The regular axes, all horizon branches and both open disk components at zero radius already belong to the spacetime. The question remains meaningful even when a timelike geodesic reaches a deleted ring in finite proper time.

In Theorem~\ref{thm:global-direct}, we prove global $C^0$-inextendibility for three deformation classes and for the pullback of each metric to every connected cover. The first class changes the transverse metric while preserving the stationary-axial orbit form up to scale. The second allows mixed components in a stationary metric multiplied by a time- and angle-dependent conformal factor. The third preserves a helical flow. A proper extension would have a timelike geodesic reaching its boundary in finite proper time. If the geodesic stays away from the rings, bounds on its momenta give continuation across the regular part of the spacetime. If it visits arbitrarily small ring neighborhoods, the first class admits a closed timelike detour. In the other two classes, timelike deformations of a late segment with both endpoints fixed sweep infinite four-volume. At a continuous endpoint every such deformation would lie in one coordinate chart, in a box whose volume tends to zero as the endpoints approach the boundary (Proposition~\ref{prop:fixed-tip-obstruction}).

The volume comparison can exclude an endpoint even when all paths in its causal homotopy class have small proper time. Propositions~\ref{prop:expanding-circle} and~\ref{prop:stationary-core-stability} exhibit this phenomenon in a separate family with expanding spacelike axial circles. Along a radial timelike path, arbitrarily late pairs of points bound segments whose timelike deformations sweep infinite four-volume. For the same pairs, the supremum of proper time in the entire fixed-endpoint causal homotopy class tends to zero, with paths allowed to vary in the full spacetime. Proposition~\ref{prop:time-dependent-core} preserves this separation and global inextendibility when a periodic change in the axial coefficient moves the cones arbitrarily close to the ring. The conserved axial momentum controls the variation of energy along a geodesic.

In Theorem~\ref{thm:main-C0-deformations}, we give the complementary sharp criterion for timelike completeness throughout an axially controlled class. If both square-root time integrals diverge in every changed block, every member and its pullbacks to connected covers are timelike complete and $C^0$-inextendible. A finite integral at either end in some changed block gives a smoothly extendible member. The charged background itself remains complete for all choices of the weights.

\subsection{The Kerr-Newman metric}\label{subsec:intro-metric}

Let $M,a,Q,\mathsf P,\lambda\in\R$ denote the mass, rotation parameter,
electric and magnetic charges, and the parameter $\lambda=\Lambda/3$ of
the cosmological constant, respectively. We assume throughout that
\[
 a\ne0,\qquad q^2\equiv Q^2+\mathsf P^2>0,\qquad \XiC\equiv1+\lambda a^2>0.
\]
The mass $M$ is arbitrary. In Boyer-Lindquist coordinates
$(t,r,\theta,\phi)$, with $\phi$ of period $2\pi$, put
\begin{equation}\label{eq:Sigma-general}
 \Sigma\equiv r^2+a^2\cos^2\theta,\qquad \varpi^2\equiv r^2+a^2,
\end{equation}
and set
\begin{align}\label{eq:KNAdS-specialization}
 A(r)&\equiv(r^2+a^2)(1-\lambda r^2)-2Mr+q^2,\nonumber\\
 B(\theta)&\equiv1+\lambda a^2\cos^2\theta.
\end{align}
The metric~\cite{Newman1965,Carter1968,CarterSeparation1968} is
\begin{align}\label{eq:carter-metric}
 g={}&-\frac A\Sigma
 \left(dt-\frac{a\sin^2\theta}{\XiC}d\phi\right)^2
 +\frac\Sigma A dr^2+\frac\Sigma B d\theta^2\nonumber\\
 &+\frac{B\sin^2\theta}{\Sigma}
 \left(a\,dt-\frac{\varpi^2}{\XiC}d\phi\right)^2 .
\end{align}
We use signature $(-,+,+,+)$. The ring $\{\Sigma=0\}$, given by
$r=0$ and $\theta=\pi/2$, is deleted. The full extensions of $g$ contain
all horizon branches, the bifurcation spheres at simple horizons, the axes,
and both open disks at $r=0$ off the ring. These extensions are described
in Definition~\ref{def:full-extension}.

The axial Killing field $X\equiv\partial_\phi$ satisfies
\begin{equation}\label{eq:intro-axial-ring-limit}
 \Sigma g(X,X)=\XiC^{-2}\!\left[B(\theta)\sin^2\theta\,(r^2+a^2)^2
                  -A(r)a^2\sin^4\theta\right]
 \longrightarrow-\frac{a^2q^2}{\XiC^2}
\end{equation}
as $(r,\theta)\to(0,\pi/2)$. Thus $X$ is timelike near the ring on both
sides and $-g(X,X)$ tends to infinity there. In the full spacetime the nearby equatorial axial circles bound regular hemispheres, so their lifts are closed on every cover of that spacetime (Proposition~\ref{prop:axial-loops-covers}). For $\Lambda=0$ see
\cite{Carter1968,ChruscielMaliborskiYunes2020}. Chronology violation on covers of the classical charged rotating geometry was already known~\cite[p.~1559]{Carter1968}. A cover of the collar alone can unwind the axial circle. The detour used below has zero real angular displacement.

The axial momentum $L\equiv g(\dot\gamma,X)$ of a unit timelike geodesic
is constant. Where $X$ is timelike, the reverse Cauchy-Schwarz inequality
gives $|L|\ge\sqrt{-g(X,X)}$, keeping the geodesic away from the ring.
Separation and continuation in regular horizon charts give timelike completeness of the full background (Theorem~\ref{thm:KNAdS-completeness}). The classical zero-cosmological-constant case is discussed in~\cite{Carter1968}. Proposition~\ref{prop:null-ring-contrast} identifies the finite-affine null approaches to the ring.

\subsection{Global inextendibility for three deformation classes}\label{subsec:global-classes}

In a ring-containing block let $\mathcal C_\rho\equiv\{0<\Sigma<\rho\}$, with unrestricted $t\in\R$ and the full axial circle $\phi\in\R/(2\pi\Z)$. It contains both radial sides and both regular disks near their deleted edges. The stationary field $T\equiv\partial_t$ satisfies
\begin{equation}\label{eq:stationary-ring-limit}
 -\Sigma g(T,T)=A(r)-a^2 B(\theta)\sin^2\theta\longrightarrow q^2 .
\end{equation}
Choose $\rho>0$ sufficiently small that this quantity is at least $q^2/2$, $A>0$, and the collar avoids the axes and horizons.

Here the base spacetime is the full Carter extension $\Mcar$ of Definition~\ref{def:full-extension}, as opposed to a connected cover. All choices of collars and coefficients are made on the base before passing to a cover. In each class the metric agrees with $g$ on the outer annulus $\rho/2\le\Sigma<\rho$ and outside the selected collars. The signs of the timelike fields used below agree with the prescribed time orientation on this annulus.

\paragraph{Transverse deformations.}
On this collar write
\[
 g_\perp\equiv \frac{\Sigma}{A}\,dr^2+\frac{\Sigma}{B}\,d\theta^2,
 \qquad g_{\rm orb}\equiv g-g_\perp .
\]
The second tensor is the Lorentzian form on the plane of $T$ and $X$, extended by zero on the radial and polar directions. For each metric select a collection of ring blocks. In each selected block choose a positive function $F$ and a positive definite radial-polar form $k$, smooth in $(r,\theta)$ on the full punctured collar. Both may vary from block to block. Consider the metrics
\begin{equation}\label{eq:transverse-class}
 h=F(g_{\rm orb}+k),\qquad c\,g_\perp\le k\le C\,g_\perp
 \qquad(0<\Sigma<\rho)
\end{equation}
where for each metric the constants $0<c\le1\le C<\infty$ are fixed across all its selected blocks. The form $k$ may have a $dr\,d\theta$ term. There are no mixed orbit-transverse terms. Require $(F,k)=(1,g_\perp)$ for $\rho/2\le\Sigma<\rho$, and set $h=g$ everywhere outside the selected collars. For every $0<\delta<\rho$ assume $F\ge m_\delta>0$ on $\delta\le\Sigma<\rho$ in all selected blocks, with the same $m_\delta$. This allows $F$ to tend to zero at the ring.

The support in each block lies over $0<\Sigma\le\rho/2$. The open annulus beyond this set provides smooth agreement with the Carter charts. These collars avoid the axes and horizons and cross both regular disks in ordinary coordinates. Their copies are locally finite by Definition~\ref{def:full-extension}. The orbit form has signature $(-,+)$, hence~\eqref{eq:transverse-class} is Lorentzian. On each collar choose the sign of $T$ that is future for $g$. It is timelike also for $h$ and its choice of future agrees with the prescribed orientation across the unchanged annulus. The tensors are stationary and axisymmetric on the full spacetime. The axial field is timelike on a common smaller collar $0<\Sigma\le\sigma<\rho/2$ by~\eqref{eq:intro-axial-ring-limit}. The stationary field is timelike on the full collar by~\eqref{eq:stationary-ring-limit}.

\paragraph{Stationary cones with mixed components.}
Here all components of the metric may change. In the real coordinate order $(t,\psi,r,\theta)$, with $\psi\equiv\phi/\XiC$ lifted locally, put
\begin{equation}\label{eq:mixed-class}
 h=F k,\qquad k\equiv g+p,\qquad
 C_*\equiv\frac{a^2+q^2}{a^2(1+a^2)},\qquad
 \|p\|_{\rm op}\equiv\sup_{|v|=1}|p(v,v)| .
\end{equation}
Here $|v|$ is the Euclidean component norm in that order. In each selected full collar $p$ is a smooth symmetric tensor whose coefficients depend on $(r,\theta,\psi)$, and $F$ is a smooth positive function of $(t,r,\theta,\psi)$. All these functions are periodic in $\psi$ with period $P_\psi\equiv2\pi/\XiC$ and smooth across both regular disks. Require $k$ to be nondegenerate of index one. Set $(F,p)=(1,0)$ on the buffer $\rho/2\le\Sigma<\rho$ and everywhere outside the selected collars. The global stationary flow preserves $k$ and the directed cones of $h$. We impose the following conditions on this one base metric:
\begin{enumerate}[label=\textup{(\alph*)}]
\item For some finite $C\ge0$ and $0<\sigma<\rho/2$ with $C\sigma^2\le q^2/4$, require $\|p\|_{\rm op}\le C\Sigma$ on $0<\Sigma\le\sigma$. On $\sigma\le\Sigma<\rho$ require $k(T,T)\le-\eta_T$ for some $\eta_T>0$.
\item For each $0<\delta<\rho$, require $\|k\|_{\rm op}\le H_\delta<\infty$ and $|\det k|\ge d_\delta>0$ on $\delta\le\Sigma<\rho$. The radii and the bounds in (a) and (b) are common to all selected blocks and all angles.
\item For each $0<\delta<\rho$, on the same annulus assume
\begin{equation}\label{eq:mixed-factor-derivative}
 |T\log F|\le B_\delta<\infty
\end{equation}
at all times and angles, with $B_\delta$ common to the selected blocks.
\item For every selected block $b$ and $0<\delta<\rho$ there is a continuous $f_{b,\delta}:\R\to(0,1]$ with $F(t,r,\theta,\psi)\ge f_{b,\delta}(t)$ throughout $\delta\le\Sigma<\rho$ in block $b$. Writing $f=f_{b,\delta}$, require
\begin{equation}\label{eq:mixed-factor-integrals}
 \int_{-\infty}^0 f(t)\,dt=\int_0^\infty f(t)\,dt=\infty,
 \qquad \int_{\R} f(t)^2\,dt=\infty .
\end{equation}
The square integral need diverge on only one half-line. The minorant and that half-line may depend on $b,\delta$.
\end{enumerate}
Indeed, on $0<\Sigma\le\sigma$,
\[
 k(T,T)\le -\frac{q^2}{2\Sigma}+C\Sigma
          \le -\frac{q^2}{4\Sigma}.
\]
The same $\sigma$ starts the outer timelike bound in (a). The radius used for excursions in Lemma~\ref{lem:mixed-visits} may be smaller. These conditions permit every finite $C$. For finitely many profiles of $k$, the matrix bounds in (b) follow by compactness of the closed transverse annulus times the angular circle, using the buffer at its outer edge. The bound in (c) controls momentum across all blocks met by one geodesic. Condition (d) is used within a single block, chosen either by a ring visit or by confinement behind a buffer. These are sufficient conditions. In particular the stationary factors with a common positive annular lower bound are included by taking a constant minorant. On each collar orient $h$ by the sign of $T$ that agrees with the background on its unchanged buffer. The gluing and local finiteness give a smooth time-oriented metric on the full spacetime.

\paragraph{Helically invariant metrics.}
Fix one angular velocity $\Omega$ for the base Carter spacetime $\mathcal M_{\mathrm C}$, before taking any cover, with $\Omega\ne0$ and $1-a\Omega\ne0$. Write $X=\partial_\phi$ and
\begin{equation}\label{eq:helical-class}
 Z\equiv T+\Omega\XiC X,\qquad
 \xi\equiv[\psi-\Omega t]\in\R/P_\psi\Z,\qquad h\equiv Fk,\quad k\equiv g+p .
\end{equation}
On every selected full collar take $F>0$ and all ten coefficients of $p$
smooth in $(r,\theta,\xi)$, periodic in the phase, and smooth through both
regular disks. Use the component norm of~\eqref{eq:mixed-class}. Require
$k$ to have index one and be nondegenerate. Set $(F,p)=(1,0)$ in the
buffer $\rho/2\le\Sigma<\rho$ and on the entire complement of the
selected collars. Require common $C\ge0$ finite and $0<\sigma<\rho/2$ with
$\|p\|_{\rm op}\le C\Sigma$ for $0<\Sigma\le\sigma$.
For each $0<\delta<\rho$, throughout $\delta\le\Sigma<\rho$ in all
selected blocks impose common bounds
\[
 0<m_\delta\le F\le M_\delta<\infty,\qquad
 \|k\|_{\rm op}\le H_\delta<\infty,\qquad
 |\det k|\ge d_\delta>0,\qquad -k(Z,Z)\ge\eta_\delta>0 .
\]
The sign of $Z$ which is future on the unchanged buffer orients its
collar. Away from the selected collars $g$ has its given time orientation.
The helical action is described in Lemma~\ref{lem:helical-action}.
In the background
\[
 \Sigma g(Z,Z)=-A(1-a\Omega\sin^2\theta)^2+
 B\sin^2\theta\,\bigl(a-(r^2+a^2)\Omega\bigr)^2
 \longrightarrow -q^2(1-a\Omega)^2 .
\]
The perturbation changes the left-hand side by at most
$C(1+\Omega^2)\Sigma^2$ on the inner collar. Thus every finite $C$
is allowed there after shrinking the radius. For each admissible $\Omega$ the
background belongs to the class with $\rho$ sufficiently small.
Proposition~\ref{prop:helical-example} constructs a member with cones
depending on both orbit coordinates. The timelikeness assumption on $Z$
concerns only the selected collars.

\Needspace{6\baselineskip}
\begin{theorem}[Global $C^0$-inextendibility]\label{thm:global-direct}
Let $g$ be a full charged, rotating Kerr-Newman Carter extension with the parameters of Section~\ref{subsec:intro-metric}. Every $h$ satisfying~\eqref{eq:transverse-class}, \eqref{eq:mixed-class} or~\eqref{eq:helical-class} with the corresponding hypotheses is $C^0$-inextendible in the sense of Definition~\ref{def:C0-extension}. The same holds for the pullback of $h$ to every connected cover.
\end{theorem}

Each of the first two classes contains a metric with an incomplete equatorial timelike geodesic on each radial side of one ring. Every lift is incomplete at the same end. For every $0<\mu<C_*$ the mixed example has nonintegrable orbit-orthogonal planes arbitrarily close to the ring. Its cones may vary with the axial angle, and a conformal factor decaying at both ends of stationary time on positive inner annuli preserves both proper-time parametrizations (Section~\ref{subsec:mixed-incomplete}). The transverse example has strictly narrower cones near the ring for each $\beta>0$ (Corollary~\ref{cor:polar-incomplete}). For every $c>C_*$, Section~\ref{subsec:supercritical-global} gives a globally $C^0$-inextendible mixed metric with $\|p\|_{\rm op}=c\Sigma$ on a full inner collar and bounded proper time in each fixed-endpoint causal homotopy class in that collar. Proposition~\ref{prop:helical-example} obtains the same bound for a globally inextendible metric whose cones change under both stationary translations and axial rotations.

The comparison constants in~\eqref{eq:transverse-class} allow the two eigenvalues of $k$ relative to $g_\perp$ to lie on opposite sides of one. For example, if $0\le j\le1$ is a smooth transverse cutoff equal to one near the ring and zero from $\rho/2$ onwards, the radial and polar coefficients of $g_\perp$ may be multiplied by $1-j/2$ and $1+j$, respectively. These changes give both wider and narrower directions at each point of the inner collar. The background itself is a timelike-complete member.

\subsection{A sharp classwise criterion for timelike completeness}\label{subsec:completeness-criterion}

Choose a nonempty collection of ring blocks. In each such block $b$, called
a changed block, let $D_b$ lie over the rectangle
$[r_-,r_+]\times[\alpha,\pi-\alpha]$, with all orbit coordinates allowed and
the ring omitted. Take $r_-<0<r_+$ in the component of $\{A>0\}$ containing
zero and $0<\alpha<\pi/2$, with $X$ timelike throughout $D_b$.
Such a rectangle exists by~\eqref{eq:intro-axial-ring-limit}.
Set $D\equiv\bigcup_b D_b$. We consider $C^2$ Lorentzian metrics $h$
equal to $g$ outside $D$ with $X$ timelike on $D$. Write
\[
 N^2\equiv-h(X,X),\qquad
 \mathcal K_\phi(h)\equiv N^2h+h(X,\cdot)^2 .
\]
Here and below the subscript $\phi$ on a momentum form denotes the axial field $X=\partial_\phi$, not the value of the angle. The form $\mathcal K_\phi(h)$ is positive semidefinite with kernel spanned by $X$.

Choose continuous weights $w_b:\R\to(0,1]$, one per changed block, and
put $\mathbf w\equiv(w_b)$. We require
\begin{align}\label{eq:intro-barrier-and-time}
 &\inf_{D_b\cap\{\Sigma=R_{b,j}^2\}}N\longrightarrow\infty
       \quad\text{for some radii }R_{b,j}\downarrow0,\nonumber\\
 &\mathcal K_\phi(h)\ge c_{b,\epsilon}w_b(t)\,dt^2
       \quad\text{on }D_b\cap\{\Sigma\ge\epsilon\},\ \text{for every }\epsilon>0.
\end{align}
The infimum ranges over all orbit coordinates, and each
$c_{b,\epsilon}$ is positive. Let $\mathscr B_{\mathbf w}$ consist of the axisymmetric metrics of the above form satisfying~\eqref{eq:intro-barrier-and-time}.

Let $\Phi:[0,\infty)\to(0,\infty)$ be continuous and nondecreasing, with
$\int_1^\infty dv/\Phi(v)=\infty$. In the larger class
$\mathscr B_{\mathbf w}^\Phi$ we retain all the metric and support
conditions above and replace axial symmetry by
\begin{equation}\label{eq:intro-osgood-axial-control}
 |(\mathcal L_Xh)(u,u)|\le 2\Phi(N)
 \qquad\text{for every vector $u$ over $D$ with }h(u,u)=-1 .
\end{equation}
In particular, $\mathscr B_{\mathbf w}\subset\mathscr B_{\mathbf w}^{\Phi}$.
Proposition~\ref{prop:osgood-axial-class} shows that
\eqref{eq:intro-osgood-axial-control} is equivalent to
$\mathcal L_Xh=2\sigma h$ with $|\sigma|\le\Phi(N)$. Thus the normalized
metric $N^{-2}h$ is axisymmetric on $D$.

\Needspace{8\baselineskip}
\begin{theorem}[A criterion for timelike completeness throughout the class]
\label{thm:main-C0-deformations}
Let $\mathbf w$ and $\Phi$ be as above.
\begin{enumerate}[label=\textup{(\roman*)}]
\item If in every changed block
\begin{equation}\label{eq:intro-two-clocks}
 \int_0^\infty\sqrt{w_b(t)}\,dt
 =\int_{-\infty}^0\sqrt{w_b(t)}\,dt=\infty ,
\end{equation}
every metric in $\mathscr B_{\mathbf w}^{\Phi}$ is timelike geodesically complete and $C^0$-inextendible, as is its pullback to any connected cover.
\item If either integral is finite in some changed block, the class contains a smooth metric with a proper smooth Lorentzian extension.
\end{enumerate}

\end{theorem}

The background belongs to every class by~\eqref{eq:intro-axial-ring-limit} and~\eqref{eq:axial-background-time-coefficient}. Removing the shell bound allows a smoothly extendible stationary axisymmetric metric (Proposition~\ref{prop:shell-sharp}).

The proof of part~\textup{(ii)} constructs a metric containing the flat cylinder of
Section~\ref{sec:axial-completeness}, to which one can adjoin a regular terminal slice.

\subsection{Local obstructions and examples}
For the incomplete example fix one block $b_0$ and a smooth $0\le\zeta\le1$ on $[0,\infty)$ equal to one on $[0,\rho/4]$ and zero on $[\rho/2,\infty)$. Set
\begin{equation}\label{eq:global-exponential}
 F_*\equiv
 \begin{cases}
 \exp[-\zeta(\Sigma)/\Sigma] & \text{in } b_0,\\
 1 & \text{elsewhere}.
 \end{cases}
\end{equation}
The choice $k=g_\perp$ gives an incomplete conformal member. Multiplying only the polar coefficient inside the parentheses in~\eqref{eq:transverse-class} by $1+\beta\zeta(\Sigma)$ for $\beta>0$ preserves the induced equatorial metric and both incomplete geodesics (Corollary~\ref{cor:polar-incomplete}). A separate local obstruction allows a conformal factor defined only on a cover of the collar.

\begin{proposition}[The charged ring under continuous conformal rescaling]\label{thm:direct-main}
Let $M\in\R$, $a\ne0$, $q^2=Q^2+\mathsf P^2>0$, $\XiC=1+\lambda a^2>0$ and $\Lambda=3\lambda$. On any connected cover $\pi:\widehat{\mathcal C}\to\mathcal C_\rho$ of a sufficiently small full ring collar, give $\widehat{\mathcal C}$ the metric $h\equiv F\pi^*g$, where $F:\widehat{\mathcal C}\to(0,\infty)$ is continuous. Let $\gamma:[0,b)\to\widehat{\mathcal C}$ be a $C^1$ timelike curve in either time direction, with $\Sigma(\pi\gamma(u))\to0$ as $u\uparrow b\le\infty$. For every $C^1$ isometric open embedding into a four-manifold with continuous nondegenerate Lorentzian metric, the image of $\gamma$ has no limit as $u\uparrow b$.
\end{proposition}

The curve may change radial direction, cross the disks, wind around the ring or leave every bounded interval of stationary time. The factor is specified on the cover and may decay arbitrarily fast. The exponential factor also occurs in the uncharged comparison~\cite[Section~4, paragraph following Remark~4.4]{GunaraKerr2026}. Here $F=\exp(-1/\Sigma)$ near the ring gives an equatorial geodesic of finite proper time for which the length of every fixed stationary return tends to zero (Proposition~\ref{prop:vanishing-factor}).

The examples of Section~\ref{sec:incomplete} also prescribe null completeness. Proposition~\ref{prop:expanded-ring-support} produces a timelike complete conformal metric with prescribed complete principal rays. A correction along selected arcs keeps the conformal ratio positive and tending to one off compact sets, while making those arcs incomplete timelike geodesics. The ratio extends continuously by one in any extension, transferring the global obstruction from the complete metric. Corollary~\ref{cor:incomplete-prescribed-class} proves this for any finite or countable nonempty set of marked phases in the prescription. The same constructed metric pulls back to finite-sheeted covers. On a general connected cover the correction is chosen there.

Section~\ref{sec:carter-class} gives geodesic continuation on the full spacetime and the swept-volume criterion for an extension endpoint. Section~\ref{sec:axial-completeness} proves Theorem~\ref{thm:main-C0-deformations}. Section~\ref{sec:maxwell} determines the affine lengths of principal rays and identifies the additional hypotheses giving completeness of all null geodesics. Section~\ref{sec:slab-main} proves a restriction on conformal deformations that satisfy the coupled Einstein-Maxwell equations. Section~\ref{sec:incomplete} constructs timelike geodesics with prescribed limiting ring phases. Section~\ref{sec:direct-obstruction} proves Theorem~\ref{thm:global-direct}, then treats expanding axial circles with stationary and time-periodic perturbations.

\paragraph{Notation.}
We reserve $q$ for total charge and $\lambda$ for the cosmological parameter. In the separated equations, $H$ is the geodesic Hamiltonian, $E,L$ are the Killing momenta, $P(r),J(\theta)$ are the separated combinations, and $\Kc$ is the Carter integral. The region of deformation is $D$, and $h$ denotes a deformed metric. We write $\mu_{\rm geo}=-g(\dot\gamma,\dot\gamma)$ for the squared-speed normalization of a background geodesic.

\section{Carter extensions and geodesic completeness}
\label{sec:carter-class}

We first allow general Carter coefficients $A,B$ in~\eqref{eq:carter-metric}
\cite{FrolovKrtousKubiznakReview}. Section~\ref{sec:KNAdS} specializes to Kerr-Newman.

\subsection{Carter blocks and full extensions}

Fix independent constants $a\ne0$ and $\XiC>0$. Let
$A:\R\to\R$ and $B:[0,\pi]\to(0,\infty)$ be real analytic, with $B$ analytic
in $\cos^2\theta$. We assume
\begin{align}
 B(0)=B(\pi)&=\XiC,\label{eq:axis-condition}\\
 A(0)&>0.\label{eq:A-zero-growth}
\end{align}
The conditions at infinity will be given in~\eqref{eq:exact-radial-end-condition}.
For each component $I$ of $\{A\ne0\}$, the \emph{Carter block} is
\begin{equation}\label{eq:block-general}
 \mathcal B(I)\equiv(\R_t\times I_r\times\Sph)\setminus\Ring,
 \qquad \Ring\equiv\{r=0,\ \theta=\pi/2\},
\end{equation}
with the metric~\eqref{eq:carter-metric}. Where $A>0$ and away from the axes,
the metric takes the form
$g=-(\vartheta^0)^2+(\vartheta^1)^2+(\vartheta^2)^2+(\vartheta^3)^2$
in the coframe
\begin{align}\label{eq:collapsing-coframe}
 \vartheta^0&\equiv\sqrt{A/\Sigma}
       \left(dt-\frac{a\sin^2\theta}{\XiC}d\phi\right),&
 \vartheta^1&\equiv\sqrt{\Sigma/A}\,dr,\nonumber\\
 \vartheta^2&\equiv\sqrt{\Sigma/B}\,d\theta,&
 \vartheta^3&\equiv\sqrt{B/\Sigma}\sin\theta
       \left(a\,dt-\frac{r^2+a^2}{\XiC}d\phi\right).
\end{align}

\begin{lemma}[Signature]\label{lem:determinant}
The metric~\eqref{eq:carter-metric} is Lorentzian on every Carter block.
In Boyer-Lindquist coordinates away from the axes,
\begin{equation}\label{eq:general-determinant}
 \det g=-\frac{\Sigma^2\sin^2\theta}{\XiC^2}.
\end{equation}
It extends as an analytic Lorentzian metric across the axes and the two open
disks $\{r=0,\ \theta\ne\pi/2\}$.
\end{lemma}
\begin{proof}
The coframe gives the signature and determinant for $A>0$.
For $A<0$, only the radial square is negative.
The polar charts of Lemma~\ref{lem:axis-regular} give the extension through
the axes. On the open disks both $A(0)$ and $\Sigma$ are positive.
\end{proof}

At fixed $t$, the two open disks of uncharged Kerr are flat~\cite{MacCallum2026}.
In the charged case, $g_{\theta\phi}=0$ on the disks and the positive
gap~\eqref{eq:strict-gap} makes the induced metric Lorentzian near the
equator. For $\lambda=0$ the induced metric is
\[
 a^2\cos^2\theta\,d\theta^2+
 \left(a^2\sin^2\theta-\frac{q^2\sin^4\theta}{\cos^2\theta}\right)d\phi^2,
\]
and is Lorentzian precisely where $a^2\cos^2\theta<q^2\sin^2\theta$.

The real roots of $A$ are nonzero and have finite multiplicity. For the
gluing charts and their domains see Section~\ref{subsec:horizon-coordinates}
and Appendix~\ref{app:full-construction}.

\begin{definition}[Full Carter extension]\label{def:full-extension}
A \emph{full Carter extension}, denoted $\Mcar$, is a connected, Hausdorff,
second-countable, time-oriented analytic spacetime obtained from countably many
Carter blocks and horizon neighborhoods by the coordinate transitions of
Section~\ref{subsec:horizon-coordinates}, such that the following hold.
\begin{enumerate}[label=\textup{(\roman*)}]
\item The horizon neighborhoods are the full domains~\eqref{eq:simple-star-domain}
and~\eqref{eq:multiple-star-domains}, with each horizon generator included
in full. The chart images form a locally finite atlas.
\item Every block end at a simple root of $A$ is attached to exactly one sector
of a four-sector double-null neighborhood. Every block end at a multiple root
is attached once to an ingoing and once to an outgoing neighborhood, each with
both nonhorizon sectors present. The attachments use every sector exactly
once and include all regular horizon branches.
\item The axes and the open disks are completed, and every copy of
$\{\Sigma=0\}$ is deleted.
\item All attaching maps preserve $r$ and the local stationary and axial
Killing fields. The disks carry exactly the identifications of these
charts and have untwisted transitions.
\item Every point of finite $r$ with $\Sigma>0$ lies in one of these block,
axis, disk or horizon charts.
\end{enumerate}
\end{definition}

Proposition~\ref{prop:full-extension-exists} constructs such extensions for
all root multiplicities.

\begin{lemma}[Global fields and blocks]\label{lem:global-Killing}
\label{lem:block-components}
On a full Carter extension $\Mcar$, the functions $r$, $\Sigma$ and $A(r)$
are globally analytic. The stationary field $T\equiv\partial_t$ and the
axial generator are globally analytic Killing fields. The components of
$\{A\ne0\}$ are the images of the individual blocks.
\end{lemma}
\begin{proof}
The transitions preserve $r$ and $\cos^2\theta$. The fields are
$\partial_v,\partial_{\psi^+}$ in ingoing coordinates and, in a
simple-horizon chart,
\[
 T=-\kappa_hU\partial_U+\kappa_hV\partial_V
       -\Omega_h\partial_{\varphi_h},\qquad
 \partial_\phi=\partial_{\varphi_h}.
\]
The fields agree on these overlaps and on the overlaps with outgoing and
multiple-root charts. Each nonhorizon sector belongs to one block collar.
Thus the block images are disjoint, connected, and both open and closed in
$\{A\ne0\}$.
\end{proof}

\paragraph{Conserved momenta.}
Along an affinely parametrized geodesic $\gamma$, the momentum
$g(\dot\gamma,X)$ of a Killing field $X$ is constant. Indeed, metric
compatibility and the Killing equation give~\cite{ONeill}
\begin{equation}\label{eq:global-geodesic-momentum-identity}
 \frac{d}{ds}g(\dot\gamma,X)
 =g(\nabla_{\dot\gamma}\dot\gamma,X)
   +g(\dot\gamma,\nabla_{\dot\gamma}X)
 =\frac12(\mathcal L_Xg)(\dot\gamma,\dot\gamma)=0.
\end{equation}
Globally $X=\partial_{\psi^\pm}$ in Eddington charts and
$X=\partial_{\varphi_h^\pm}$ in double-null charts. It generates opposite
rotations of the two polar caps and vanishes at their centers
(Lemma~\ref{lem:axis-regular}). Its momentum lifts to covers, and $L^2$
scales as $-g(\dot\gamma,\dot\gamma)$ under affine reparametrization.

\subsection{Regular horizon coordinates}\label{subsec:horizon-coordinates}

We use the classical ingoing and outgoing horizon
coordinates~\cite{BoyerLindquist,ONeill} at each real root $r_{\mathrm h}$
of $A$. On either side of the root choose primitives with derivatives
\begin{equation}\label{eq:EF-primitives}
 r_*'=\frac{r^2+a^2}{A(r)},
 \qquad
 \phi_*'=\frac{a\XiC}{A(r)}.
\end{equation}
Define ingoing coordinates
\begin{equation}\label{eq:ingoing-coordinates}
 v\equiv t+r_*,\qquad \psi^+\equiv\phi+\phi_*,
\end{equation}
and outgoing coordinates $u\equiv t-r_*$, $\psi^-\equiv\phi-\phi_*$.  Direct
substitution gives
\begin{align}\label{eq:ingoing-metric}
 g={}&-\frac{A}{\Sig}
 \left(dv-\frac{a\sin^2\theta}{\XiC}\,d\psi^+\right)^2
 +2\left(dv-\frac{a\sin^2\theta}{\XiC}\,d\psi^+\right)dr\nonumber\\
 &+\frac{B\sin^2\theta}{\Sig}
 \left(a\,dv-\frac{\varpi^2}{\XiC}\,d\psi^+\right)^2
 +\frac{\Sig}{B}\,d\theta^2.
\end{align}
The outgoing metric differs by the sign of the cross term with $dr$.
Both expressions are regular at $A=0$ away from the rotation axis.

\begin{lemma}[Regular horizon branches]\label{lem:regular-horizon-atlas}
In the ingoing and outgoing charts, the metric extends analytically as a
Lorentzian metric through each root of $A$ and across the axis in the polar
charts of Lemma~\ref{lem:axis-regular}. Each horizon branch is null. The
covector $g(\partial_\phi,\cdot)$ vanishes on both components of the axis,
also at the horizons. Every affinely parametrized geodesic meeting the axis
therefore has zero axial momentum.
\end{lemma}

\begin{proof}
Let $(h,\psi,e)=(v,\psi^+,1)$ or $(u,\psi^-,-1)$.
Equation~\eqref{eq:ingoing-metric} and its outgoing version are analytic
across $A=0$ off the axes. The shifts have unit Jacobian, so their
determinant is still~\eqref{eq:general-determinant}. In either polar
chart let $x+iy=\sin\theta\,e^{i\delta\psi}$, with $\delta=1$ in the
north and $-1$ in the south, $z=x^2+y^2$, $\omega=\delta(x\,dy-y\,dx)$.
Then $\omega=z\,d\psi$, and the angular tensor is
\[
 \frac\Sigma B(d\theta^2+z\,d\psi^2)
    +\frac{H_{\rm pol}-\Sigma/B}{z}\,\omega^2,\qquad
 H_{\rm pol}\equiv (B\varpi^4-Aa^2z)/(\XiC^2\Sigma).
\]
The first term is regular by~\eqref{eq:axis-basic-identities}.
At $z=0$ both $H_{\rm pol}$ and $\Sigma/B$ equal $\varpi^2/\XiC$, so the second
coefficient extends analytically. The mixed terms contain $dh\,dr$, $dh\,\omega$ and
$dr\,\omega$. The polar Jacobian gives determinant
$-\Sigma^2/[\XiC^2(1-z)]$ throughout the cap, preserving signature.
Since $g^{-1}(dr,dr)=A/\Sigma$, every horizon branch is null.
The axial field $\delta(-y\partial_x+x\partial_y)$ vanishes at each pole,
including at the horizon, and its dual vanishes there. Conservation of
axial momentum then gives the last assertion. For the timelike case when
$\lambda=0$, see also~\cite[\S5.1.3, Eqs.~(117)-(118)]{Kraniotis2021Polar}.
\end{proof}

At a simple root, use double-null coordinates to include the bifurcation
sphere. Put
\begin{equation}\label{eq:kappa-omega}
 \kappa_h\equiv\frac{A'(r_{\mathrm h})}{2(r_{\mathrm h}^2+a^2)},\qquad
 \Omega_h\equiv\frac{a\XiC}{r_{\mathrm h}^2+a^2},
\end{equation}
and choose compatible constants in the primitives so that
\begin{align}
 \chi_h&\equiv\phi_*-\Omega_hr_*,&
 \chi_h'&=\frac{a\XiC-\Omega_h(r^2+a^2)}A,
 \label{eq:chi-h}\\
 r_*&=\frac1{2\kappa_h}\log|r-r_{\mathrm h}|+\varrho_h(r).
 \label{eq:rstar-log}
\end{align}
The derivatives have removable singularities, so $\chi_h$ and
$\varrho_h$ are analytic across $r_{\mathrm h}$.  Fix $\sigma_h=\pm1$
and choose signs in $U=\varepsilon_Ue^{-\kappa_hu}$,
$V=\varepsilon_Ve^{\kappa_hv}$ with
$\varepsilon_U\varepsilon_V=\sigma_h\operatorname{sgn}(r-r_{\mathrm h})$.
Then
\begin{equation}\label{eq:UV-r}
 UV=\sigma_h(r-r_{\mathrm h})e^{2\kappa_h\varrho_h(r)},
\end{equation}
so $r=f(UV)$ is analytic with $f'(0)\ne0$.
The corotating angles
$\varphi_h^\pm\equiv\phi-\Omega_ht\pm\chi_h(r)$ have analytic
transition $\varphi_h^+-\varphi_h^-=2\chi_h$.

To see that the metric is regular in these coordinates, write
\[
 C_h\equiv\frac{\Sig_h}{r_{\mathrm h}^2+a^2},\qquad
 D_h\equiv-\frac{a(r^2-r_{\mathrm h}^2)}{r_{\mathrm h}^2+a^2},\qquad
 \Sig_h\equiv r_{\mathrm h}^2+a^2\cos^2\theta.
\]
In the ingoing corotating angle, \eqref{eq:ingoing-metric} becomes
\begin{align}\label{eq:double-null-preparation}
 g={}&-\frac A\Sig
 \left(C_hdv-\frac{a\sin^2\theta}{\XiC}d\varphi_h^+\right)^2
 +2\left(C_hdv-\frac{a\sin^2\theta}{\XiC}d\varphi_h^+\right)dr
 \nonumber\\
 &+\frac{B\sin^2\theta}{\Sig}
 \left(D_hdv-\frac{r^2+a^2}{\XiC}d\varphi_h^+\right)^2
 +\frac\Sig B d\theta^2.
\end{align}
Substitute
\[
 dv=\frac{dV}{\kappa_hV},\qquad
 dr=\frac{A}{2\kappa_h(r^2+a^2)}
       \left(\frac{dU}{U}+\frac{dV}{V}\right).
\]
The coefficient of $dU^2$ vanishes. The $dU\,dV$ coefficient is
$C_hA/[\kappa_h^2(r^2+a^2)UV]$, which is analytic and nonzero at $UV=0$.
The two terms in the $dV^2$ coefficient that require examination are
\[
 \frac A{V^2}\left(\frac{C_h}{r^2+a^2}-\frac{C_h^2}\Sig\right),
 \qquad \frac{D_h^2}{V^2}.
\]
They are analytic because $r-r_{\mathrm h}=UVc_h(UV)$, $c_h(0)\ne0$, and
\[
 \Sig-C_h(r^2+a^2)
 =\frac{a^2\sin^2\theta(r^2-r_{\mathrm h}^2)}{r_{\mathrm h}^2+a^2},
 \qquad D_h=O(r-r_{\mathrm h}).
\]
The mixed coefficients are analytic since
$A/U$, $A/V$, $(r-r_{\mathrm h})/U$ and $(r-r_{\mathrm h})/V$ extend
analytically. At $U=V=0$ the angular tensor is
\[
 \frac{\Sig_h}{B}d\theta^2+
 \frac{B\sin^2\theta(r_{\mathrm h}^2+a^2)^2}{\XiC^2\Sig_h}
 d(\varphi_h^+)^2,
\]
which is positive definite in the polar charts. The $(U,V)$ block has zero
diagonal and nonzero off-diagonal entries at the bifurcation sphere.
At a pole put $z\equiv\sin^2\theta$ and
$w\equiv\sin\theta\,e^{\pm i\varphi_h^+}$. Each term linear in
$d\varphi_h^+$ contains $z$. The coefficient of $z(d\varphi_h^+)^2$
differs from $\Sigma/B$ by $z$ times an analytic function of $(UV,z)$, as in
Lemma~\ref{lem:axis-regular}. Equation~\eqref{eq:axis-basic-identities} gives
an analytic Lorentzian metric in the polar charts. The analytic angular
transition gives the same conclusion in $\varphi_h^-$.

At a multiple root, the filling consists of separate ingoing and outgoing
branches, as in Appendix~\ref{app:full-construction}.

\subsection{Separation and regular continuation}
\label{sec:separation}\label{sec:localization}

For a geodesic with covector $p=g(\dot\gamma,\cdot)$, let $E,L$ be the
Killing integrals and $P,J$ the functions below. For an affinely parametrized causal geodesic put $\mu_{\rm geo}\equiv-g(\dot\gamma,\dot\gamma)\ge0$. It is constant, equals $1$ for a unit timelike geodesic and is $0$ in the null case.
\begin{align}
 g(\dot\gamma,\dot\gamma)&=-\mu_{\rm geo},\label{eq:unit-normalization}\\
 E&\equiv-g(\dot\gamma,T)=-p_t, &
 L&\equiv g(\dot\gamma,\partial_\phi)=p_\phi,\label{eq:E-L}\\
 P(r)&\equiv E(r^2+a^2)-a\XiC L, &
 J(\theta)&\equiv\XiC L-aE\sin^2\theta.\label{eq:P-J}
\end{align}

\begin{lemma}[Separated Hamiltonian]\label{lem:separated-Hamiltonian}
Let $H\equiv\tfrac12g^{-1}(p,p)$ be the geodesic Hamiltonian. Away from the axes
and horizons,
\begin{equation}\label{eq:H-separation}
 2\Sigma H=Ap_r^2-\frac{P^2}{A}
       +Bp_\theta^2+\frac{J^2}{B\sin^2\theta}.
\end{equation}
The radial and angular velocities satisfy
\begin{equation}\label{eq:pr-ptheta}
 p_r=\frac\Sigma A\dot r,\qquad
 p_\theta=\frac\Sigma B\dot\theta.
\end{equation}
\end{lemma}
\begin{proof}
The inverse of the $(t,\phi)$ part of~\eqref{eq:carter-metric} contributes
$-P^2/A+J^2/(B\sin^2\theta)$ to $\Sigma g^{-1}(p,p)$. The inverse radial
and angular coefficients give~\eqref{eq:pr-ptheta} by Hamilton's equations.
\end{proof}

\begin{proposition}[Carter integral]\label{prop:Carter-integral}
Along every affinely parametrized causal geodesic the quantity
\begin{equation}\label{eq:K-definition}
 \Kc\equiv Bp_\theta^2+\frac{J^2}{B\sin^2\theta}
                  +\mu_{\rm geo}a^2\cos^2\theta
\end{equation}
extends across the axes and horizons as a nonnegative constant of motion.
\end{proposition}
\begin{proof}
With $F_\theta\equiv Bp_\theta^2+J^2/(B\sin^2\theta)$, Hamilton's
equations give $\dot\theta=Bp_\theta/\Sigma$ and
$2\Sigma\dot p_\theta=-\partial_\theta F_\theta+2H\partial_\theta(a^2\cos^2\theta)$.
Thus $\dot\Kc=\dot\theta(2H+\mu_{\rm geo})\partial_\theta(a^2\cos^2\theta)=0$.
On ordinary overlaps away from the axes the radial horizon shifts preserve $p_\theta,L,E$. At a simple horizon, the corotating axial coordinate differs from the regular Eddington angle by a multiple of Eddington time; this shift is independent of $\theta$ and also preserves $p_\theta$ and $L$. For the restriction $p_S$ to the
round sphere in any block or horizon chart, one has
\[
 \Kc=B|p_S|_{\rm round}^2+
 \frac{\XiC^2-B^2}{B\sin^2\theta}L^2
 -\frac{2a\XiC}{B}EL+\frac{a^2E^2\sin^2\theta}{B}+\mu_{\rm geo}a^2\cos^2\theta .
\]
The apparent quotient is analytic at the poles since $B$ is analytic in
$\cos^2\theta$ and $B(0)=B(\pi)=\XiC$. The derivative along the geodesic spray therefore vanishes everywhere by
continuity. At a point on the axis $L=0$ and
$\Kc=\mu_{\rm geo}a^2+(r^2+a^2)^2|\dot w|^2/\XiC$. A geodesic contained in the axis has $\Kc=\mu_{\rm geo}a^2$. In particular, on the null shell $\Kc$ is the sum of the two angular terms in~\eqref{eq:K-definition}.
\end{proof}

\begin{corollary}[Separated equations]\label{cor:separated-system}
Every affinely parametrized causal geodesic satisfies
\begin{align}\label{eq:separated-r-theta}
 \Sigma^2\dot r^2&=R(r)\equiv P^2-A(r)(\mu_{\rm geo}r^2+\Kc),\nonumber\\
 \Sigma^2\dot\theta^2&=\Theta(\theta)
       \equiv B(\Kc-\mu_{\rm geo}a^2\cos^2\theta)-\frac{J^2}{\sin^2\theta},
\end{align}
and, in a regular Boyer-Lindquist coordinate region,
\begin{align}\label{eq:t-phi-first-order}
 \Sigma\dot t&=\frac{(r^2+a^2)P}{A}+\frac{aJ}{B},\nonumber\\
 \Sigma\dot\phi&=\frac{a\XiC P}{A}
                   +\frac{\XiC J}{B\sin^2\theta}.
\end{align}
In particular, $R,\Theta\ge0$ along the motion.
\end{corollary}
\begin{proof}
On $2H=-\mu_{\rm geo}$, the separated terms in~\eqref{eq:H-separation} satisfy $Ap_r^2-P^2/A=-\mu_{\rm geo}r^2-\Kc$ and $F_\theta+\mu_{\rm geo}a^2\cos^2\theta=\Kc$.
Equation~\eqref{eq:pr-ptheta} gives the first two equations.
The last two are Hamilton's equations for $t$ and $\phi$.
\end{proof}

Writing $0<B_{\min}\le B\le B_{\max}$, the angular equation gives
\begin{equation}\label{eq:theta-bound}
 |\Sigma\dot\theta|^2\le B_{\max}\Kc,\qquad
 |J|/\sin\theta\le\sqrt{B_{\max}\Kc}.
\end{equation}
If $L\ne0$, the angular potential keeps the geodesic away from the axis. If
$L=0$, then $J/\sin^2\theta=-aE$, and the velocities are regular in the polar
charts.

\begin{lemma}[Mino radial equation]\label{lem:Mino-second-order}
In Mino time $d\xi\equiv ds/\Sigma$, the radial coordinate of a unit
timelike geodesic satisfies
\begin{equation}\label{eq:Mino-second-order}
 r_\xi^2=R(r),\qquad r_{\xi\xi}=\tfrac12R'(r).
\end{equation}
The equations hold at radial turning points and at regular horizon
crossings as well.
\end{lemma}
\begin{proof}
Hamilton's radial equation, with $r_\xi=Ap_r$, gives
\[
 \frac d{d\xi}(Ap_r)=PP'-\tfrac12A'(r^2+\Kc)-rA=\tfrac12R'(r)
\]
including where $r_\xi=0$. The identity extends across horizons by
continuity since $\Sigma>0$, $r$ is smooth and the block portions of a
timelike geodesic are dense.
\end{proof}

At the two radial ends $r\to\pm\infty$ we use, for $x\ge1$, the potentials
\begin{equation}\label{eq:radial-end-potentials}
 V_\pm(x)\equiv\frac{A(\pm x)}{x^2+a^2},\qquad
 V_\pm^-(x)\equiv\max\{-V_\pm(x),0\}.
\end{equation}
At each radial end we impose the alternative
\begin{equation}\label{eq:exact-radial-end-condition}
 \limsup_{x\to\infty}V_\pm(x)=+\infty
 \quad\hbox{or}\quad
 \int_1^\infty\frac{dx}{\sqrt{1+V_\pm^-(x)}}=\infty.
\end{equation}
The first alternative gives an inaccessible radial level for each fixed
energy. The second gives infinite proper time to the end.

\begin{lemma}[Radial ends]\label{lem:no-end-escape}
If both ends satisfy~\eqref{eq:exact-radial-end-condition}, then $r$ is
bounded along every unit timelike geodesic on finite proper-time intervals.
In particular, the bound $A^-(r)\equiv\max\{-A(r),0\}\le C_A(1+|r|^4)$
implies the condition at both ends.
\end{lemma}
\begin{proof}
For fixed $E,L,\Kc$ and $|r|\ge1$, the radial equation gives
\begin{equation}\label{eq:general-radial-speed-bound}
 |\dot r|^2\le
 \frac{P(r)^2+A^-(r)(r^2+\Kc)}{r^4}
 \le C\bigl(1+V_\pm^-(|r|)\bigr)
\end{equation}
on the corresponding end. Also, $R(r)\ge0$ implies
\begin{equation}\label{eq:radial-energy-barrier}
 \frac{A(r)}{r^2+a^2}
 \le\frac{\bigl(E(r^2+a^2)-a\XiC L\bigr)^2}
              {(r^2+a^2)(r^2+\Kc)}
 \longrightarrow E^2
 \quad (r\to\pm\infty).
\end{equation}
If $\limsup V_\pm=+\infty$, the last inequality excludes some level
beyond the initial radius. In the other case the proper primitive
$F_\pm(x)\equiv\int_1^x(1+V_\pm^-(y))^{-1/2}\,dy$ has speed at most
$\sqrt C$ on every excursion into $\{\pm r\ge1\}$
by~\eqref{eq:general-radial-speed-bound}.

The quartic bound gives $V_\pm^-(x)\le C'(1+x^2)$ and hence divergence
of the integral at both ends. In this case
\eqref{eq:general-radial-speed-bound} also gives
\begin{equation}\label{eq:radial-linear-growth}
 |\dot r|\le C''(1+|r|)\qquad (|r|\ge1),
\end{equation}
and Gronwall's inequality gives the boundedness of $r$ directly.
\end{proof}

\begin{lemma}[Compact tangent lift]\label{lem:escape}
Let $\gamma:[0,S)\to M$ be a geodesic with $S<\infty$. If its tangent lift
has compact closure over some terminal interval $[S',S)$, then $\gamma$
extends beyond $S$. The same assertion holds for any locally Lipschitz
geodesic spray.
\end{lemma}
\begin{proof}
Local existence gives a common flow interval over the compact closure.
Apply the flow at a time sufficiently close to $S$.
\end{proof}

For horizon-penetrating Kerr coordinates see~\cite[arXiv v2, Section~II.A, equations~(3)-(5)]{Bakun2025}; the geodesic solutions in these coordinates are treated in~\cite[arXiv v2, Section~III]{Bakun2025}. Fix an ingoing ($e=1$) or outgoing ($e=-1$) chart at a root $r_h$ of
$A$. Write $y=(v,\theta,\psi^+)$ or $y=(u,\theta,\psi^-)$, respectively,
and $\mathcal N_h\equiv\R\times\Sph$ for the space of these variables. Let $T$ and
$X$ denote the stationary and axial fields. For a tangential covector
$\eta\in T_y^*\mathcal N_h$ put $E\equiv-\eta(T)$, $L\equiv\eta(X)$ and use $P,J$
from~\eqref{eq:P-J}. For a positive conformal factor $F$ and affine
normalization $(Fg)(\dot\gamma,\dot\gamma)=-\mu_{\rm geo}$, set
\[
 \mathcal D_F\equiv F\Sigma,\qquad \mathcal Z_F\equiv Bp_\theta^2+
       \frac{J^2}{B\sin^2\theta}+\mu_{\rm geo} \mathcal D_F,\qquad R_F\equiv P^2-A\mathcal Z_F.
\]
The angular quadratic form in $\mathcal Z_F$ extends to $T^*\Sph$ at the poles by
the calculation in Proposition~\ref{prop:Carter-integral}. For a
nonstationary $F$, $E$ and $L$ here denote components of $\eta$.

\begin{lemma}[Geodesic data at a horizon]\label{lem:noncritical-horizon}
\label{lem:horizon-transfer}
Let $F>0$ be $C^2$ in the chosen horizon chart and $P_h\equiv P(r_h)\ne0$
at $(y,\eta)$. For each $\mu_{\rm geo}\in\R$, there is a unique transverse
geodesic of $Fg$ through $(r_h,y)$ with this tangential covector and
normalization. Its covector is $\eta+\pi_F\,dr$. With $r$ as parameter
its tangential position and momentum satisfy Hamilton's equations on
$T^*\mathcal N_h$ with Hamiltonian
\begin{equation}\label{eq:horizon-radial-hamiltonian}
 K_F=-\pi_F,\qquad
 \pi_F=\frac{e \mathcal Z_F}{P+\operatorname{sgn}(P_h)\sqrt{R_F}} .
\end{equation}
The maps between nearby radial sections are local exact
symplectomorphisms. These statements hold at roots of every multiplicity
and lift to connected covers.

In particular, a background geodesic tending to $r_h$ at finite affine
parameter with $P_h\ne0$ extends through the ingoing chart if
$\dot r P_h<0$ and the outgoing chart if $\dot r P_h>0$.

For two factors $F,G$ prescribe the same $(y,\eta,\mu_{\rm geo})$ at $r_h$ and
denote the corresponding tangential positions by $y_F(r),y_G(r)$. Then
\begin{equation}\label{eq:horizon-timelike-jet}
 (y_F'-y_G')(r_h)=
 -\frac{e\mu_{\rm geo}\Sigma_h(r_h^2+a^2)}{2P_h^2}
            (F-G)(r_h,y)\,Y_h,\qquad
 Y_h\equiv T+\frac{a\XiC}{r_h^2+a^2}X .
\end{equation}
Thus one marked tangential covector and the Eddington time slope of the
corresponding unit timelike geodesic determine $F$ at the base point.
The null maps between radial sections agree for all $F$.
\end{lemma}

\begin{proof}
On the block the change of coordinates gives
$\pi=p_r+eP/A$. Substitution into~\eqref{eq:H-separation} gives the
mass shell and radial velocity,
\begin{equation}\label{eq:horizon-transfer-shell}
 A\pi^2-2eP\pi+\mathcal Z_F=0,\qquad \mathcal D_F\dot r=A\pi-eP .
\end{equation}
Both identities extend through the horizon in the regular chart.
At $r_h$ the equation has the unique solution $\pi=e\mathcal Z_F/(2P_h)$
and $\mathcal D_F\dot r=-eP_h$. Near these data the square root in
\eqref{eq:horizon-radial-hamiltonian} is positive. Putting
$\sigma=\operatorname{sgn}(P_h)$ in the quadratic formula gives
\begin{equation}\label{eq:rationalization}
  (P-\sigma\sqrt{R_F})/A= \mathcal Z_F/(P+\sigma\sqrt{R_F}),\qquad
  \mathcal D_F\dot r=-e\sigma\sqrt{R_F}.
\end{equation}
The quotient on the right is regular across $A=0$. On a collar where
$|P|\ge p>0$, $|A\mathcal Z_F|\le(1-\delta)P^2$ and $\mathcal D_F\le D_0$, with
$0<\delta<1$, it follows that $|\pi_F|\le|\mathcal Z_F|/p$ and
$|ds/dr|\le D_0/(p\sqrt\delta)$.
Such a collar exists locally at each of the stated data.

For the geodesic Hamiltonian $H$ of $Fg$, differentiate
$H(r,y,\pi_F,\eta)=-\mu_{\rm geo}/2$ and use $H_\pi=\dot r\ne0$.
Dividing Hamilton's equations by $\dot r$ gives
$y'=\partial_\eta K_F$ and $\eta'=-\partial_y K_F$.
The $C^1$ Hamiltonian vector field has a unique local flow. If
$\alpha$ denotes the canonical one-form on $T^*\mathcal N_h$, its pullback by
this flow changes by the differential of
$\int(\eta(y')-K_F)\,dr$. This proves exactness on each flow domain;
the argument is local on a cover as well.

For a background geodesic approaching $r_h$ the separated equations
give $(\Sigma\dot r)^2=P^2-A(\mu_{\rm geo} r^2+\Kc)$. Thus $\dot r$ has fixed
sign near $r_h$. Choose $e$ as in the statement. Now $\mathcal Z_1=\mu_{\rm geo} r^2+\Kc$
along the geodesic, so~\eqref{eq:rationalization} bounds $\pi$.
Away from the poles the angular separation equation bounds the angular
covector. Near either pole take $x=\sin\theta\cos\psi^e$,
$y=\sin\theta\sin\psi^e$, $m=x^2+y^2$, and write the angular covector
as $u\,dx+v\,dy$. In the south this reflects the second coordinate of Appendix~\ref{app:axes}. Put $D_1=xu+yv$, $L=xv-yu$ and $t_1=-E$.
The angular quadratic form $U\equiv \mathcal Z_1-\mu_{\rm geo}\Sigma$ satisfies
\[
 BmU=B^2(1-m)D_1^2+(\XiC L+a m t_1)^2 .
\]
Indeed $D_1^2+L^2=m(u^2+v^2)$, and on the overlap the covector of
$z=\cos\theta$ has component $-zD_1/m$. Equivalently
\[
 U=B(u^2+v^2-D_1^2)+
 \frac{(\XiC^2-B^2)L^2/m+2a\XiC t_1L+a^2m t_1^2}{B}.
\]
Here $(\XiC^2-B^2)/m$ is analytic at the pole. Since
$U=\Kc-\mu_{\rm geo} a^2\cos^2\theta$, take $U\le M_1$ in the cap.
When $m\le1/2$ and $\XiC/2\le B\le2\XiC$, the first identity gives
$\XiC D_1^2\le4mM_1$ and $(\XiC L+a m t_1)^2\le2\XiC mM_1$.
Using $L^2+D_1^2=m(u^2+v^2)$ yields
$u^2+v^2\le8M_1/\XiC+2a^2t_1^2/\XiC^2$. At the pole $U=\XiC(u^2+v^2)$ gives the same bound.
The bound holds at every visit to a pole, hence also along a sequence of
pole crossings accumulating at a finite time. On an axis-contained arc
$L=0$, $\Kc=\mu_{\rm geo} a^2$, and $\dot r^2=E^2-\mu_{\rm geo} A/(r^2+a^2)$
with $E\ne0$ at a noncritical horizon. On the two caps and their complement,
stationarity and the regular Hamilton equations give uniform bounds on the
Eddington time velocity and the round angular speed. The angular position
therefore has a limit. In a regular chart about that limit the terminal
cotangent lift has compact closure, and Lemma~\ref{lem:escape} gives
continuation with radial velocity $-eP_h/\Sigma_h\ne0$.

Finally, at the horizon $K_F-K_G=-e\mu_{\rm geo}\Sigma_h(F-G)/(2P_h)$ and
$\partial_\eta P_h=-(r_h^2+a^2)Y_h$.
Differentiation in $\eta$ gives~\eqref{eq:horizon-timelike-jet}.
The Eddington time component of $Y_h$ is one. For $\mu_{\rm geo}=0$ the full
Hamiltonian~\eqref{eq:horizon-radial-hamiltonian} is independent of $F$.
\end{proof}

\paragraph{Inclination at a pole.}
Let a background geodesic with $g(\dot\gamma,\dot\gamma)=-\mu_{\rm geo}$ cross a regular horizon $r=r_h$ at a pole, with $P_h\ne0$. Use the cap coordinate $w=x+iy$ above and the angular constant $\Kc=U+\mu_{\rm geo} a^2\cos^2\theta$. At the crossing, $L=0$ and $\Kc-\mu_{\rm geo} a^2=\XiC(u^2+v^2)$. Hamilton's equations give
\[
 (\dot x,\dot y)=\frac{\XiC}{h^2+a^2}(u,v),\qquad
 \dot r=-\frac{eP_h}{h^2+a^2}.
\]
Since $\dot r\ne0$, the radial inclination of the orbit satisfies
\begin{equation}\label{eq:polar-crossing-inclination}
 \lim_{r\to h}\frac{|w(r)|^2}{(r-h)^2}
    =\frac{\XiC(\Kc-\mu_{\rm geo} a^2)}{P_h^2}.
\end{equation}
If $\Kc>\mu_{\rm geo} a^2$, this is an isolated meeting with the axis. In the equality case the angular velocity vanishes. Every axial rotation then fixes the initial point and velocity, so uniqueness keeps the geodesic on the axis. Every inclination vector $d(x,y)/dr$ occurs, even for unit timelike geodesics. For prescribed $P_h\ne0$ choose $(u,v)=-(eP_h/\XiC)d(x,y)/dr$ and determine the radial covector by~\eqref{eq:horizon-transfer-shell}. The same computation applies in both polar charts.

\begin{lemma}[Critical horizons]\label{lem:critical-horizons}
Let $\gamma$ be a unit timelike geodesic with $A(r_{\mathrm h})=P(r_{\mathrm h})=0$.
\begin{enumerate}[label=(\alph*)]
\item An approach to a multiple root of $A$ takes infinite proper time.
\item An approach to a simple root is possible only from the side $A<0$.
The geodesic then reaches the bifurcation sphere in finite proper time
and extends through the double-null chart.
\end{enumerate}
\end{lemma}
\begin{proof}
Write $A=(r-r_{\mathrm h})^mA_h$, $A_h(r_{\mathrm h})\ne0$. The critical relation gives
$P=E(r-r_{\mathrm h})(r+r_{\mathrm h})$. If $m\ge2$,
\[
 R=(r-r_{\mathrm h})^2\{E^2(r+r_{\mathrm h})^2-(r-r_{\mathrm h})^{m-2}A_h(r)(r^2+\Kc)\}.
\]
The bracket is bounded and $\Sigma\ge r_{\mathrm h}^2/4$ nearby, so
$|\dot r|\le C|r-r_{\mathrm h}|$. Gronwall excludes finite arrival unless
$r\equiv r_{\mathrm h}$, impossible for a timelike curve in a null hypersurface.
For $m=1$,
\begin{equation}\label{eq:R-simple-critical}
 R=-A'(r_{\mathrm h})(r_{\mathrm h}^2+\Kc)(r-r_{\mathrm h})+O((r-r_{\mathrm h})^2).
\end{equation}
Hence only $A<0$ is allowed and $\sqrt R\asymp|r-r_{\mathrm h}|^{1/2}$,
so the proper-time integral is finite. Since $P/A$ is bounded,
$t$ and the angular position have finite limits and bounded regular
velocities. In~\eqref{eq:UV-r}, $U,V=O(|r-r_{\mathrm h}|^{1/2})$ and
\[
 \dot U=-\kappa_hU\left(\dot t-\frac{r^2+a^2}{A}\dot r\right),
 \qquad
 \dot V=\kappa_hV\left(\dot t+\frac{r^2+a^2}{A}\dot r\right).
\]
Since $U\dot r,V\dot r=O(|r-r_{\mathrm h}|)$, these derivatives are bounded.
Equation~\eqref{eq:chi-h} bounds the corotating angular velocity.
The compact tangent lift extends as $U,V\to0$ by Lemma~\ref{lem:escape}.
\end{proof}

\subsection{The positive gap and continuous inextendibility}
\label{sec:gap}\label{sec:C0}

\begin{proposition}[Uniform exclusion of the ring]\label{prop:strict-gap}
Suppose the \emph{gap} is positive,
\begin{equation}\label{eq:strict-gap}
 \mathfrak G\equiv A(0)-a^2B(\pi/2)>0.
\end{equation}
Put $c_{\rm ax}\equiv a^2\mathfrak G/(2\XiC^2)$. There is $\sigma>0$, independent
of the ring block, such that every unit timelike geodesic of axial
momentum $L$ satisfies
\begin{equation}\label{eq:axial-background-tube}
 \Sigma\ge\min\{\sigma,c_{\rm ax}/(1+L^2)\}.
\end{equation}
\end{proposition}
\begin{proof}
Write $\beta\equiv\sin^2\theta$ and use $\varpi^2=r^2+a^2$.
For the general coefficients in~\eqref{eq:carter-metric}, the axial
term is
\[
 -\Sigma g(\partial_\phi,\partial_\phi)
 =\frac{\beta}{\XiC^2}\bigl(a^2A\beta-B\varpi^4\bigr)
 \longrightarrow\frac{a^2\mathfrak G}{\XiC^2}>0.
\]
Put $\mathcal N_h^2\equiv-g(\partial_\phi,\partial_\phi)$. Choose $\sigma>0$ such
that $A,\beta>0$ and $\Sigma \mathcal N_h^2\ge c_{\rm ax}$ on $0<\Sigma<\sigma$. This choice
depends only on the common block coefficients.

For any tangent vector $v$, expansion of the two orbit squares and
$\varpi^2-a^2\beta=\Sigma$ give
\[
 \mathcal N_h^2g(v,v)+g(v,\partial_\phi)^2
 =\frac{AB\beta}{\XiC^2}(v^t)^2
  +\frac{\Sigma \mathcal N_h^2}{A}(v^r)^2
  +\frac{\Sigma \mathcal N_h^2}{B}(v^\theta)^2\ge0.
\]
The momentum $L\equiv g(\dot\gamma,\partial_\phi)$ is constant. For a
unit timelike velocity inside the tube the preceding identity gives
$L^2\ge \mathcal N_h^2\ge c_{\rm ax}/\Sigma$, and hence $\Sigma\ge c_{\rm ax}/(1+L^2)$.
Outside the tube $\Sigma\ge\sigma$.
\end{proof}

\begin{corollary}[The sharp axial barrier]
\label{cor:sharp-leading-axial-barrier}
Put $c_{\rm ring}\equiv a^2\mathfrak G/\XiC^2$. For every $0<\varepsilon<1$
there is $\sigma_\varepsilon>0$, the same for all ring blocks, with the
following property. If $\gamma$ is an affinely parametrized timelike geodesic of
$g$, with $\mu_{\rm geo}\equiv-g(\dot\gamma,\dot\gamma)>0$ and axial momentum
$L\equiv g(\dot\gamma,\partial_\phi)$, then
\begin{equation}\label{eq:sharp-leading-axial-barrier}
 \begin{cases}
 \Sigma\ge\sigma_\varepsilon,& L=0,\\[2pt]
 \displaystyle
 \Sigma\ge\min\left\{\sigma_\varepsilon,
       \frac{(1-\varepsilon)c_{\rm ring}\mu_{\rm geo}}{L^2}\right\},
       &L\ne0.
 \end{cases}
\end{equation}
The coefficient $c_{\rm ring}$ is optimal in the sense that
\begin{equation}\label{eq:optimal-axial-leading-coefficient}
 \lim_{\sigma\downarrow0}
 \inf_{\substack{0<\Sigma(x)<\sigma\\v\in T_x\Mcar,\ g_x(v,v)=-1}}
          \Sigma(x)g_x(v,(\partial_\phi)_x)^2=c_{\rm ring},
\end{equation}
where the infimum is taken over points $x$ of a ring block and unit timelike
vectors $v$ at $x$. Both statements hold on every connected cover.
\end{corollary}
\begin{proof}
The function $C\equiv-\Sigma g(\partial_\phi,\partial_\phi)$ tends
uniformly to $c_{\rm ring}>0$. Choose $\sigma_\varepsilon$ so that
$C\ge(1-\varepsilon)c_{\rm ring}$ in the collar. Reverse Cauchy-Schwarz
gives $\Sigma L^2\ge\mu_{\rm geo} C$ there, with $L$ constant
by~\eqref{eq:global-geodesic-momentum-identity}. This excludes geodesics with
$L=0$ from the collar and gives the bound when $L\ne0$.

At each collar point the unit velocity
$v=\pm\partial_\phi/\sqrt{-g(\partial_\phi,\partial_\phi)}$ gives equality
in $\Sigma L^2\ge\mu_{\rm geo} C$ for its local geodesic at the initial point.
Thus the infimum in~\eqref{eq:optimal-axial-leading-coefficient} equals
$\inf_{0<\Sigma<\sigma} C$ for small $\sigma$, and this tends to
$c_{\rm ring}$. A covering local isometry lifts the initial data and
preserves the bounds.
\end{proof}

We now prove the background continuation criterion.

\begin{theorem}[Timelike completeness of the background]
\label{thm:general-completeness}\label{cor:exact-Carter-gap}
\label{thm:exact-radial-ends}
Under~\eqref{eq:axis-condition}, \eqref{eq:A-zero-growth} and
\eqref{eq:strict-gap}, a full Carter extension is timelike geodesically
complete if and only if both radial ends satisfy
\eqref{eq:exact-radial-end-condition}. The criterion is independent of the
gluing of the blocks and horizon neighborhoods.
\end{theorem}
\begin{proof}
Suppose both radial conditions hold and a maximal unit timelike geodesic
has a finite proper-time endpoint. Proposition~\ref{prop:strict-gap} bounds
$\Sigma$ below, and Lemma~\ref{lem:no-end-escape} bounds $r$.
Equation~\eqref{eq:separated-r-theta} then bounds $\dot r$, so $r$ tends
to a limit $r_\infty$ and the remaining Mino time is finite.
If $A(r_\infty)\ne0$, a terminal segment lies in one block. The time and
round angular velocities are bounded, with polar charts used when $L=0$.
The tangent lift has compact closure and continuation follows from
Lemma~\ref{lem:escape}.

If $A(r_\infty)=0$, choose a neighborhood of $r_\infty$ containing no other
root. For $P(r_\infty)\ne0$ the radial velocity has fixed sign near the
horizon, and Lemma~\ref{lem:noncritical-horizon} gives continuation.
Lemma~\ref{lem:critical-horizons} excludes finite arrival at a critical
multiple root. At a critical simple root
$R'(r_\infty)=-A'(r_\infty)(r_\infty^2+\Kc)\ne0$.
Equation~\eqref{eq:Mino-second-order} makes $r_\xi$ strictly monotone near
the endpoint. Since each horizon crossing requires $r_\xi=0$, a terminal
segment lies in one block and Lemma~\ref{lem:critical-horizons}
continues it through the bifurcation sphere. Time reversal gives
continuation in the other direction.

Conversely, suppose that an end condition fails. Then $V_\pm\le M_V$ for
$x\ge x_0$, and the integral in~\eqref{eq:exact-radial-end-condition} is
finite. Choose $E>0$ with $E^2>1+\max\{M_V,0\}$.
Each component of the axis, being a nondegenerate fixed set of
isometries, is totally geodesic. Its block metric is
$-Vdt^2+dr^2/V$, $V\equiv A/(r^2+a^2)$. A unit timelike geodesic
of energy $E$ directed outwards from $r=\pm x_0$ has $L=0$, $\Kc=a^2$ and
\begin{equation}\label{eq:axis-radial-clock}
 \dot r^{\,2}=E^2-V(r).
\end{equation}
For $V_\pm\le0$ one has $E^2-V_\pm=E^2+V_\pm^-$, and otherwise
$1<E^2-M_V\le E^2-V_\pm\le E^2$. Thus $E^2-V_\pm\asymp 1+V_\pm^-$
on the tail and $\int_{x_0}^{\infty}dx/\sqrt{E^2-V_\pm(x)}<\infty$.
Each compact radial range contains finitely many horizons. At each of them
$P(r_{\mathrm h})=E(r_{\mathrm h}^2+a^2)\ne0$, and the extension contains
the chart needed in Lemma~\ref{lem:noncritical-horizon}. Thus the geodesic
crosses every horizon and escapes to the radial end in finite proper time.
Since $r$ is globally defined, the geodesic has no limit in the spacetime.
\end{proof}

\begin{definition}[Continuous Lorentzian extension]\label{def:C0-extension}
A $C^0$ extension of a connected spacetime $(M,h)$ consists of a connected,
Hausdorff, second-countable smooth manifold $\widetilde M$ of the same
dimension, a continuous nondegenerate Lorentzian metric $\widetilde h$,
and a $C^1$ embedding $\iota:M\to\widetilde M$ with proper open image
and $\iota^*\widetilde h=h$. Since the image is proper and the target
is connected, $\partial\iota(M)\ne\varnothing$. The definition allows
closed timelike curves and non-time-orientable targets. The spacetime is
$C^0$-inextendible if no such extension exists. The smooth embeddings
of~\cite[arXiv v2, Definition~2.15]{SbierskiSchwarzschild} are included here, with
embedding regularity as in~\cite{MinguzziSuhr}.
\end{definition}

The following result applies in particular to spacetimes with closed
timelike curves.

\begin{theorem}[Timelike completeness and continuous extensions]\label{thm:Minguzzi-Suhr}
A connected, Hausdorff, second-countable and time-oriented spacetime
with a $C^2$ metric is $C^0$-inextendible if it is timelike geodesically
complete.
\end{theorem}
\begin{proof}
For time-orientable extensions this is the Lorentzian case of
\cite[Theorems~1.2 and~1.4]{MinguzziSuhr}. We recall the argument.
On the future causal cone take $F(v)\equiv\sqrt{-h(v,v)}$ and
$f(x)\equiv x^2/2$. The function $f(F(v))=-h(v,v)/2$ extends as a $C^2$
function, locally Lipschitz in the base on bounded velocity sets, with
vertical differential $-h(v,\cdot)\ne0$ at every nonzero null vector.
By~\cite[Theorem~3.1]{MinguzziSuhr}, a causal maximizer of positive length
is timelike almost everywhere. In convex normal neighborhoods it is a
geodesic up to reparametrization. Its proper-time parametrization is
therefore a unit timelike geodesic.

In a time-oriented continuous extension,
\cite[Lemma~2.2 and Theorem~2.3]{MinguzziSuhr} give, up to reversing the
time orientation, a finite positive-length maximizer from the interior to
the boundary, with the open segment in the interior. Completeness gives
an interior limit at its finite proper-time endpoint, contradicting
Hausdorffness. For an extension without a time orientation, lift the
embedding to the time-orientation double cover using the orientation on
$M$. The component containing this lift projects onto the connected
extension. It therefore contains a point over the complement of the
original image, so the lifted embedding is again proper and open.
\end{proof}

\begin{corollary}[Backgrounds and their covers]\label{cor:general-C0}
\label{cor:cover-C0}
A full Carter extension with positive gap and
\eqref{eq:exact-radial-end-condition} is timelike geodesically complete and
$C^0$-inextendible, as is every connected cover. In general, a connected
cover of a timelike geodesically complete spacetime with a $C^2$ metric
has both properties.
\end{corollary}
\begin{proof}
Each projected geodesic extends for all affine times by the preceding
theorems and lifts uniquely through its initial point.
Theorem~\ref{thm:Minguzzi-Suhr} then applies to every Hausdorff,
second-countable connected covering spacetime.
\end{proof}

\paragraph{Assumptions on the background.}\label{par:standing-background}
From now on, a \emph{positive-gap Carter background} is a full Carter extension
whose coefficients satisfy the analyticity and axis conditions, $A(0)>0$, the
gap condition~\eqref{eq:strict-gap}, and both radial
conditions~\eqref{eq:exact-radial-end-condition}. By
Lemma~\ref{lem:no-end-escape}, a quartic bound on $A^-$ suffices for the radial
conditions.

\subsection{Kerr-Newman with a cosmological constant}
\label{sec:KNAdS}

We now specialize to the coefficients~\eqref{eq:KNAdS-specialization}.
For maximal extensions in the uncharged Kerr-de Sitter case see~\cite{LakeZannias,Borthwick}; their causal geodesics are studied in~\cite{SalazarZannias}. For the charged metrics here, we use Definition~\ref{def:full-extension} for either sign of the cosmological constant.

\begin{theorem}[Charged rotating backgrounds]\label{thm:KNAdS-completeness}
Let $M\in\R$, $a\ne0$, $q^2>0$ and $\XiC=1+\lambda a^2>0$. Every full
Carter extension with coefficients~\eqref{eq:KNAdS-specialization} and
each of its connected covers are timelike geodesically complete and
$C^0$-inextendible for every number and multiplicity of the real roots of
$A$.
\end{theorem}
\begin{proof}
For $\lambda\ge0$ we have $B\ge1$, and for $\lambda<0$ we have $B\ge\XiC>0$.
The axis condition holds, $A(0)=a^2+q^2>0$, and the polynomial $A$, of degree at most four, satisfies $A^-(r)\le C(1+|r|^4)$.
Lemma~\ref{lem:no-end-escape} gives both radial conditions.
Since $A(0)-a^2B(\pi/2)=q^2>0$, the background and covering results apply.
\end{proof}

\begin{proposition}[Closed timelike curves on every cover]
\label{prop:axial-loops-covers}
Every connected cover of a positive-gap full Carter extension contains
closed timelike curves. This also holds for a metric that agrees with the
background outside the changed regions and keeps $\partial_\phi$ timelike
throughout each changed region.
\end{proposition}
\begin{proof}
For small $r_0\ne0$ the equatorial axial orbit at fixed $t_0,r_0$
is timelike by the gap and the assumed timelikeness in the changed
regions. It bounds a hemisphere of the regular sphere at $t_0,r_0$,
hence lifts to a closed curve through each point of a covering fiber.
The covering local isometry preserves its timelikeness.
\end{proof}

\subsection{Null geodesics at the ring}

\begin{proposition}[Null geodesics which reach the ring]
\label{prop:null-ring-contrast}
In a full Carter extension with positive gap, a nonconstant affinely
parametrized null geodesic approaching $\{\Sigma=0\}$ satisfies
\[
 \theta=\frac\pi2,\qquad \XiC L=aE,\qquad \Kc=0,
\]
and $\dot r=\pm|E|$ with $E\ne0$ near the ring. Such geodesics reach the
ring in finite affine time. Thus every full Carter extension with positive
gap is null geodesically incomplete. If its radial ends also
satisfy~\eqref{eq:exact-radial-end-condition}, it is timelike geodesically
complete and $C^0$-inextendible. These conclusions hold on every connected
cover.
\end{proposition}
\begin{proof}
Use the conserved quantity of Proposition~\ref{prop:Carter-integral} and the separated equations of Corollary~\ref{cor:separated-system} with $\mu_{\rm geo}=0$.

Along a sequence with $\Sigma\to0$, radial and angular nonnegativity give $A(0)\Kc\le a^2J_0^2\le a^2B(\pi/2)\Kc$, where $J_0\equiv\XiC L-aE$. The gap forces $\Kc=J_0=0$, hence $p_\theta=J=0$. A nonzero tangent requires $E\ne0$. Now $J=aE\cos^2\theta=0$ and $P=Er^2$ give the equatorial motion.

Conversely, fix $E\ne0$ and $\XiC L=aE$. The angular Hamilton equations
preserve $\theta=\pi/2$, $p_\theta=0$ since $J=p_\theta=0$ there.
Taking $r>0$ small, the remaining equations give
$\dot r=-|E|$, $\dot t=E(r^2+a^2)/A$ and $\dot\phi=a\XiC E/A$.
The geodesic reaches $\Sigma=0$ in finite affine time. An endpoint
upstairs would project to one downstairs. Apply Corollary~\ref{cor:general-C0}
for the timelike and extension conclusions.
\end{proof}

For the classification at $\Lambda=0$ see~\cite{Carter1968}.

\subsection{Regions of deformation and continuation}
\label{new-ns-section}

Let $I_0$ be the component of $\{A>0\}$ containing $0$. Choose a closed
rectangle
\begin{equation}\label{new-ns-rectangle}
 Q_*\equiv[r_-,r_+]\times[\alpha,\pi-\alpha],\qquad
 r_-<0<r_+,\quad0<\alpha<\pi/2,
\end{equation}
on which the axial field is timelike away from the ring. Equivalently,
\begin{equation}\label{eq:axial-rectangle-condition}
 a^2\sin^2\theta\,A(r)>B(\theta)(r^2+a^2)^2
 \qquad ((r,\theta)\in Q_*).
\end{equation}
The gap gives such rectangles with $[r_-,r_+]\Subset I_0$
(Proposition~\ref{prop:strict-gap}). Let $D$ be the union of their ring-excised
preimages in the changed blocks. A $C^2$ metric equal to $g$ outside $D$
has the same two-jet on $\partial D$. The background coefficients and bounds
are common to all blocks. Sections~\ref{sec:slab-main} and~\ref{sec:ring-prescription} also allow supports beyond the timelike axial region.

\begin{lemma}[Continuation from bounds on the changed region]
\label{lem:modified-continuation}
Let $h$ be a $C^2$ Lorentzian metric on $\Mcar$ which agrees with $g$ outside
$D$, and let $\gamma:[0,S)\to\Mcar$, $S<\infty$, be a unit timelike geodesic of
$h$. Suppose that $\Sigma\ge\epsilon>0$ along $\gamma$, and that the velocities
of $\gamma$ in block coordinates are uniformly bounded whenever $\gamma$ lies in
$D$. Then $\gamma$ extends beyond $S$.
\end{lemma}
\begin{proof}
The boundary velocities bound the axial momentum, so
Lemma~\ref{lem:finite-time-block-localization} applies. A terminal background
segment has a compact terminal tangent lift by Theorem~\ref{thm:general-completeness}.
Otherwise a tail lies in one changed block over $J\Subset I_0$. Boundary velocities
bound $E,L,\Kc$ on exterior excursions, with a fixed bound for the initial one.
The lower bounds on $|A|,\Sigma$ and \eqref{eq:separated-r-theta},
\eqref{eq:theta-bound}, \eqref{eq:t-phi-first-order} bound $\dot t,\dot r$
and the round angular speed, uniformly even as $L\to0$. On $D$ the assumed
bound applies. Thus $t$ is bounded and the terminal tangent lift has compact
closure in the regular polar atlas. Lemma~\ref{lem:escape} gives continuation.

\end{proof}

\subsection{Fixed-endpoint homotopies in an extension chart}

The local confinement of a homotopy in a continuous extension chart follows from a cone bound and continuity in the homotopy parameter~\cite[Lemma~3.4]{GunaraKerr2026}.
We record the measure estimate on an arbitrary source cover.

\begin{lemma}[Confinement and projected volume]\label{lem:fixed-tip-volume}
Let $(N,h_N)$ be a second-countable time-oriented spacetime with continuous
metric, and let $\iota:N\to(\widetilde N,\widetilde h)$ be a $C^1$
isometric open embedding into a Hausdorff Lorentzian manifold of the same
dimension with continuous metric. In coordinates $(X^0,\mathbf X)$, write $V^0=dX^0(V)$ and $V^{\rm sp}=d\mathbf X(V)$, and let $|\cdot|_\infty$ denote the maximum of the absolute values of the three spatial components. Suppose the coordinate cube $U$ of radius $l$ satisfies $|V^{\rm sp}|_\infty\le2|V^0|$ on causal vectors.
Let $\Gamma$ be a path whose image under $\iota$ lies in the concentric
cube of radius $l/16$. Consider any collection of continuous homotopies
from $\Gamma$ with its two endpoints fixed, through co-directed,
piecewise $C^1$ causal paths with pauses. Every slice lies under $\iota$ in
the same compact box
\[
 K\equiv\{|X^0|\le l/16,\ |\mathbf X|_\infty\le5l/16\}\Subset U .
\]

Suppose also that $\pi:N\to M$ is a smooth covering and $h_N=\pi^*h$
for one base metric $h$. If a Borel set $S\subset M$ is contained in
the projection of the union of these slices, then
\[
 \operatorname{Vol}_h(S)\le\operatorname{Vol}_{\widetilde h}(K)<\infty .
\]
One may start with fixed-endpoint homotopies of $\pi\Gamma$ in $M$ and lift
them from $\Gamma$. In particular, an infinite-volume Borel set swept by
those base paths precludes such a chart for the chosen lift. The identity
cover gives the assertion on the base.
\end{lemma}
\begin{proof}
For one homotopy, the parameters whose entire embedded slice lies in
$U$ form an open subset of $[0,1]$ containing zero, by continuity and
compactness of the path interval. On such a slice a continuous timelike
orientation field of the source has pushforward with nonzero time
component of constant sign. Hence chart time is monotone across all
pieces, including pauses. The fixed tips bound its absolute value by
$l/16$ and its variation by $l/8$. Integrating the cone bound from the
first tip gives $|\mathbf X|_\infty\le l/16+2l/8=5l/16$. Thus every
contained slice lies in $K$. Since $K$ is compact and the target is
Hausdorff, limits of these slices also lie in $K$. The parameter set
is closed and hence equals $[0,1]$. This box works for every homotopy
from the same reference path.

Set $A\equiv\iota^{-1}(K)$. This set is closed in $N$, and
$\iota(A)=K\cap\iota(N)$ is Borel. Change of variables under $\iota$
gives $\operatorname{Vol}_{h_N}(A)\le\operatorname{Vol}_{\widetilde h}(K)$.
The latter is finite because its continuous metric density is bounded
on the compact coordinate box. In the covering case choose a countable
open cover $V_j$ of $N$ by injective sheet charts, using second
countability. The disjoint Borel sets
$E_j\equiv(A\cap V_j)\setminus\bigcup_{i<j}V_i$ partition $A$.
Each $\pi(E_j)$ is Borel since $\pi|_{V_j}$ is a diffeomorphism
onto an open set, and this map preserves the volume density. Thus
$S\subset\pi(A)=\bigcup_j\pi(E_j)$ gives
\[
 \operatorname{Vol}_{h}(S)\le\operatorname{Vol}_{h}(\pi(A))
 \le\sum_j\operatorname{Vol}_{h}(\pi(E_j))
 =\sum_j\operatorname{Vol}_{h_N}(E_j)=\operatorname{Vol}_{h_N}(A).
\]
For a base homotopy the covering homotopy property lifts it from the
given reference path~\cite[Proposition~1.30]{Hatcher2002}. Both endpoint
tracks are constant in discrete fibers. Each lifted moving piece is
co-directed causal for $\pi^*h$, and pauses lift to pauses. Thus every
point visited downstairs has a lift on a slice to which the box bound
applies. No measurability of the union of paths or choice of a sheet
over $S$ is needed.
\end{proof}

For a co-directed piecewise $C^1$ timelike path $c:[0,1]\to M$, let
$W(c)$ be the union of the images of the paths timelike homotopic to
$c$ relative to its endpoints. More precisely, the homotopy
$H:[0,1]^2\to M$ is continuous, $H(0,\cdot)=c$,
$H(u,0)=c(0)$ and $H(u,1)=c(1)$ for every $u$. Each slice has
piecewise $C^1$ co-directed timelike moving pieces and may have pauses.
We include increasing affine reparametrizations of curve segments in
this convention. We use the positive volume density of the Lorentzian
metric and its completed Borel measure.

\begin{proposition}[Swept volume at a continuous endpoint]
\label{prop:fixed-tip-obstruction}
Let $(M,h)$ be a time-oriented four-manifold with continuous,
nondegenerate Lorentzian metric and $\pi:N\to M$ a connected smooth
cover, including the identity cover. Both manifolds are Hausdorff and
second countable. Let $\widehat\gamma:[0,b)\to(N,\pi^*h)$ be a
$C^1$ timelike curve in either time direction, $0<b\le\infty$, and
write $c_{st}$ for the segment of $\pi\widehat\gamma$ between $s<t$,
affinely parametrized on $[0,1]$. If $\widehat\gamma$ has a limit in a
$C^1$ isometric open embedding into a Hausdorff four-manifold with
continuous nondegenerate Lorentzian metric, then
\begin{equation}\label{eq:shrinking-swept-volume}
 \lim_{a\uparrow b}
 \sup_{a\le s<t<b}\ \sup_{\substack{S\subset W(c_{st})\\ S\ {\rm measurable}}}
       \operatorname{Vol}_h(S)=0 .
\end{equation}
In particular it suffices to exclude the endpoint that for every
$a<b$ and every $\mathcal V>0$ there exist $a\le s<t<b$ and a measurable
$S\subset W(c_{st})$ with $\operatorname{Vol}_h(S)>\mathcal V$. A single
positive lower bound on such volumes for arbitrarily late segments
also suffices. The two tips may vary with the segment; all homotopies
used for a given segment fix its own two tips.
\end{proposition}
\begin{proof}
Let $p$ be the proposed limit and $\iota$ the embedding. Choose
coordinates $X$ centered at $p$ in which the metric at $p$ is
Minkowskian. On the Euclidean unit sphere the set
$|V^{\rm sp}|_\infty\ge2|V^0|$ is compact and strictly spacelike
at $p$. By continuity there is a coordinate cube
$U=(-l,l)^4$ with compact closure in this chart where every causal
vector satisfies $|V^{\rm sp}|_\infty\le2|V^0|$. Fix $a_0<b$
such that the entire embedded tail from $a_0$ is in the inner cube of
radius $l/16$. Write $D_{\rm vol}$ for the maximum of the metric density
$\sqrt{|\det\widetilde h|}$ on $\overline U$.

Fix $a_0\le s<t<b$. Lift each homotopy defining $W(c_{st})$
from the actual segment of $\widehat\gamma$. Its two endpoint tracks
are constant by continuity in the discrete fibers, and local isometry
preserves all directed moving pieces. Lemma~\ref{lem:fixed-tip-volume}
confines every slice to the same compact box $K\Subset U$. In
particular the local time coordinate is monotone on each slice,
irrespective of time orientability of the target. Put
$\Delta\equiv|X^0(\iota\widehat\gamma(t))-
X^0(\iota\widehat\gamma(s))|$. Every slice lies between the two tip
times. In each spatial coordinate it remains within $2\Delta$ of
the first tip by integration of the cone bound. Intersecting $K$
with these four closed coordinate intervals gives a compact box
$K_{st}$ of Euclidean volume at most $\Delta(4\Delta)^3$.

Set $A_{st}\equiv\iota^{-1}(K_{st})$. Local change of variables gives
$\operatorname{Vol}_{\pi^*h}(A_{st})\le
\operatorname{Vol}_{\widetilde h}(K_{st})$.
Every point of $W(c_{st})$ has a lift in $A_{st}$. Partition $A_{st}$
into disjoint Borel pieces in countably many injective covering charts
as in Lemma~\ref{lem:fixed-tip-volume}. Their images are Borel and
each has the volume of its own piece. Subadditivity for their union yields
\[
 \operatorname{Vol}_h(S)\le\operatorname{Vol}_h(\pi A_{st})
 \le\operatorname{Vol}_{\pi^*h}(A_{st})\le 64D_{\rm vol}\Delta^4 .
\]
This counts points on the base with multiplicity one and requires no
measurability of $W(c_{st})$. The oscillation of
$X^0\circ\iota\circ\widehat\gamma$ on $[a,b)$ tends to zero,
which proves~\eqref{eq:shrinking-swept-volume}.
\end{proof}

\section{A criterion for completeness throughout the class}\label{sec:axial-completeness}

For the backgrounds of page~\pageref{par:standing-background}, put
\begin{equation}\label{eq:axial-background-decomposition}
 N_g^2\equiv-g(\partial_\phi,\partial_\phi),\qquad
 \alpha_g\equiv-\frac{g(\partial_\phi,\cdot)}{N_g^2},\qquad
 S_{{\rm ax},g}\equiv g+N_g^2\alpha_g^2.
\end{equation}
The form $S_{{\rm ax},g}$ is positive semidefinite with kernel $\R\partial_\phi$.
In the Carter coordinates it has the form
\[
 \alpha_g=d\phi+\Omega_g(r,\theta)\,dt,\qquad
 S_{{\rm ax},g}=\kappa_g\,dt^2+(\vartheta^1)^2+(\vartheta^2)^2,
 \qquad \kappa_g>0.
\]
The orbit determinant gives
\begin{equation}\label{eq:axial-background-time-coefficient}
 N_g^2\kappa_g
 =-\det\bigl(g|_{\operatorname{span}\{T,\partial_\phi\}}\bigr)
 =\frac{A(r)B(\theta)\sin^2\theta}{\XiC^2}.
\end{equation}
The right-hand side extends to the ring. Set
\[
 c_g\equiv\min_{(r,\theta)\in Q_*}\frac{A(r)B(\theta)\sin^2\theta}{\XiC^2}>0,
\]
where $Q_*$ is the closed transverse rectangle of Section~\ref{new-ns-section}. The bound is common to its copies in the changed blocks. At the ring
$\Sigma N_g^2\to a^2\mathfrak G/\XiC^2>0$.

For a general Lorentzian metric $h$ and a timelike field $Y$ put
\begin{equation}\label{eq:positive-momentum-forms}
 N_Y^2\equiv-h(Y,Y),\quad
 \mathcal K_Y(h)\equiv N_Y^2h+h(Y,\cdot)^2,\quad
 \mathcal Q_Y(h)\equiv N_Y^2h+2h(Y,\cdot)^2 .
\end{equation}
The decomposition into $\R Y$ and its $h$-orthogonal complement shows that
$\mathcal K_Y\ge0$ with kernel $\R Y$ and that $\mathcal Q_Y$ is positive
definite. For a unit timelike vector $u$ with $p\equiv h(u,Y)$,
\[
 N_Y\le |p|,\qquad
 \mathcal K_Y(u,u)=p^2-N_Y^2,\qquad
 \mathcal Q_Y(u,u)=2p^2-N_Y^2 .
\]
A bound on $p$ therefore bounds the $\mathcal Q_Y$-norm of $u$. For
$Y=X=\partial_\phi$ we write $\mathcal K_\phi=\mathcal K_X$ and $\mathcal Q_\phi=\mathcal Q_X$; these are quadratic forms, distinct from the Carter constant of~\eqref{eq:K-definition}. We use the decomposition
\begin{equation}\label{eq:axial-metric-decomposition}
 h=-N^2\alpha^2+S_{\rm ax},\qquad
 N^2\equiv-h(Y,Y),\quad \alpha\equiv-h(Y,\cdot)/N^2,\quad
 S_{\rm ax}\equiv\mathcal K_Y(h)/N^2 .
\end{equation}
Since $\alpha(Y)=1$ and $\ker S_{\rm ax}=\R Y$, a convex combination of two such triples
$(N^2,\alpha,S_{\rm ax})$ defines again a Lorentzian metric for which the axial field is
timelike.

\paragraph{Time orientation of the deformed metrics.}
\label{par:deformation-time-orientation}
Choose the same future sign of $\partial_\phi$ for $h$ and $g$ on each
connected $D_b$. Since $h=g$ at its boundary, this agrees with the
exterior orientation. Convexity of the future cones and local finiteness
give a global future timelike field by a partition of unity.

\subsection{Weighted time integrals}

Write $D=\bigcup_{b\in\mathcal I}D_b$, with $\mathcal I\ne\varnothing$.

\begin{lemma}[Confinement to a single block]\label{lem:finite-time-block-localization}
Let $h$ be a $C^2$ Lorentzian metric agreeing with $g$ outside $D$, and
let $\gamma:[0,S)\to\Mcar$ be a unit timelike geodesic of $h$ with $S<\infty$.
Suppose $|h(\dot\gamma,\partial_\phi)|$ is bounded whenever $\gamma$ meets
$\partial D$. Then either $\gamma$ eventually stays outside $D$, or a
terminal segment lies in one changed block with $r\in J$ for some
$J\Subset I_0$. The bound on the momentum holds in particular for
axisymmetric $h$. Only the values of the momentum along $\gamma$ enter
this hypothesis.

If every ring block is changed, the same alternatives hold for affinely
parametrized null geodesics on finite intervals with the stated bound on
the boundary momentum.
\end{lemma}

\begin{proof}
Let $p\equiv h(\dot\gamma,\partial_\phi)$ and let $L_0$ bound $|p|$ initially and on $\partial D$. Give the coordinate vectors on $\partial D$ the Euclidean norm. The least eigenvalue $\lambda_\partial$ of $\mathcal Q_\phi(g)$ has a positive lower bound there. Indeed the coefficients depend only on $(r,\theta)$, the transverse boundary is compact, and the axial field is timelike there. At a boundary point $h=g$, so
\[
 \lambda_\partial|\dot\gamma|^2\le 2p^2-N_g^2\le2L_0^2.
\]
Equations~\eqref{eq:E-L} and~\eqref{eq:K-definition} now give common bounds $E_*,L_*,K_*$ for $|E|,|L|,\Kc$ on all exterior excursions. Enlarge them to include the initial excursion. The axial gap~\eqref{eq:axial-background-tube} gives $\Sigma\ge\delta_0=\min\{\sigma,c_{\rm ax}/(1+L_*^2)\}>0$ there.

Enclose $[r_-,r_+]$ in the interior of $J\Subset I_0$ and let $\ell=\operatorname{dist}([r_-,r_+],\partial J)>0$. Set $H_J=\max_J(r^2+a^2)$, $P_*=H_J E_*+|a|\XiC L_*$, $A_0=\min_J A$, and $B_0=\min B$. The separated equations give
\begin{equation}\label{eq:exterior-clock-speeds}
 |\dot r|\le C_r\equiv P_*/\delta_0,\qquad
 |\dot t|\le C_t\equiv\delta_0^{-1}\left(H_J P_*/A_0+
 \frac{|a|}{B_0}(\XiC L_*+|a|E_*)\right).
\end{equation}
For the radial estimate use $\Kc\ge0$ and $A>0$ on $J$. Thus an excursion starting on $\partial D$ takes at least $\ell/C_r$ to reach
$\partial J$ when $C_r>0$, and stays over $J$ when $C_r=0$. Thus at most
finitely many excursions reach $\partial J$ in $[0,S)$. If $\gamma$
keeps returning to $D$, its terminal segment stays over $J$ in one
block by Lemma~\ref{lem:global-Killing}. For axisymmetric $h$ the momentum
$p$ is conserved everywhere.

For null geodesics the boundary identity is
$\mathcal Q_\phi(g)(\dot\gamma,\dot\gamma)=2p^2$. Since every ring block is
changed, the exterior excursions have a common lower bound for $\Sigma$.
The same argument with the separated null equations gives the alternatives.
\end{proof}

In~\eqref{eq:intro-barrier-and-time}, choose $R_*>0$ so the punctured tube
$\{\Sigma<R_*^2\}$ lies in each changed rectangle. For
$w_b\in C^0(\R,(0,1])$ the class $\mathscr B_{\mathbf w}$ requires
radii $R_{b,j}<R_*$ decreasing to zero with
\begin{equation}\label{eq:separating-axial-barriers}
 \inf_{D_b\cap\{\Sigma=R_{b,j}^2\}}N\longrightarrow\infty,
 \qquad N^2\equiv-h(\partial_\phi,\partial_\phi),
\end{equation}
where the infimum includes all orbit coordinates in block $b$. For every
$\epsilon>0$ there must also exist $c_{b,\epsilon}>0$ with
\begin{equation}\label{eq:barrier-time-control}
 \mathcal K_\phi(h)\ge c_{b,\epsilon}w_b(t)\,dt^2
 \quad\hbox{on }D_b\cap\{\Sigma\ge\epsilon\}.
\end{equation}
If all the weights are equal to one function $w$ we write $\mathscr B_w$.

\begin{theorem}[Completeness in the axisymmetric class]
\label{thm:axial-barrier-completeness}
Let $w_b:\R\to(0,1]$ be continuous for each $b\in\mathcal I$, and put
$\mathbf w\equiv(w_b)_{b\in\mathcal I}$. The following are equivalent.
\begin{enumerate}[label=\textup{(\roman*)}]
\item Every metric in $\mathscr B_{\mathbf w}$ is timelike geodesically
complete.
\item Every metric in $\mathscr B_{\mathbf w}$ is $C^0$-inextendible.
\item In every changed block,
\begin{equation}\label{eq:barrier-time-integrals}
 \int_0^\infty\sqrt{w_b(t)}\,dt=\infty,
 \qquad
 \int_{-\infty}^0\sqrt{w_b(t)}\,dt=\infty,
 \qquad b\in\mathcal I.
\end{equation}
\end{enumerate}
When these conditions hold, every connected cover of a metric in
$\mathscr B_{\mathbf w}$ is timelike geodesically complete and
$C^0$-inextendible.
\end{theorem}

\begin{proof}
\emph{Step 1. Sufficiency of the integral condition.}
Assume~\eqref{eq:barrier-time-integrals}. Let $\gamma$ be a unit timelike
geodesic with a finite right endpoint. Its axial momentum $L$ is
constant. By Lemma~\ref{lem:finite-time-block-localization}, a terminal
segment either lies in the background, in which case it continues by
Theorem~\ref{thm:general-completeness}, or stays over $J\Subset I_0$ in one
changed block $b$.

In the latter case, choose $R_{b,j}$ smaller than the initial
$\sqrt\Sigma$ of the terminal segment and with $\inf N>|L|$ on its
shell. Along the part of $\gamma$ in $D_b$ we have $N\le|L|$. Since
the whole shell is contained in $D_b$, continuity gives
$\Sigma\ge\epsilon\equiv R_{b,j}^2$, including outside $D_b$.
Inside $D_b$, $c_{b,\epsilon}w_b\dot t^{\,2}\le L^2-N^2$. Outside it, use~\eqref{eq:exterior-clock-speeds}. Since $w_b\le1$, the primitive $W_b(t)\equiv\int_0^t\sqrt{w_b(v)}\,dv$ satisfies
\[
 |W_b(t(s))-W_b(t(s_0))|\le (S-s_0)
 \max\{|L|/\sqrt{c_{b,\epsilon}}, C_t\},
 \qquad s_0\le s<S .
\]
Both divergent integrals in~\eqref{eq:barrier-time-integrals} make $W_b$ proper. The resulting bounded interval for $t$, together with $\Sigma\ge\epsilon$, places the part of the geodesic in $D_b$ in a compact regular coordinate region. If $\lambda_h>0$ is the least eigenvalue of $\mathcal Q_\phi(h)$ there relative to the coordinate norm, then $|\dot\gamma|^2\le 2L^2/\lambda_h$ in $D_b$. Lemma~\ref{lem:modified-continuation} gives continuation. Time reversal
gives continuation at the other end. The covering assertion and
$C^0$-inextendibility follow from Corollary~\ref{cor:general-C0}.

\emph{Step 2. Interpolation and the topology of the class.}
We record a feature of the class and the construction needed for the converse. Every deformation can be joined to $g$ through metrics obeying the same weights, even when one integral is finite. Interpolate the axial splittings on $D$ by
\begin{align}\label{eq:barrier-contraction}
 N_{\mathsf y}^2&=(1-\mathsf y)N^2+\mathsf y N_g^2,
 &\alpha_{\mathsf y}&=(1-\mathsf y)\alpha+\mathsf y\alpha_g,\nonumber\\
 S_{{\rm ax},\mathsf y}&=(1-\mathsf y)S_{\rm ax}+\mathsf y S_{{\rm ax},g},
 &h_{\mathsf y}&=-N_{\mathsf y}^2\alpha_{\mathsf y}^2+S_{{\rm ax},\mathsf y}.
\end{align}
The lower bound $N_{\mathsf y}^2\ge\min\{N^2,N_g^2\}$ preserves the
shell condition. By~\eqref{eq:axial-background-time-coefficient},
\[
 N_{\mathsf y}^2S_{{\rm ax},\mathsf y}\ge
 \bigl((1-\mathsf y)^2c_{b,\epsilon}+\mathsf y^2c_g\bigr)w_b(t)dt^2 .
\]
The splittings have the same two-jets as the exterior metric at
$\partial D$. By local finiteness the interpolation is continuous in
the compact-open $C^2$ topology. It gives a strong deformation retraction
to $g$, also on the union of classes satisfying
\eqref{eq:barrier-time-integrals}.

\emph{Step 3. The finite-integral case.}
Suppose now that $w\equiv w_{b_0}$ satisfies $\int_0^\infty\sqrt w\,dt<\infty$.
For any $\delta>0$, averaging local constants by a smooth partition of
unity gives a smooth function $\widetilde w$ with
\begin{equation}\label{eq:smooth-clock-majorant}
 w\le\widetilde w\le(1+\delta)w.
\end{equation}
Choose transverse disks $U_0\Subset U_1\Subset U_2$ in the interior
of the rectangle of block $b_0$, away from the ring. Use a cutoff
supported in $U_2$ and equal to one on $U_1$ to interpolate as in
\eqref{eq:barrier-contraction} from the background splitting to
$(C,d\phi,K\widetilde w\,dt^2+dr^2+d\theta^2)$. Take positive constants
$C\ge\sup_{U_2}N_g^2$ and $K\ge\sup_{U_2}\kappa_g$. The interpolated
metric has $N^2\ge N_g^2$ and $S_{\rm ax}\ge\kappa_g w\,dt^2$. It agrees with
$g$ near the ring and belongs to $\mathscr B_{\mathbf w}$. On the
inner cylinder it is
\begin{equation}\label{eq:flat-clock-cylinder}
 h=-C\,d\phi^2+K\widetilde w(t)\,dt^2+dr^2+d\theta^2.
\end{equation}
The coordinate $u(t)\equiv\sqrt K\int_0^t\sqrt{\widetilde w}\,dv$
has finite upper endpoint $u_+$. Attach a product
$I\times Y=(u_+-e,u_++e)\times U_0\times\mathbb S^1$ along $u<u_+$ using
\begin{equation}\label{eq:clock-extension-metric}
 \widetilde h=du^2+dr^2+d\theta^2-C\,d\phi^2.
\end{equation}
To see that the graph of the gluing map is closed, consider a sequence
converging in both pieces. Its transverse limit lies in $U_0$, so by
Lemma~\ref{lem:global-Killing} the old limit lies in block $b_0$.
There $t$ is continuous, and $t\to\infty$ as $u\uparrow u_+$, so the
new limit has $u<u_+$. The two limits then agree under the coordinate
change. The quotient is Hausdorff since the gluing is open and its graph
is closed. It is connected and second countable, and the added slice
makes the extension proper.
The unit timelike lines $\dot u=v>0$, $\dot\phi=\sqrt{(1+v^2)/C}$
at fixed transverse position reach the added slice in proper time
\begin{equation}\label{eq:clock-extension-lifetime}
 \frac{\sqrt K}{v}\int_{t_0}^\infty\sqrt w\,dt
 \le S(t_0)\le\frac{\sqrt{(1+\delta)K}}{v}\int_{t_0}^\infty\sqrt w\,dt .
\end{equation}
Reversing $t$ treats the case $\int_{-\infty}^0\sqrt w\,dt<\infty$.
This metric shows that failure of (iii) implies failure of both (i) and (ii).

\emph{Step 4. Extension on a cover.}
On a connected cover, let $\widehat Y$ be the preimage of the overlap
slice $\{u_0\}\times Y$. Lifting straight $u$-segments
\cite[\S1.3]{Hatcher2002} identifies the lifted overlap with
$(u_+-e,u_+)\times\widehat Y$. Attaching $I\times\widehat Y$ extends the
covering map in the old evenly covered charts and the new product charts.
The quotient is Hausdorff and second countable. It is connected since
each new cylinder meets the old cover. The lifted timelike lines reach
the new slice in the same proper time.
\end{proof}

We next replace conservation of the axial momentum by the differential
bound in~\eqref{eq:intro-osgood-axial-control}.

\begin{proposition}[Osgood control of the axial momentum]
\label{prop:osgood-axial-class}
Let $\Phi:[0,\infty)\to(0,\infty)$ be continuous and nondecreasing with
$\int_1^\infty ds/\Phi(s)=\infty$. The equivalence of (i), (ii) and (iii)
in Theorem~\ref{thm:axial-barrier-completeness} and its completeness and
inextendibility conclusions on connected covers hold with
$\mathscr B_{\mathbf w}^{\Phi}$ in place of $\mathscr B_{\mathbf w}$.
At each point of $D$, condition~\eqref{eq:intro-osgood-axial-control}
is equivalent to
\begin{equation}\label{eq:axial-conformal-killing-characterization}
 \mathcal L_{\partial_\phi} h=2\sigma h,\qquad |\sigma|\le\Phi(N).
\end{equation}
In particular, $N^{-2}h$ is axisymmetric on $D$.
\end{proposition}
\begin{proof}
For $p\equiv h(\dot\gamma,\partial_\phi)$, the geodesic equation gives
$2p'=(\mathcal L_{\partial_\phi}h)(\dot\gamma,\dot\gamma)$. Thus
$|p'|\le\Phi(N)\le\Phi(|p|)$ on $D$ and $p'=0$ elsewhere. For
$G(v)\equiv\int_0^v ds/\Phi(s)$, $G(|p|)$ is locally absolutely continuous
with derivative bounded in modulus by one almost everywhere. Since
$G(\infty)=\infty$, $p$ stays bounded on finite intervals. Step~1 of
Theorem~\ref{thm:axial-barrier-completeness} now applies with $\sup|p|$
in place of the conserved momentum. Its Step~3 supplies an axisymmetric
extendible member whenever a clock integral is finite.

At a point of $D$, fix an orthonormal frame with timelike $e_0$ and put
$S\equiv\mathcal L_{\partial_\phi} h$. For each spatial unit vector $v$,
let $u_t\equiv\cosh t\,e_0+\sinh t\,v$. Since $S(u_t,u_t)$ is bounded,
division by $e^{2|t|}$ and passage to $t\to\pm\infty$ give
$S(e_0\pm v,e_0\pm v)=0$. Hence $S(e_0,v)=0$ and
$S(v,v)=-S(e_0,e_0)$. Polarization gives $S=2\sigma h$, where
$2\sigma=-S(e_0,e_0)$. The bound on unit timelike vectors then reduces
to $|\sigma|\le\Phi(N)$, proving the equivalence. Moreover,
$\partial_\phi(N^2)=2\sigma N^2$, so
$\mathcal L_{\partial_\phi}(N^{-2}h)=0$.

The inclusion $\mathscr B_{\mathbf w}\subset\mathscr B_{\mathbf w}^\Phi$
is strict. Indeed, let $h=e^{2f}g$ where $f$ is supported in a compact
subset of the interior of $D$ and $\partial_\phi f$ is nonzero somewhere.
Then $\sigma=\partial_\phi f$. Scaling $f$ down gives
$|\partial_\phi f|\le\Phi(N)$, because $\Phi(N)$ is bounded away from zero
on the support. Here $N=e^fN_g$ and $\mathcal K_\phi(h)=e^{4f}\mathcal K_\phi(g)$. The factor is one on all sufficiently small shells. Multiplication of each background time constant by $\inf e^{4f}>0$ gives the required time estimate on the whole rectangle.
\end{proof}

\begin{proof}[Proof of Theorem~\ref{thm:main-C0-deformations}]
For divergent integrals~\eqref{eq:intro-two-clocks}, apply
Proposition~\ref{prop:osgood-axial-class} on the spacetime and its covers.
For a finite integral, the axisymmetric member of
Theorem~\ref{thm:axial-barrier-completeness}, Step~3, extends smoothly across
a slice reached in finite proper time.

\end{proof}

\subsection{The shell condition}
\label{subsec:shell-condition}

The following examples give the sharpness of the shell condition in
Theorem~\ref{thm:axial-barrier-completeness}.

\begin{proposition}[Sharpness of the shell condition]\label{prop:shell-sharp}
\begin{enumerate}[label=\textup{(\alph*)}]
\item There is a smooth stationary axisymmetric metric $h$ on $\Mcar$
agreeing with $g$ outside $D$, with timelike axial field on $D$ and
\begin{equation}\label{eq:filled-ring-time-bound}
 \mathcal K_\phi(h)\ge c\,dt^2\quad\text{on }D,\qquad c>0.
\end{equation}
This metric admits a proper smooth Lorentzian extension and is timelike
geodesically incomplete. It satisfies all defining conditions of
$\mathscr B_{\mathbf w}$ for every $\mathbf w$ except
\eqref{eq:separating-axial-barriers}.
\item Let $f:(0,\infty)\to(0,\infty)$ be $C^2$ and equal to one on
$[R_*^2,\infty)$. Set $F\equiv f(\Sigma)$ in the changed blocks and
$F\equiv1$ elsewhere. If
\begin{equation}\label{eq:shell-dichotomy}
 \limsup_{x\downarrow0}\frac{f(x)}{x}=\infty,
\end{equation}
then $Fg\in\mathscr B_{\mathbf w}$ for every $\mathbf w$. In particular,
$Fg$ and its connected covers are timelike geodesically complete and
$C^0$-inextendible. If~\eqref{eq:shell-dichotomy} fails, the shell
condition is the only defining condition of $\mathscr B_{\mathbf w}$
that fails. From each equatorial point of a changed tube
$\{0<\Sigma<R_*^2\}$, a unit timelike geodesic reaches the ring in
finite proper time.
\end{enumerate}
For instance, if $f(x)=x^\beta$ near zero, then $Fg$ is timelike geodesically
complete if and only if $\beta<1$.
\end{proposition}

\begin{proof}
(a) In one changed block take $0\le\chi\le1$ smooth, supported where
$\Sigma<R_*^2$ and equal to one where $\Sigma\le R_0^2<R_*^2$.
In the splitting $h=-N^2\alpha^2+S_{\rm ax}$ interpolate $(N_g^2,\alpha_g,S_{{\rm ax},g})$
linearly, with weight $\chi$, to $(C,d\phi,K\,dt^2+dr^2+d\theta^2)$,
where $C,K>0$. Both transverse forms have kernel $\mathbb R\partial_\phi$,
and $\alpha(\partial_\phi)=1$, so $h$ is Lorentzian. It equals $g$
outside the tube. By~\eqref{eq:axial-background-time-coefficient},
\[
 N^2S_{\rm ax}\ge\bigl((1-\chi)^2c_g+\chi^2 CK\bigr)dt^2
 \ge\tfrac12\min(c_g,CK)\,dt^2 .
\]
The coefficients are constant on the inner punctured disk. Glue in the
full $(r,\theta)$ disk times $\mathbb R_t\times\mathbb S^1_\phi$ by the
identity. If a sequence of identified points converges in both pieces, its
old limit has $\Sigma>0$, so the two limits are identified. The gluing graph
is closed and the open gluing is Hausdorff and second countable as in
Theorem~\ref{thm:axial-barrier-completeness}. In the inner cylinder, the
equatorial lines of fixed $t$ with $\dot r=\mp v$ and
$\dot\phi=\sqrt{(1+v^2)/C}$, $v>0$, are unit timelike geodesics reaching
the added cylinder in finite proper time.

(b) On the tube $\Sigma N_g^2$ is bounded above and below by positive
constants. Thus $N^2=f(\Sigma)N_g^2$ gives separating shells exactly
under~\eqref{eq:shell-dichotomy}. In either case
$\mathcal K_\phi(Fg)=F^2\mathcal K_\phi(g)\ge
c_g\inf_{x\ge\epsilon} f(x)^2\,dt^2$ where $\Sigma\ge\epsilon$.
The infimum is positive since $f$ is positive and equals one for large $x$.
When~\eqref{eq:shell-dichotomy} holds,
Theorem~\ref{thm:axial-barrier-completeness} applies with unit weights.

Otherwise $f(x)\le C_0x$ on $(0,R_*^2)$. Reflection in the equator
preserves $Fg$, so the equator is totally geodesic. For equatorial
vectors $\xi$ write $E=-h(\xi,T)$, $L=h(\xi,\partial_\phi)$.
The coframe~\eqref{eq:collapsing-coframe} gives
\begin{equation}\label{eq:equatorial-momenta}
 \XiC L-aE=-f(r^2)|r|\sqrt{B(\pi/2)}\,\vartheta^3(\xi),\qquad
 E=\frac{f(r^2)\sqrt A}{|r|}\vartheta^0(\xi)
 \quad\text{if }\vartheta^3(\xi)=0 .
\end{equation}
Choose $E=(1+C_0\max_{|r|\le R_*}A)^{1/2}$ and $\XiC L=aE$.
These momenta uniquely determine the orbit velocities,
$\dot t=(r^2+a^2)E/(f(r^2)A)$, $\dot\phi=a\XiC E/(f(r^2)A)$.
Unit timelike normalization becomes
\begin{equation}\label{eq:equatorial-radial-equation}
 f(r^2)^2\dot r^{\,2}=E^2-A(r)f(r^2)/r^2\ge1 .
\end{equation}
There is therefore an inward unit initial vector at each
$r=\varepsilon r_1$, $\varepsilon=\pm1$, $0<r_1<R_*$. Conservation of
the Killing momenta keeps the sign of $\dot r$ fixed. The geodesic stays
in the tube. If $|r|$ had a positive limit at a finite endpoint, all
velocities would be bounded and Lemma~\ref{lem:escape} would give
continuation. The radial equation gives the proper time to the ring as
\[
 \int_0^{r_1}\frac{f(x^2)\,dx}{\sqrt{E^2-A(\varepsilon x)f(x^2)/x^2}}
 \le C_0r_1^3/3 .
\]
The same geodesic lifts to an inextendible geodesic on every cover.
For $f(x)=x^\beta$ near zero, condition~\eqref{eq:shell-dichotomy} is
$\beta<1$.
\end{proof}

In (b), $\XiC L=aE$ and the bounded ratios $dt/dr,d\phi/dr$ give finite
orbit limits at the ring. It suffices that $F=f(\Sigma)\le C_0\Sigma$ in
one tube. Part (a) uses a nonconformal interpolation.

\paragraph{Three regimes in a power family.}
In every ring block take the same smooth cutoff $0\le\upsilon(x)\le1$,
equal to one near $x=0$ and zero for $x\ge\rho/2$, with the collar
of~\eqref{eq:transverse-class} chosen so that $\rho<R_*^2$.
Write $x=\Sigma$ and fix $\ell>0$. For $\mu<0$ set
$f_\mu(x)\equiv1-\upsilon(x)+\upsilon(x)(\ell^2/x)^\mu$. For $\mu\ge0$
set $f_\mu(x)\equiv1+\upsilon(x)(\ell^2/x)^\mu$. Take $F=f_\mu(\Sigma)$
in these blocks and one elsewhere. All these metrics are globally
$C^0$-inextendible on the base and on every connected cover by
Theorem~\ref{thm:global-direct}, since $k=g_\perp$ and $f_\mu$ has a
positive minimum on each closed annulus. Their geodesics distinguish
three ranges.
\begin{enumerate}[label=\textup{(\roman*)}]
\item If $\mu\le-1$, then $f_\mu(x)/x$ is bounded near zero.
Proposition~\ref{prop:shell-sharp}\textup{(b)} gives an incomplete
equatorial timelike geodesic on each side of every ring. The equatorial
principal null approaches also have finite affine length.
\item If $-1<\mu<1/2$, then $f_\mu(x)/x\to\infty$. The same proposition
gives timelike completeness, while every equatorial principal approach
has finite affine length at the ring.
\item If $\mu\ge1/2$, all timelike and all null geodesics are complete.
The timelike conclusion again follows from the shell condition.
For the null conclusion, $F\ge1$ and every ring block is changed,
so the all-geodesic assertion follows from
Corollary~\ref{cor:bounded-below-conformal-null} and the power test below.
\end{enumerate}
In each range the null affine lengths used here are given by
Corollary~\ref{cor:principal-power-log}. The same geodesic conclusions
hold on every connected cover.

\section{Conformal deformations and null completeness}\label{sec:maxwell}

\subsection{Criteria for completeness}
\label{subsec:conformal-causal-completeness}

For $x\ge1$ define the radial potentials of a full Carter extension by
\[
 W_\pm(x)\equiv\frac{A(\pm x)}{(x^2+a^2)^2},\qquad
 W_\pm^-(x)\equiv\max\{-W_\pm(x),0\}.
\]
At each radial end we consider the condition
\begin{equation}\label{eq:exact-null-radial-end-condition}
 \limsup_{x\to\infty}W_\pm(x)=+\infty
 \quad\text{or}\quad
 \int_1^\infty\frac{dx}{\sqrt{1+W_\pm^-(x)}}=\infty.
\end{equation}
The bound $A^-(r)\le C(1+|r|^6)$ implies
\eqref{eq:exact-null-radial-end-condition}. In particular, this condition holds
for the coefficients in~\eqref{eq:KNAdS-specialization}.

Let $T_0$ and $\Phi_0$ be the primitives in~\eqref{eq:EF-primitives} that vanish
at $r=0$. Since $A(0)>0$, they are analytic on some interval $|r|<r_0$. Near the
ring an equatorial principal null geodesic is parametrized by
\[
 r\longmapsto
 (t_0+\sigma T_0(r),r,\pi/2,\phi_0+\sigma\Phi_0(r)),
\]
where $\sigma=1$ for the outgoing family and $\sigma=-1$ for the incoming
family. For a positive factor $F$ we call
\begin{equation}\label{eq:conformal-principal-integrals}
 \int_0^{r_0}\!F\bigl(t_0+\sigma T_0(r),r,\pi/2,
                 \phi_0+\sigma\Phi_0(r)\bigr)\,dr,
 \qquad
 \int_{-r_0}^{0}\!F\bigl(t_0+\sigma T_0(r),r,\pi/2,
                 \phi_0+\sigma\Phi_0(r)\bigr)\,dr
\end{equation}
the two \emph{half-clocks} of $F$ at the phase $(t_0,\phi_0)$ in the family
$\sigma$. Divergence of either integral is independent of the small radius
$r_0$.

\begin{lemma}[Finite affine ends of null geodesics]
\label{lem:null-finite-endpoints}
Let $g$ be a full Carter extension with positive gap. The following are
equivalent.
\begin{enumerate}[label=\textup{(\roman*)}]
\item Both radial ends satisfy~\eqref{eq:exact-null-radial-end-condition}.
\item Every nonconstant affinely parametrized null geodesic of $g$ approaches a
ring at each finite endpoint of its maximal domain.
\end{enumerate}
A null geodesic approaching a ring is equatorial and principal on a terminal
segment. In block coordinates it satisfies
\begin{equation}\label{eq:principal-null-ring-equations}
 \theta=\frac\pi2,\qquad \XiC L=aE,\qquad \Kc=0,\qquad
 \dot r=\varepsilon|E|,\qquad
 \dot t=\frac{E(r^2+a^2)}{A(r)},\qquad
 \dot\phi=\frac{a\XiC E}{A(r)},
 \quad E\ne0.
\end{equation}
The generators of every horizon, including a multiple horizon, are affinely
complete.
\end{lemma}

\begin{proof}
For $\mu_{\rm geo}=0$, Proposition~\ref{prop:Carter-integral} and Corollary~\ref{cor:separated-system} give
\begin{equation}\label{eq:null-separation-completion}
 \Kc=Bp_\theta^2+\frac{J^2}{B\sin^2\theta}\ge0,\qquad
 \Sigma^2\dot r^2=P^2-A\Kc,\qquad
 \Sigma^2\dot\theta^2=B\Kc-\frac{J^2}{\sin^2\theta}.
\end{equation}
These equations apply across axes and horizons. If $\liminf\Sigma=0$,
Proposition~\ref{prop:null-ring-contrast} gives $\Kc=0$, $\XiC L=aE$,
$E\ne0$, and $\theta=\pi/2$. The remaining equations give
\eqref{eq:principal-null-ring-equations}. At a horizon $P(r_h)=Er_h^2\ne0$,
so the geodesic continues in a regular horizon chart. Since $A(0)>0$, the
orbit coordinates have finite limits at the ring.

Suppose that both ends satisfy~\eqref{eq:exact-null-radial-end-condition}.
For $\Kc=0$, $|\dot r|$ is bounded on $|r|\ge1$. For $\Kc>0$ we have
\[
 W_\pm(|r|)\le\Kc^{-1}\big(E-a\XiC L/(r^2+a^2)\big)^2,
 \qquad |\dot r|^2\le C(1+W_\pm^-(|r|)).
\]
The first inequality rules out escape through levels at which $W_\pm$ is
arbitrarily large. The second bounds the affine derivative of the radial
integral in~\eqref{eq:exact-null-radial-end-condition}, so divergence of that
integral also rules out escape in finite affine time. Thus $r$ is bounded at a
finite affine end.

Away from the ring, $\dot r$ is bounded, so $r$ has a limit and the Mino
parameter stays finite. If the limit lies off a horizon, the time and angular
speeds are bounded, and Lemma~\ref{lem:escape} gives continuation. At a horizon
with $P(r_h)\ne0$ one uses
$(P+\varepsilon\sqrt R)/A=\Kc/(P-\varepsilon\sqrt R)$ in the regular branch, as
in Lemma~\ref{lem:noncritical-horizon}. Suppose $P(r_h)=0$ and $\Kc>0$. If the
root is multiple, then $|\dot r|\le C|r-r_h|$, so the geodesic cannot reach it
in finite affine time. At a simple root,
$R=-A'(r_h)\Kc(r-r_h)+O((r-r_h)^2)$. The fixed nonzero sign of
$r_{\xi\xi}=R'/2$ rules out infinitely many block changes, and the
bifurcation chart of Lemma~\ref{lem:critical-horizons} gives continuation.
Finally, if $P(r_h)=\Kc=0$ on a block approach, then $J=0$ and
$\theta=\theta_0$. This gives $P(r_h)=E(r_h^2+a^2\cos^2\theta_0)$, forcing
$E=L=0$ and a zero tangent.

A null geodesic contained in a horizon is a generator. For every root $r_h$
put $H_h\equiv r_h^2+a^2$, $\Omega_h\equiv a\XiC/H_h$,
$Y_h\equiv T+\Omega_h\partial_\phi$ and $\kappa_h\equiv A'(r_h)/(2H_h)$.
Writing $\Sigma_h\equiv r_h^2+a^2\cos^2\theta$, the ingoing chart gives
$Y_h^\flat=(\Sigma_h/H_h)dr$ and
$d(g(Y_h,Y_h))=-A'(r_h)\Sigma_h\,dr/H_h^2$ on the horizon.
The Killing identity gives $\nabla_{Y_h}Y_h=\kappa_hY_h$, with the opposite
sign on the outgoing branch. At a multiple root the full Eddington time is
affine. At a simple root, $Y_h=\kappa_h V\partial_V$ on $U=0$, and
$Y_h=-\kappa_h U\partial_U$ on $V=0$. The coordinate tangents are parallel
along the generators, including at zero by continuity. The parameters range
over $\mathbb R$ by~\eqref{eq:simple-star-domain}.

For the converse, suppose the condition fails at one end. Then $W_\pm$ is
bounded above on a tail, and the integral in
\eqref{eq:exact-null-radial-end-condition} is finite. On that tail choose
$L=0$, $\Kc=1$, and $E>0$ with $E^2>1+\max(0,\sup W_\pm)$. The inequality
$B-a^2E^2\sin^2\theta>0$ near an axis gives polar initial data. The separated
angular Hamiltonian continues because the polar cotangent momenta stay
bounded. With the outward radial sign,
\begin{equation}\label{eq:null-radial-escape-clock}
 \frac{ds}{dx}=\frac{\Sigma}{(x^2+a^2)\sqrt{E^2-W_\pm(x)}}
 \asymp(1+W_\pm^-(x))^{-1/2},\qquad x\equiv|r|.
\end{equation}
Each crossed horizon is noncritical, and the roots have no finite
accumulation point. Start the geodesic beyond $D$. It goes to $|r|=\infty$
in finite affine time and cannot have an endpoint in $\Mcar$, since $r$ is
globally defined.
\end{proof}

\begin{corollary}[Null completeness for factors bounded away from zero]
\label{cor:bounded-below-conformal-null}
Let $g$ be a full Carter extension with positive gap whose radial ends
satisfy~\eqref{eq:exact-null-radial-end-condition}. Let $F$ be a $C^2$ function
on $\Mcar$ with $F\ge c>0$. Then $Fg$ is null geodesically complete if and
only if both integrals in~\eqref{eq:conformal-principal-integrals} diverge at
every ring, for every phase and in both families. The same equivalence holds
on each connected cover.
\end{corollary}

\begin{proof}
If $s$ is a background null affine parameter, then
$d\widetilde s=F\,ds$ is the conformal affine measure. Since $F\ge c$,
geodesic ends of infinite background affine length remain complete.
Lemma~\ref{lem:null-finite-endpoints} identifies the other ends as equatorial
and principal with $ds=|dr|/|E|$ in the length integral. Each phase, radial
side, and family occurs. The affine length to the deleted ring is the
corresponding integral in~\eqref{eq:conformal-principal-integrals} divided by
$|E|$. These parameters are preserved by lifting to a connected cover.
\end{proof}

Return to the charged rotating coefficients~\eqref{eq:KNAdS-specialization}
and fix a nonempty collection of changed blocks. Let $F>0$ be $C^2$ and equal
to one outside $D$. In each changed block $b$ suppose that there is a
continuous function $f_b:\R\to(0,1]$ such that
\begin{equation}\label{eq:conformal-proper-clock}
 F(t,r,\theta,\phi)\ge f_b(t)\quad\hbox{on }D_b,
 \qquad
 \int_0^\infty f_b(t)\,dt
 =\int_{-\infty}^0f_b(t)\,dt=\infty.
\end{equation}
The lower bound $f_b$ may tend to zero at either end of the time axis.

\begin{theorem}[Completeness of conformal deformations]
\label{thm:conformal-causal-completeness}
Let $h=Fg$, where $F$ satisfies~\eqref{eq:conformal-proper-clock}.
\begin{enumerate}[label=\textup{(\roman*)}]
\item The metric $h$ is null geodesically complete if and only if every ring
block is changed and both integrals in~\eqref{eq:conformal-principal-integrals}
diverge at every ring, for every phase and in both principal families.
\item Suppose a continuous nondecreasing function
$\Psi:[0,\infty)\to(0,\infty)$ satisfies
\begin{equation}\label{eq:conformal-angular-growth}
 |\partial_\phi(\log F)|\le2\Psi(N_h)\quad\hbox{on }D,
 \qquad N_h^2\equiv-Fg(\partial_\phi,\partial_\phi),
 \qquad \int_1^\infty\frac{du}{\Psi(u)}=\infty.
\end{equation}
Then $h$ is timelike geodesically complete and $C^0$-inextendible. In
particular, this holds for every axisymmetric $F$ satisfying
\eqref{eq:conformal-proper-clock}.
\end{enumerate}
Both claims hold on every connected cover. The source-free Maxwell field
of $g$ remains source-free for $h$.
\end{theorem}

\begin{proof}
Under the change $h=Fg$ the axial norm and forms satisfy
\begin{equation}\label{eq:conformal-axial-estimates}
 N_h^2=FN_g^2,\qquad \mathcal K_\phi(h)=F^2\mathcal K_\phi(g),\qquad
 \mathcal Q_\phi(h)=F^2\mathcal Q_\phi(g).
\end{equation}
Since $\mathcal L_{\partial_\phi}h=\partial_\phi(\log F)h$, the axial momentum
$p\equiv h(\dot\gamma,\partial_\phi)$ of an affinely parametrized geodesic
satisfies
\begin{equation}\label{eq:conformal-momentum-evolution}
 \dot p=\tfrac12\partial_\phi(\log F)h(\dot\gamma,\dot\gamma).
\end{equation}
Thus $p$ is constant along null geodesics. Along a unit timelike geodesic let
$z\equiv(1+p^2)^{1/2}$. On $D$, $z\ge |p|\ge N_h$. By
\eqref{eq:conformal-angular-growth} and monotonicity of $\Psi$, the absolute
derivative of $\int_1^z du/\Psi(u)$ along the geodesic is at most one.
The primitive is proper, so $p$ stays bounded on every finite interval.

Consider a finite endpoint of a timelike geodesic satisfying the bound on
$p$, or of a null geodesic when every ring block is changed.
Lemma~\ref{lem:finite-time-block-localization} either gives a tail outside
$D$ or confines a tail to one changed block $b$ with $r\in J$ for a compact interval $J\Subset I_0$. In the former case
Theorem~\ref{thm:KNAdS-completeness} or Lemma~\ref{lem:null-finite-endpoints}
continues the background geodesic, and first-jet matching gives continuation
for $h$. In the latter case we use
\begin{equation}\label{eq:conformal-uniform-clock-coefficient}
 \mathcal K_\phi(g)\ge\frac{AB\sin^2\theta}{\XiC^2}dt^2\ge c_gdt^2
 \qquad\text{on }D_b,
\end{equation}
with $c_g$ from Section~\ref{sec:axial-completeness}. It follows that $\sqrt{c_g}f_b(t)|\dot t|\le|p|$ on $D_b$. On the
exterior excursions the localization lemma bounds $|\dot t|$. Hence
$\int_0^t f_b(v)\,dv$ has bounded speed along the entire tail.
By~\eqref{eq:conformal-proper-clock}, $t$ stays bounded and $F\ge c>0$ there.
For a unit timelike geodesic the inequality $cN_g^2\le p^2$ keeps the tail
away from the ring. On the resulting compact part of $D_b$ the identity
$\mathcal Q_\phi(h)(\dot\gamma,\dot\gamma)=2p^2-N_h^2$ bounds the tangent.
Lemma~\ref{lem:modified-continuation} gives continuation, and
Theorem~\ref{thm:Minguzzi-Suhr} gives $C^0$-inextendibility.

For a $g$-affine null parameter $s$, the conformal connection gives
$\nabla^h_{\dot\gamma}\dot\gamma=(d\log F/ds)\dot\gamma$, so
\begin{equation}\label{eq:conformal-null-parameter}
 \widetilde s(s)\equiv\int_{s_0}^sF(\gamma(v))\,dv
\end{equation}
is an affine parameter for $h$. Since $F$ is bounded below on the tail,
a finite endpoint for $\widetilde s$ has finite $s$. The geodesic continues
if it reaches a regular point. At the ring
Lemma~\ref{lem:null-finite-endpoints} gives its affine length as
$|E|^{-1}$ times the corresponding integral
in~\eqref{eq:conformal-principal-integrals}. Each side, family, and phase
occurs, and every unchanged ring has incomplete principal geodesics.
This proves (i).

For the Maxwell assertion put $x\equiv a\cos\theta$,
$\chi\equiv dt-a\sin^2\theta\,d\phi/\XiC$, and
$\zeta\equiv a\,dt-(r^2+a^2)d\phi/\XiC$. Differentiation of the local potential
$-(Qr\chi+\mathsf P\cos\theta\,\zeta)/\Sigma$ gives
\[
 \mathcal F_{Q,\mathsf P}=\mathcal E\,dr\wedge\chi+
 \mathcal B\sin\theta\,d\theta\wedge\zeta,\qquad
 \mathcal E+i\mathcal B=(Q+i\mathsf P)/(r+ix)^2 .
\]
With the orientation $dt\wedge dr\wedge d\theta\wedge d\phi$, the Hodge star
interchanges the displayed area forms with signs $-,+$, respectively.
It follows that $*_g\mathcal F_{Q,\mathsf P}=\mathcal F_{\mathsf P,-Q}$, so both
$\mathcal F_{Q,\mathsf P}$ and $*_g\mathcal F_{Q,\mathsf P}$ are closed.
The polar forms $\sin^2\theta\,d\phi$ and
$\sin\theta\,d\theta\wedge d\phi$ are smooth. In Eddington coordinates the
radial poles cancel in $dr\wedge\chi$ and in $\zeta$. At a bifurcation
sphere $dr\wedge dv$ and $(r-r_h)dv$ are smooth by~\eqref{eq:UV-r}.
The field and its dual therefore extend throughout the atlas.
On two-forms in dimension four,
\begin{equation}\label{eq:conformal-Maxwell-star}
 *_h\mathcal F=*_g\mathcal F
\end{equation}
since the volume factor $F^2$ cancels the two inverse metric factors.
Finally, lifting preserves the affine lengths. Applying
Theorem~\ref{thm:Minguzzi-Suhr} on each cover gives its inextendibility
whenever the timelike conclusion holds.
\end{proof}

\begin{corollary}[Affine length at the charged ring]\label{cor:principal-power-log}
In the charged rotating spacetime~\eqref{eq:KNAdS-specialization}, let
$F>0$ be $C^2$. Fix a ring block, a limiting phase
$(t_0,\phi_0)\in\R\times\mathbb S^1$, a radial side, and either of the two
equatorial principal families. Write $x=|r|$. Suppose that on this ray,
for $x$ sufficiently small and some $\ell>0$ and $\alpha,\beta\in\R$,
$F$ is bounded above and below by positive constant multiples of
\[
 H(x)\equiv (\ell/x)^{2\alpha}\bigl[\log(\ell/x)\bigr]^{-\beta}
 \qquad\text{or of}\qquad 1+H(x).
\]
The ray has infinite affine length at the ring for $Fg$ exactly when
\[
 \alpha>\tfrac12\qquad\text{or}\qquad
 \alpha=\tfrac12\ \text{ and }\ \beta\le1 .
\]
This criterion applies separately at every such choice and to each lift
of the ray.
\end{corollary}
\begin{proof}
On the equator $\Sigma=r^2$. For the principal data $\XiC L=aE$,
$\Kc=0$, the charged radial equation gives $P=Er^2$ and
$\Sigma^2\dot r^2=E^2r^4$. Thus $|\dot r|=|E|$.
By~\eqref{eq:principal-null-ring-equations}, division of the orbit
velocities by $\dot r$ gives $(dt/dr,d\phi/dr)=
\sigma((r^2+a^2)/A,a\XiC/A)$, $\sigma=E/\dot r=\pm1$.
Since $A(0)=a^2+q^2>0$, these derivatives integrate from either side
with arbitrary limiting phase. The affine measure
of~\eqref{eq:conformal-null-parameter} is therefore
$F\,dx/|E|$ in absolute value on each approach. In particular, choosing
unit absolute Killing energy introduces no further constant.
The constant term in $1+H$ has finite integral on a bounded interval.
With $y=\log(\ell/x)$ the remaining integral is a positive constant
times
\[
 \int^{\infty} e^{(2\alpha-1)y} y^{-\beta}\,dy .
\]
It diverges for $2\alpha>1$ and converges for $2\alpha<1$. At equality
it diverges exactly for $\beta\le1$, logarithmically in $y$ at $\beta=1$.
The two-sided comparison proves both implications. A covering local isometry
preserves the affine measure, and an interior limit upstairs would project
to one at the deleted ring.
\end{proof}

For example, fix $\ell>0$, $\alpha\ge0$ and $\beta\in\R$. In every ring
block let
\[
 F\equiv1+\upsilon(\Sigma)(\ell^2/\Sigma)^\alpha
       [\log(e+\ell^2/\Sigma)]^{-\beta},
\]
with the preceding cutoff, and let $F=1$ elsewhere. On every equatorial
principal ray the logarithm is asymptotic to $2\log(\ell/x)$, so the
comparison with $1+H$ holds in both families at every phase on either
side. The charged polynomial $A$ has degree at most four, so both radial ends
satisfy~\eqref{eq:exact-null-radial-end-condition}. Since $F\ge1$,
Corollary~\ref{cor:bounded-below-conformal-null} gives the same necessary
and sufficient condition for completeness of all null geodesics on the
full spacetime and each connected cover. The factors are axisymmetric, and
Theorem~\ref{thm:conformal-causal-completeness}\textup{(ii)} with
$f_b=1$ gives timelike completeness for every $\alpha,\beta$.

\section{A restriction from the Einstein-Maxwell equations}\label{sec:slab-main}
The conformal changes below preserve the two source-free Maxwell equations by~\eqref{eq:conformal-Maxwell-star}. Requiring the coupled field equations as well puts a stronger restriction on the metric.

\begin{proposition}[Conformal electrovacua fixed outside a radial slab]\label{prop:slab-main}
Let $J=[-d_-,d_+]$ lie compactly in the component of $\{A>0\}$ containing zero, with $d_\pm>0$. Suppose $F>0$ is $C^2$ and agrees with one off the regions over $J\times[\alpha,\pi-\alpha]$ in the changed blocks, for $0<\alpha<\pi/2$. If $Fg$ solves the source-free Einstein-Maxwell equations with a real Maxwell field at the given cosmological constant, then $F=1$. The conclusion holds on each connected cover.
\end{proposition}
\begin{proof}
Fix an outgoing principal ray at a nonaxial, nonequatorial latitude.
In the outgoing coordinates of~\eqref{eq:ingoing-metric} its tangent is
$k=\partial_r$. Since $g_{rr}=0$ and the $r$ row is independent of $r$,
$\Gamma^\mu_{rr}=0$. Thus $r$ is affine along this regular crossing.
In block coordinates $dt(k)=(r^2+a^2)/A$ and $d\phi(k)=a\XiC/A$.
For the forms $\chi,\zeta$ used in Section~\ref{sec:maxwell}, one has
$\zeta(k)=0$, $\chi(k)=\Sigma/A$, and
$g(k,\cdot)=-\chi+(\Sigma/A)\,dr$. Hence
$\iota_k\mathcal F_{Q,\mathsf P}=-\mathcal E\,g(k,\cdot)$.
The background Einstein-Maxwell equation gives $\operatorname{Ric}_g(k,k)=0$.

Write $u\equiv F^{-1/2}$. Contracting the four-dimensional conformal
Ricci formula with $k$ eliminates the terms proportional to $g$ and gives
\[
 \operatorname{Ric}_{Fg}(k,k)=\operatorname{Ric}_g(k,k)
     -2\nabla^2(-\log u)(k,k)+2\bigl(d\log u(k)\bigr)^2
     =2u^{-1}\frac{d^2u}{dr^2}.
\]
For the Maxwell field of $Fg$, its contraction with $k$ annihilates
$k$ by antisymmetry. The squared norm of this covector is the sum
of its two squared spacelike screen components. The null contraction
of the coupled equation is a positive multiple of that norm, so
$u''\ge0$. The crossing extends to both sides of $J$, where $u=1$.
Consequently $u'$ is nondecreasing and vanishes at both ends of $J$,
which forces $u=1$ throughout. Every point at such a latitude lies on
one of these crossings. On a cover, lift the crossing through the
chosen point to both exterior intervals and apply the same argument.
Density of these latitudes and continuity give the assertion everywhere.
\end{proof}

\section{Timelike geodesics ending at prescribed ring phases}
\label{sec:ring-prescription}\label{sec:incomplete}

Fix $J\equiv[-d_-,d_+]\Subset I_0$, $d_\pm>0$, and $0<\alpha<\pi/2$.
In the chosen ring blocks let $D_J$ lie over
$J\times[\alpha,\pi-\alpha]$, with the ring deleted.
For each such block $b$ fix a closed subset $S_b$ of the phase cylinder
$\R\times\mathbb S^1$. The phase of an equatorial principal approach is
the limiting pair $(t,\phi)$ at $r=0$. The two choices of radial side and
the two signs in~\eqref{eq:conformal-principal-integrals} give four approaches
at each phase. In an unchanged block put $S_b=\varnothing$.

\subsection{A timelike complete seed for the null prescription}

\begin{proposition}[Realization on a compact interval in the ring block]
\label{prop:expanded-ring-support}
There exists a smooth $F_0\ge1$, equal to one off $D_J$, for which
$F_0g$ is timelike geodesically complete. At each phase of $S_b$ all four
principal approaches are complete, and at every other phase all four are
incomplete. The same assertions and $C^0$-inextendibility hold on every
connected cover with the data pulled back.
\end{proposition}
\begin{proof}
Choose a smooth $f_b$ on each phase cylinder with $0\le f_b\le1$, zero set
$S_b$, and $|\partial_t f_b|+|\partial_\phi f_b|\le1$. To obtain it,
exhaust the open complement by countably many coordinate balls with
compact closure in the complement. Choose nonnegative compactly supported
bumps positive on smaller balls which still cover it. Sum the bumps
with positive coefficients bounded in absolute value, after multiplication
by their $C^n$ norms, by $2^{-n}$ for the $n$th bump. Rescaling gives the
stated bounds. One may take $f_b=0$ on a fully prescribed block and $f_b=1$
on a block with empty prescription.

Let $V=V(r,\theta)$ be smooth on the punctured rectangle, with $0<V\le1$,
$V=1$ on exterior collars and $V=\Sigma^{3/2}$ in a sufficiently small
punctured tube about the ring. For example, interpolate between
$\Sigma^{3/2}$ and one by a smooth transverse cutoff supported in
$\{\Sigma<1\}$ inside the rectangle. One can also vary $V$ on the
rest of the rectangle, subject to the same bounds and collar condition.
Choose $0\le\chi(\Sigma)\le1$ equal to one near zero, with support in an
interior tube where $N_g\equiv\sqrt{-g(\partial_\phi,\partial_\phi)}
\ge m>0$. With the primitives $T_0,\Phi_0$ normalized to vanish at
zero, set
\begin{equation}\label{eq:expanded-support-recovery}
 z\equiv(t-T_0(r),\phi-\Phi_0(r)),\qquad
 u_0\equiv V+(1-V)\chi f_b(z),\qquad F_0\equiv u_0^{-2}.
\end{equation}
Here and below the angular coordinate in a phase is taken modulo $2\pi$.
Set $F_0=1$ elsewhere. The collars and local finiteness of the blocks
give a smooth factor on the spacetime. On an outgoing equatorial ray
$z$ is constant. On an incoming ray at phase $z_0$, we have
$z=z_0-2(T_0,\Phi_0)=z_0+O(r)$. If $f_b(z_0)=0$, nonnegativity gives
$df_b(z_0)=0$, so $u_0=O(|r|^3)$ on the outgoing ray and
$u_0=O(r^2)$ on the incoming ray. Each integral of $F_0\,|dr|$ to the ring
diverges on either side. At any other phase $u_0$ has positive limit,
and the integral is finite. Equation~\eqref{eq:conformal-null-parameter}
identifies these integrals with the unit-energy affine lengths.

For timelike completeness, let $v$ be the unit tangent to an
$h_0\equiv F_0g$ geodesic, with proper time $\ell$, and
$p_Y\equiv h_0(v,Y)$ for $Y=T,\partial_\phi$. The momentum equation is
$p_Y'=Yu_0/u_0$. Its right-hand side is supported in the tube where
$N_g\ge m$ and satisfies
\begin{equation}\label{eq:expanded-support-momenta}
 |p_T'|+|p_\phi'|\le u_0^{-1}\le m^{-1}N_{h_0}
       \le m^{-1}|p_\phi|
\end{equation}
there. Elsewhere both derivatives vanish. Gronwall's inequality
therefore bounds $P\equiv |p_T|+|p_\phi|$ by a constant $P_*$ on any
finite proper-time interval, in either direction. In the inner tube
$N_g\le N_{h_0}\le |p_\phi|$. The charged axial
bound~\eqref{eq:axial-background-tube} then gives $\Sigma\ge\delta>0$
in every changed block along the geodesic, with $\delta$ independent of
the block.

The remainder of $D_J$ may extend beyond the region where the axial
field is timelike. The orbit matrix $g_{\rm orb}$ in $(t,\phi)$ has
determinant $-AB\sin^2\theta/\XiC^2$. Its inverse has bounded operator
norm $C$ on the compact transverse rectangle with
$\{\Sigma<\delta\}$ removed. Thus $|(\dot t,\dot\phi)|\le C P_*$
by $F_0\ge1$. Timelike normalization gives
\[
 F_0\Sigma(\dot r^2/A+\dot\theta^2/B)
 =-1-p_T\dot t-p_\phi\dot\phi ,
\]
which bounds both transverse velocities on $D_J$. The boundary
velocities bound the constants $E,L,\Kc$ on the intervening
background segments, including an initial one after enlargement of
the bounds. On those segments~\eqref{eq:axial-background-tube} bounds
$\Sigma$ away from zero as well. Choose
$J\Subset\operatorname{int}J_1\Subset I_0$. On the part over $J_1$,
the radial equation~\eqref{eq:separated-r-theta} bounds $|\dot r|$.
Hence a background excursion from $D_J$ to $\partial J_1$ uses a fixed
positive proper time. A terminal background geodesic continues by
Theorem~\ref{thm:general-completeness}. Otherwise a tail lies in a
single block over $J_1$. On its background portions
\eqref{eq:t-phi-first-order} and~\eqref{eq:theta-bound} bound $\dot t$
and the round angular speed up to the axes. The estimates in $D_J$
now give bounded $t$ and a relatively compact terminal tangent lift.
Lemma~\ref{lem:escape} extends the geodesic. Timelike completeness and
all null affine lengths lift, and Theorem~\ref{thm:Minguzzi-Suhr}
applies separately on the base and on each cover.
\end{proof}

\subsection{The conformal correction}

Write $s\equiv |r|$, $\Omega_0\equiv\XiC/a$, and
$X_{\Omega_0}\equiv T+\Omega_0\partial_\phi$. On a fixed radial side and
for $\sigma\in\{-1,1\}$ consider an equatorial arc $\Gamma$ with
\begin{equation}\label{eq:horizontal-arc-ode}
 (t',\phi')=\sigma(1+\varrho)(T_0',\Phi_0'),\qquad \varrho>0,
\end{equation}
where the prime denotes differentiation in $r$. Substitution of
$T_0'=(r^2+a^2)/A$ and $\Phi_0'=a\XiC/A$ into~\eqref{eq:carter-metric}
gives
\begin{align}
 g(\Gamma_r,\Gamma_r)&=-s^2(2\varrho+\varrho^2)/A,
 & g(\Gamma_r,X_{\Omega_0})&=0,\nonumber\\
 g(\Gamma_r,T)&=-\sigma(1+\varrho),
 & g(\Gamma_r,\partial_\phi)&=\sigma a(1+\varrho)/\XiC .
 \label{eq:horizontal-orbit-momenta}
\end{align}
Indeed $a\,dt-(r^2+a^2)d\phi/\XiC$ vanishes on $\Gamma_r$, and
$dt-a\,d\phi/\XiC$ takes the value $\sigma(1+\varrho)s^2/A$ there.

\begin{lemma}[A prescribed timelike geodesic tail]\label{lem:arc-correction}
Let $h_0=F_0g$, let the smooth arc~\eqref{eq:horizontal-arc-ode} lie in
$\{F_0>1\}$ for $0<s\le s_1$, and let $\mathcal U$ be any open tube
about it inside this set and $\operatorname{int}D_J$. Given a positive
continuous function $\eta$ on the spacetime and $0<s_2<s_1$, there
exists a smooth $w$ supported in $\mathcal U$ with
$|w|<\min\{\eta/2,s,(\log F_0)/2\}$ on its support.
In the metric $e^{2w}h_0$ the inner arc $0<s\le s_2$ is a unit timelike
geodesic in its original $h_0$-proper time and $w=0$ there.
\end{lemma}
\begin{proof}
Parametrize by $h_0$-proper time and write $v$ for the unit tangent and
$\mathfrak b=\nabla^{h_0}_v v$ for its acceleration.
The transverse coordinates are
$y=(t-t_\Gamma(s),\phi-\phi_\Gamma(s),\theta-\pi/2)$ with a local angular
difference. Since $h_0(\mathfrak b,v)=0$, there are smooth coefficients
$c_i(s)$ with $\mathfrak b^\flat=-\sum_i c_i(s)\,dy_i$ along the arc.
Let $\chi_0(s)$ equal one on $(0,s_2]$ and zero near $s_1$.
Take a smooth cutoff $\chi_1$ supported in the open unit ball and equal
to one near zero, both cutoffs valued in $[0,1]$. Put
\[
 w(s,y)\equiv\chi_0(s)\chi_1(y/b(s))\sum_i c_i(s)y_i .
\]
On each compact dyadic interval in $(0,s_1]$ the width has a positive
upper bound that ensures the closed tube lies in $\mathcal U$ and
$b|c|$ is smaller than the three required upper bounds throughout the
tube. A smooth positive width $b$ subordinate to these bounds is
obtained from a locally finite partition of unity on slightly enlarged
intervals, with each coefficient smaller than every bound for intervals
meeting its support. Extend $w$ by zero off the tube. On the inner arc
$w=0$, $dw(v)=0$ and $dw=-\mathfrak b^\flat$. Consequently
\[
 \nabla^{e^{2w}h_0}_v v
 =\mathfrak b+2dw(v)v-h_0(v,v)\operatorname{grad}_{h_0}w=0 .
\]
\end{proof}

\begin{lemma}[Positive factors at the boundary]\label{lem:positive-factor-boundary}
Let $h$ be a Lorentzian metric on $M$ and $H>0$ continuous. Suppose
that for some $c>0$ and every $\delta>0$ the set
$\{x\in M:|H(x)-c|\ge\delta\}$ is compact. Then $h$ has a proper
continuous Lorentzian extension if and only if $Hh$ does. The equivalence
also holds for their pullbacks to a finite-sheeted cover.
\end{lemma}
\begin{proof}
For any embedding in Definition~\ref{def:C0-extension} extend $H$ by
$c$ on the complement of the image. Each of the displayed compact
sets has closed image in the Hausdorff target. Its complement is
therefore a neighborhood of every added point and on it the extended
factor differs from $c$ by less than $\delta$. The factor is continuous
and positive at every such point. Multiplication or division gives the
desired extension with the same embedding. A finite-sheeted covering
projection is proper and preserves the compact-set hypothesis under
pullback.
\end{proof}

\begin{corollary}[Timelike incomplete, continuously inextendible metrics]
\label{cor:incomplete-prescribed-class}
For the interval, support, and closed sets above, mark any nonempty
finite or countable collection of pairs $(b,z)$ with $z\in S_b$.
There exists a smooth $F\ge1$ equal to one off $D_J$ for which $Fg$
is $C^0$-inextendible and its complete principal approaches at the
ring are precisely those prescribed, on both sides and in both families.
At each mark four unit timelike geodesic ends of finite proper time
reach the ring, one asymptotic in direction to each principal approach.
Along each end the momentum of $X_{\Omega_0}$ vanishes and
$|Fg(\dot\gamma,\partial_\phi)|\to\infty$.
All these conclusions persist for the pullback of this metric to any
connected finite-sheeted cover. On any chosen connected cover the
conclusions hold for a factor constructed there, with the lifted null
prescription and one selected lift of each of the four tails at each mark.
\end{corollary}
\begin{proof}
Take the complete seed from Proposition~\ref{prop:expanded-ring-support}.
Equation~\eqref{eq:expanded-support-recovery} shows $F_0^{-1/2}\to0$
on every approach to the ring whose orbit coordinates tend to a mark.
On each side of each mark, and with each sign $\sigma$, take
\begin{equation}\label{eq:incomplete-fixed-speed}
 1+\varrho=\sqrt{1+A(r)s^2/F_0(t,r,\pi/2,\phi)}.
\end{equation}
Since $F_0\ge1$, the right-hand side of the orbit
equation~\eqref{eq:horizontal-arc-ode} extends continuously to $r=0$.
The local existence theorem for a continuous ordinary differential
equation gives an arc with the assigned limiting orbit coordinates.
The arc is smooth for $s>0$. Equations~\eqref{eq:horizontal-orbit-momenta}
and~\eqref{eq:incomplete-fixed-speed} give
\[
 \left|\frac{d\ell}{dr}\right|=s^2,\qquad
 h_0(v,X_{\Omega_0})=0,\qquad
 |h_0(v,\partial_\phi)|=
 \frac{|a|(1+\varrho)F_0}{\XiC s^2}.
\]
The proper time from radius $s$ to the ring is $s^3/3$, and the
axial momentum diverges. Since $\varrho\to0$, the four directions
tend to the respective principal directions.

Enumerate the marks. For mark $j$ shorten its tails until
$F_0>1$ and $\Sigma<2^{-j}$ throughout. At the same mark on a given
side, the signs in~\eqref{eq:horizontal-arc-ode} give distinct limiting
time slopes. Tails of different marks in one block have distinct orbit
limits. Each new group can therefore be shortened to avoid the finitely
many previous tails. With the outer endpoints included, the tails
are closed in the ring-deleted spacetime. They form a locally finite
family because $\Sigma$ is continuous and positive there. In a compatible
distance choose pairwise disjoint open tubes, each restricted to the
points closer to its own tail than to the closed union of the others.
Shrink them inside $\{F_0>1,\ \Sigma<2^{-j}\}\cap\operatorname{int}D_J$.
They can be taken simply connected by choosing transverse balls along
each interval, with continuously varying radius. They are locally finite.

Choose a continuous $0<\eta\le1$ vanishing at infinity, for instance
$\eta=(1+e)^{-1}$ for a nonnegative proper exhaustion $e$.
Apply Lemma~\ref{lem:arc-correction} in each tube and set
$w=\sum_iw_i$, $H=\exp(2w)$, and $F=HF_0$. The supports are disjoint,
so $|\log H|\le\eta$, $F\ge1$, and the sum is smooth. The selected
inner arcs are now timelike geodesics with the stated momenta and proper
time. Their finite ends have no limit in the spacetime, since
$\Sigma\to0$. The two affine measures $F\,|dr|$ and $F_0\,|dr|$
are uniformly comparable on all principal rays. The null prescription
is therefore preserved. The compact-set hypothesis of
Lemma~\ref{lem:positive-factor-boundary} holds for $H$ with $c=1$.
It transfers the global inextendibility of the seed to $Fg$, including
on finite-sheeted covers. The timelike ends lift and projection rules
out an interior endpoint of any lift.

On a chosen connected cover pull back the complete seed. Lift one of
the simply connected tubes at each selected tail, with the choice made
independently for each tail. These lifts are disjoint and locally finite:
any point has a neighborhood whose projection meets only finitely many of
the original tubes. Carry out the same correction in those lifts with
a positive gauge $\eta$ vanishing at infinity on the cover itself.
Every lifted principal affine measure remains comparable to that of
the lifted seed. The boundary-factor argument now applies upstairs.
\end{proof}

The prescription fixes the null affine behavior while the first derivative
of the new factor along each selected tail fixes its timelike acceleration.
The global extension conclusion here uses the boundary value of the ratio
of the two factors.

\section{The charged ring and global inextendibility}\label{sec:direct-obstruction}

In this section every homotopy fixes the two actual tips of its reference
path. Its slices are co-directed and piecewise $C^1$, with pauses allowed.
We first treat visits to the ring. The transverse class admits a closed
timelike detour; the mixed and helical classes admit a sweep of infinite
four-volume. A geodesic with a finite proper-time end separated from the
rings continues in the source. Combining these alternatives with boundary
access proves Theorem~\ref{thm:global-direct}.

\subsection{A closed timelike detour on the full collar}

Work first in the base collar. The proof uses translations of the stationary and angular coordinates to move a path while preserving the cones of $g$. The conformal factor will enter only after the path homotopy has been lifted to the given cover.

\begin{proof}[Proof of Proposition~\ref{thm:direct-main}]
Reverse the axial coordinate if necessary and take $a>0$. Put
$x\equiv r$, $y\equiv a\cos\theta$, so that the transverse collar is the punctured disk $0<x^2+y^2<\rho$. We measure orbit displacements in the real plane $(t,\psi)$ before projecting $\psi\equiv\phi/\XiC$ modulo $2\pi/\XiC$. With
\[
 z\equiv y^2/a^2,\qquad \tau\equiv dt-a\,d\psi,\qquad
 \alpha\equiv\tau+az\,d\psi,\qquad \beta\equiv a\tau-x^2d\psi ,
\]
formula~\eqref{eq:carter-metric} reads
\begin{equation}\label{eq:charged-loop-cone}
 \Sigma g=-A\alpha^2+B(1-z)\beta^2
       +\Sigma^2\left(\frac{dx^2}{A}+\frac{dy^2}{a^2(1-z)B}\right).
\end{equation}
The transverse terms are positive definite, and $\alpha\wedge\beta=-\Sigma\,dt\wedge d\psi$. Thus $\alpha$ has a strict sign on each component of the nonzero causal cone. We first treat curves directed into $\alpha>0$, the component containing $T$.

\emph{Two orbit cones.}
Let $\eta_a\equiv(\sqrt{a^2+q^2}-a)/2$. Since $\eta_a>0$, we may shrink the collar so that $\sqrt A\ge a+\eta_a$ and $\sqrt{B(1-z)}<2$, with $B(1-z)$ bounded away from zero. For a point of transverse radius $R\equiv\sqrt\Sigma$ put
\[
 z_{\rm disk}\equiv(0,R),\qquad z_{\rm eq}\equiv(\epsilon R,0),\qquad
 \epsilon\equiv\min\{1/2,\sqrt{\eta_a/(16a)}\}.
\]
The point $z_{\rm disk}$ belongs to a regular disk by Lemma~\ref{lem:determinant}. Set $c_1^{\rm loop}\equiv1/8$, $c_2^{\rm loop}\equiv1/4$ and take the two orbit vectors
\[
 \omega_i\equiv c_i^{\rm loop} R^2/a,\qquad Y_i\equiv(a-\omega_i)\partial_t+\partial_\psi.
\]
At $z_{\rm disk}$ one has $az=R^2/a$, $\alpha(Y_i)=(1-c_i^{\rm loop})R^2/a$ and $\beta(Y_i)=-a\omega_i$. Since
$\sqrt{A(0)}(1-c_i^{\rm loop})>2ac_i^{\rm loop}$, the negative square in~\eqref{eq:charged-loop-cone} dominates and both $Y_i$ are future timelike. At $z_{\rm eq}$, $\alpha(-Y_i)=\omega_i$, $\beta(-Y_i)=a\omega_i+\epsilon^2R^2$ and $B(1-z)=1$. Our choice gives $\epsilon^2R^2\le \eta_a \omega_1/2$, so
\[
 \sqrt{A(\epsilon R)}\,\omega_i\ge (a+\eta_a)\omega_i>a\omega_i+\epsilon^2R^2 .
\]
Both $-Y_i$ are future timelike there. The covectors $(d\psi,\tau)$ take the values $(1,-\omega_i)$ on $Y_i$, and $\omega_2-\omega_1=R^2/(8a)$.

\emph{Timelike lifts of a transverse path.}
Write $x_*$ for the point of the base collar at which the detour is to be inserted. Join its transverse projection to $z_{\rm disk}$ along a shortest arc of the circle of radius $R=\sqrt{\Sigma(x_*)}$. Continue by a quarter of that circle to $(R,0)$ and along the positive radius to $z_{\rm eq}$. Fix one such path $w:[0,1]\to\mathbb R^2$, piecewise parametrized with bounded speed, and a parameter $d$ at the first join. Its length is at most $(3\pi/2+1)R$, and $\epsilon R\le |w|\le R$ throughout. The same bounds hold on the way back.

Choose a constant $H_{\rm loop}>0$ with $AH_{\rm loop}^2>\max\{1/A,1/[a^2(1-z)B]\}$ on the collar. On the path and on its reverse, for transverse velocity $v=(\dot x,\dot y)$, prescribe
\begin{equation}\label{eq:charged-loop-lift}
 \beta=0,\qquad \alpha=H_{\rm loop}\Sigma|v|,\qquad
 \dot\psi=aH_{\rm loop}|v|,\qquad \dot t-a\dot\psi=H_{\rm loop}x^2|v|.
\end{equation}
Here the first two forms are evaluated on the lifted tangent. These equations agree since $a^2z+x^2=\Sigma$. Equation~\eqref{eq:charged-loop-cone} gives a future timelike tangent wherever $v\ne0$, and pauses where $v=0$. For the combined outward and return paths let $\Delta_\psi\equiv\Delta\psi$ and $\Delta_\tau\equiv\Delta t-a\Delta\psi$. Then
\[
 0<\Delta_\psi=aH_{\rm loop}\int |v|\,ds=O(R),\qquad
 0\le \Delta_\tau=H_{\rm loop}\int x^2|v|\,ds=O(R^3).
\]
In particular $\Delta t=a\Delta_\psi+\Delta_\tau=O(R)$. The upper bounds hold for every partial trip, uniformly in the original orbit coordinates. Set
\begin{equation}\label{eq:charged-loop-cancel}
 b_2\equiv\frac{\Delta_\tau+\omega_1\Delta_\psi}{\omega_2-\omega_1}>0,\qquad b_1\equiv-\Delta_\psi-b_2<0 .
\end{equation}
Both coefficients are $O(R)$. Insert $b_2Y_2$ at the outward visit to $z_{\rm disk}$ and $b_1Y_1$ at $z_{\rm eq}$, each as a constant velocity over unit time. Both pieces are future timelike. Their combined $(d\psi,\tau)$ displacement is $(b_1+b_2,-\omega_1b_1-\omega_2b_2)=(-\Delta_\psi,-\Delta_\tau)$. The detour therefore returns to the original values of $t$ and $\psi$ as real coordinates. Its transverse projection retraces $w$. It is nonconstant even when the initial point projects to $z_{\rm disk}$.

\emph{Insertion with fixed endpoints.}
We first vary the excursion based at $x_*$, allowing its orbit endpoint to move. In the first stage traverse $w|_{[0,v]}$ and its reverse with the lifts~\eqref{eq:charged-loop-lift}, as $v$ increases from zero to one. In the second stage retain the entire transverse round trip and multiply both orbit insertions in~\eqref{eq:charged-loop-cancel} by $v$, again increasing from zero to one. Translate each succeeding piece in the orbit coordinates to join it to the preceding one. Parametrize the two stages together by $s\in[0,1]$ and call the resulting excursion $B_s$. If $\mathbf d_s\in\R^2$ is its real $(t,\psi)$ displacement, then $\mathbf d_0=\mathbf d_1=0$ and $\sup_s|\mathbf d_s|\le CR$. In the second stage the net displacement is $(1-v)(a\Delta_\psi+\Delta_\tau,\Delta_\psi)$. For joint continuity, use five fixed parameter intervals. In the first stage these traverse $w$ from $0$ to $vd$, pause, traverse from $vd$ to $v$, pause, and return from $v$ to $0$. In the second stage the pauses are filled by the orbit segments. The orbit integrals along every truncated piece vary continuously with its endpoints, including when it collapses.

Fix any $u_0<b$ and a compact interval $I\subset(u_0,b)$ with nonempty interior. Choose a smooth function $\chi$ that rises from zero to one on $I$ and is constant off $I$. Write $\bar\gamma=\pi\circ\gamma$ and choose $x_*=\bar\gamma(u_1)$ with $u_1>\max I$. Denote orbit translation by a real vector $\mathbf d=(d^t,d^\psi)$ by $P_{\mathbf d}$. Follow
\[
       P_{-\chi(u)\mathbf d_s}\bar\gamma(u),\qquad u_0\le u\le u_1,
\]
and append $P_{-\mathbf d_s}B_s$. All these translations exist on the full collar. The two pieces meet at $P_{-\mathbf d_s}x_*$ and the outer endpoints are $\bar\gamma(u_0)$ and $x_*$ for every $s$. Pulling the first tangent back by its translation gives
\[
 \dot{\bar\gamma}(u)-\chi'(u)
           \bigl(\mathbf d_s^t\partial_t+\mathbf d_s^\psi\partial_\psi\bigr).
\]
On $I$ the continuous reference tangents lie strictly inside one timelike cone. By compactness and openness there is a single $\delta>0$ such that for every $u\in I$ and $|\mathbf d_s|<\delta$ the displayed vector is timelike in this component. Outside $I$ the translation is constant on each component. After fixing $I$ and $\chi$ we may choose $u_1$ so late that $CR<\delta$. This gives a continuous fixed-endpoint homotopy of piecewise timelike paths with pauses, starting with the original segment and a terminal pause. If $\alpha(\dot{\bar\gamma})<0$, negate every orbit velocity in the excursion while keeping the transverse path. Formula~\eqref{eq:charged-loop-cone} and the bounds are unchanged, and the same correction uses the negated $\mathbf d_s$.

Lift the homotopy starting with the given segment of $\gamma$. Its two endpoints stay constant because the fibers are discrete. Since $\mathbf d_1=0$, uniqueness of path lifting identifies the first part of the final slice with $\gamma|_{[u_0,u_1]}$. The appended detour is therefore closed on the cover. Its transverse projection is a backtrack and its real orbit displacement vanishes, regardless of how the cover lifts an individual axial orbit. Every moving tangent remains timelike in the same component for the given $F\pi^*g$ by pointwise positivity of $F$.

\emph{Confinement in an extension chart.}
Suppose now that the image of $\gamma$ under an embedding $\iota$ tends to $p$. Choose coordinates centered at $p$ with Minkowski metric at the origin. By continuity, on the closure of a sufficiently small box $U=\{|X^0|<l,\ |\mathbf X|_\infty<l\}$ in this chart every causal vector satisfies
\begin{equation}\label{eq:charged-chart-bounds}
 |V^{\rm sp}|_\infty\le 2|V^0|,\qquad
 \sqrt{-\widetilde g(V,V)}\le C_U |V^0|.
\end{equation}
Otherwise a sequence of Euclidean unit causal vectors approaching the origin would violate the first bound in the Minkowski limit. The second follows from the first and boundedness of the metric coefficients.

Choose $u_0$ with the embedded tail in the cube of radius $l/16$,
then choose $I$ and $u_1$ as above. Lemma~\ref{lem:fixed-tip-volume}
confines the lifted homotopy to $U$. On its final closed detour
chart time would change strictly between identical endpoints.
\end{proof}

\subsection{Ring visits and continuation on the full spacetime}

\begin{lemma}[Subsequential visits to the rings]\label{lem:ring-visits}
Let $\pi:\widehat{\mathcal M}\to\Mcar$ be a connected cover of a full charged Carter spacetime as in Theorem~\ref{thm:global-direct}, and let $G>0$ be continuous on $\widehat{\mathcal M}$. If a $C^1$ timelike curve $\gamma:[0,b)\to(\widehat{\mathcal M},G\pi^*g)$ satisfies
\[
 \liminf_{u\uparrow b}\Sigma(\pi\gamma(u))=0,
\]
its image has no endpoint under any $C^1$ isometric open embedding into a continuous nondegenerate Lorentzian four-manifold.
\end{lemma}

\begin{proof}
Write $P_{(s,d)}$ for translation by $s$ in $t$ and by $d$ in the real parameter of $\psi=\phi/\XiC$. Its generators are $T$ and $\XiC X$. We first check that this action is defined on the whole intervening path. On a block it translates $(t,\phi)$ by $(s,\XiC d)$ and fixes $r,\theta$. It preserves both regular disks. In the ingoing and outgoing charts the same increments translate $(v,\psi^+)$ and $(u,\psi^-)$, respectively, since the changes of variables in~\eqref{eq:EF-primitives} depend on $r$. On the simple-horizon star it acts by
\[
 (U,V,\varphi_h^\pm)\longmapsto
 (e^{-\kappa_hs}U,e^{\kappa_hs}V,\varphi_h^\pm+\XiC d-\Omega_hs).
\]
This preserves $UV$, the full domain~\eqref{eq:simple-star-domain}, and the bifurcation sphere. At a multiple horizon the two real Eddington times have full range by~\eqref{eq:multiple-star-domains}. An angular shift by $c$ acts on the polar coordinates $\sin\theta\,e^{\pm i\varphi}$ by multiplication by $e^{\pm ic}$, including at the poles. The formulas agree on overlaps by the horizon transitions and Definition~\ref{def:full-extension}(iv). They give an action of $\R^2$ by isometries of $g$. Each element is joined to the identity through isometries and preserves the time orientation.

For $z\in\R^2$ and a point $\hat x$ above $x$, lift $v\mapsto P_{vz}x$, $0\le v\le1$, starting at $\hat x$. This gives a smooth action $\widehat P_z$ on the given cover. Indeed, homotopy lifting gives continuous dependence on $(z,\hat x)$, local covering charts give smoothness, and the straight path to $z+w$ is homotopic with endpoints fixed to the broken path through $z$ in $\R^2$. These maps preserve the oriented cones of $G\pi^*g$ since they lift isometries of $g$ and $G$ is positive. The proof uses the real parameter group on each sheet.

Assume an endpoint. Choose the target box $U$ of~\eqref{eq:charged-chart-bounds}, then $u_0$ so late that the image of the whole reference tail lies in its inner box of radius $l/16$. Choose a compact interval $I\subset(u_0,b)$ of positive length and a smooth cutoff $\chi$ rising from zero to one there. For $\bar\gamma\equiv\pi\gamma$, compactness of $I$ and openness of the chosen timelike component give $\eta>0$ such that
\begin{equation}\label{eq:global-compensation}
 \dot{\bar\gamma}-\chi'(u)(z^t T+\XiC z^\psi X)
\end{equation}
is timelike in the direction of travel on $I$ for every $|z|<\eta$. This choice precedes the selection of the ring visit.

Choose $u_j\uparrow b$ after $I$ with $R_j\equiv\sqrt{\Sigma(\bar\gamma(u_j))}\to0$. Each sufficiently late $q_j\equiv\bar\gamma(u_j)$ belongs to a full collar in some ring block, since $A(0)>0$. The coefficients of~\eqref{eq:charged-loop-cone} are the same in all copies. At one such visit use the family $B_s$ in the proof of Proposition~\ref{thm:direct-main}. Select the sign of $\alpha$ agreeing with $\dot{\bar\gamma}(u_j)$ in this collar and reverse all orbit velocities of the construction if necessary. The preliminary axial reflection used there amounts to using $-X$ and reversing the angular displacement together. In the original real orbit coordinates $B_s$ starts at $q_j$ and ends at $P_{\mathbf d_s}q_j$, with $\mathbf d_0=\mathbf d_1=0$ and $\sup_s|\mathbf d_s|\le C R_j$. In fact the transverse lifts give $\Delta_\psi=O(R_j)$ and $\Delta_\tau=O(R_j^3)$, and~\eqref{eq:charged-loop-cancel} cancels both $\Delta_\psi$ and $\Delta_\tau$ exactly at $s=1$. The sign reversal negates both real displacements. The constant $C$ is independent of the block, stationary time and angle. Take $j$ with $CR_j<\eta$, and keep this visit fixed.

For each $s$, follow $P_{-\chi \mathbf d_s}\bar\gamma$ from $u_0$ to $u_j$, then append $P_{-\mathbf d_s}B_s$. The join is at $P_{-\mathbf d_s}q_j$ and the final point is $q_j$. The local construction remains in its collar because all orbit coordinates are available there. The preceding translated path exists even at horizons and during excursions outside that collar. Its tangent, pulled back by its translation at each $u$, is~\eqref{eq:global-compensation} with $z=\mathbf d_s$ on $I$ and $\dot{\bar\gamma}$ elsewhere. Thus all moving pieces are timelike in the same time direction. The five fixed slots for $B_s$ in the collar proof give joint continuity across the joins and the pauses. Lift this fixed-endpoint homotopy from the actual reference segment upstairs with its terminal pause. Both endpoint paths are constant by discreteness of the fibers. At $s=1$ the prefix is the original lifted segment by uniqueness, so the appended nonconstant detour is closed there. No period of an individual axial orbit upstairs enters this conclusion.

Lemma~\ref{lem:fixed-tip-volume} confines this lifted homotopy to $U$.
Chart time changes strictly on the moving pieces of the final closed
detour, a contradiction.
\end{proof}

\subsection{Transverse deformations on the full spacetime}

\begin{lemma}[Ring visits for the deformed cones]\label{lem:transverse-visits}
Let $h$ satisfy~\eqref{eq:transverse-class} and the support conditions of Theorem~\ref{thm:global-direct}. Let $\pi:\widehat{\mathcal M}\to\Mcar$ be a connected cover. If a $C^1$ timelike curve $\gamma:[0,b)\to(\widehat{\mathcal M},\pi^*h)$ in either time direction satisfies $\liminf_{u\uparrow b}\Sigma(\pi\gamma(u))=0$, it has no endpoint under any $C^1$ isometric open embedding into a continuous Lorentzian four-manifold.
\end{lemma}

\begin{proof}
By Lemma~\ref{lem:ring-visits}, the real orbit action is defined on the full spacetime. It preserves $h$ and its time orientation, since the changed collars and their coefficients are invariant and every translation is joined to the identity. We verify the two estimates needed to apply the fixed-endpoint construction of that lemma.

Use the coordinates of~\eqref{eq:charged-loop-cone}, reversing the axial coordinate for the calculation if $a<0$. On the collar,
\[
 \Sigma F^{-1}h=-A\alpha^2+B(1-z)\beta^2+\Sigma k.
\]
The positive transverse block ensures that $\alpha$ has strict sign on each nonzero causal component. The two pairs of orbit vectors at the disk and equator in Proposition~\ref{thm:direct-main} have unchanged causal character. On its out-and-back transverse path with velocity $v=(\dot x,\dot y)$ we have
\[
 \Sigma k(v,v)\le C_0\Sigma^2
 \bigl(\dot x^2/A+\dot y^2/[a^2(1-z)B]\bigr),\qquad C_0\equiv\max\{1,C\}.
\]
Choose $H$ with $AH^2>C_0\max\{1/A,1/[a^2(1-z)B]\}$ uniformly on the subcollar, including unchanged blocks. Then~\eqref{eq:charged-loop-lift} is timelike wherever $v\ne0$. The bounds on its length and radius give $\Delta_\psi=aH\int|v|=O(R)$ and $\Delta_\tau=H\int x^2|v|=O(R^3)$. Equation~\eqref{eq:charged-loop-cancel} therefore cancels both real displacements and bounds every intermediate translation by $C_1R$ uniformly in the block. Negating the orbit velocities gives the opposite time orientation because the metric has no orbit-transverse terms.

For a putative endpoint, fix the chart and a compact compensating interval on the late tail as in Lemma~\ref{lem:ring-visits}. Strict timelikeness on this interval gives a positive translation margin in~\eqref{eq:global-compensation} before any visit is chosen. The lower limit of $\Sigma$ supplies a later visit with $C_1R$ below that margin. The global action transports the prefix through every intervening block. Lifting its fixed-endpoint homotopy from the actual segment closes the nonconstant detour on the same sheet. Lemma~\ref{lem:fixed-tip-volume} confines it to the chart, where strict change of time on the detour is impossible.

\end{proof}

\subsection{Sweeping four-volume at the ring}
\label{subsec:class-volume}

\begin{proposition}[Volume swept out near the charged ring]\label{prop:class-volume}
Let $M\in\R$, $a\ne0$, $q^2=Q^2+\mathsf P^2>0$,
$\XiC=1+\lambda a^2>0$ and $\Lambda=3\lambda$. On a sufficiently small
full punctured base collar $\mathcal C_\rho$, let $k\equiv g+p$ be
continuous, time-oriented and Lorentzian. Assume the coefficients of
$p$ are independent of $t$ and periodic in $\psi$ with period
$2\pi/\XiC$. Suppose $\|p\|_{\rm op}\le C\Sigma$ for one finite $C$
at every angle in the coordinates $(t,\psi,r,\theta)$
of~\eqref{eq:mixed-class}. All mixed components are allowed.
Let $h\equiv Fk$ for any positive continuous stationary function $F$
on the full collar.

Let $\gamma:[0,b)\to\mathcal C_\rho$ be $C^1$ timelike in either time
direction, with $\liminf_{v\uparrow b}\Sigma(\gamma(v))=0$,
where $b\le\infty$. For each $v_0<b$, there are arbitrarily late
$v_1\in(v_0,b)$ such that the union of the paths in the fixed-endpoint
causal homotopy class of $\gamma|_{[v_0,v_1]}$ contains an open set of
infinite $h$-four-volume. The paths exhibiting this set are piecewise
timelike, allowing pauses. Under every $C^1$ isometric open embedding
of the full collar into a four-manifold with continuous nondegenerate
Lorentzian metric, $\gamma$ has no endpoint at $b$.
\end{proposition}

\begin{proof}
\emph{Two cone estimates.}
Put $y\equiv a\cos\theta$, $z\equiv(r,y)$, $R\equiv|z|=\sqrt\Sigma$,
$D_\theta\equiv B\sin^2\theta$, $T\equiv\partial_t$,
$U_{\rm ax}\equiv aT+\partial_\psi$ and $\tau\equiv dt-a\,d\psi$.
The two squares in~\eqref{eq:carter-metric} give
\begin{align*}
 \Sigma g(T,T)&=-A+a^2D_\theta\longrightarrow-q^2,\\
 \Sigma g(T,U_{\rm ax})&=-Ay^2/a-aD_\theta r^2,\\
 \Sigma g(U_{\rm ax},U_{\rm ax})&=-Ay^4/a^2+D_\theta r^4 .
\end{align*}
The respective perturbations of the three metric entries are bounded by
$C\Sigma$, $C\sqrt{1+a^2}\,\Sigma$ and $C(1+a^2)\Sigma$. Consequently,
on a smaller collar there are constants $c>0$, $C_{TU},C_{UU}\ge0$ with
\begin{equation}\label{eq:volume-orbit-cone}
 k(T,T)\le-c/\Sigma,\qquad |k(T,U_{\rm ax})|\le C_{TU},\qquad |k(U_{\rm ax},U_{\rm ax})|\le C_{UU}\Sigma .
\end{equation}
Choose $c_1>0$ so $2C_{TU}c_1+C_{UU}c_1^2<c$. For $e\in\{1,-1\}$ and
$|w|\le c_1/\Sigma$, the squared norm of $eT+wU_{\rm ax}$ is bounded by
$(-c+2C_{TU}c_1+C_{UU}c_1^2)/\Sigma$. Varying $w$ from zero shows that this
vector is co-directed with $eT$.

For a transverse vector $W$, use $|W|$ in $(r,\theta)$. The Carter
transverse block and the perturbation bound give
$k(W,W)\le L_\perp\Sigma|W|^2$ and $|k(T,W)|\le C\Sigma|W|$.
Fix an inner collar $0<\Sigma\le\sigma_1<\rho/2$ where these bounds hold.
For $W\ne0$ the lift $V_{\rm lift}\equiv W+eH\Sigma|W|T$ satisfies
\[
 k(V_{\rm lift},V_{\rm lift})\le\Sigma|W|^2(L_\perp+2H_{\rm sw}C\sigma_1-cH_{\rm sw}^2),\qquad
 k(eT,V_{\rm lift})\le(C\sigma_1-cH_{\rm sw})|W| .
\]
Take $H_{\rm sw}$ large enough to make both bounds negative. In particular,
\begin{equation}\label{eq:volume-transverse-cone}
 eT+W\ \text{is co-directed timelike whenever}\ H_{\rm sw}\Sigma|W|\le1 .
\end{equation}
Indeed, add $(1-H_{\rm sw}\Sigma|W|)eT$ to the lift, using the convex timelike
cone. For $W=0$ use $eT$ itself. These estimates work in both time
directions for the same metric and for either sign of $a$.
All constants come from the background and the common operator
bound. In particular the estimates hold along a leg whose angle
changes, and along a transverse path at any specified angle.

\emph{Choosing the tips and paying for stationary translation.}
Fix $v_0<b$ and a compact interval of positive length in $(v_0,b)$.
Choose a smooth $\chi$ which rises from zero to one there and is
constant on either side. Write $P_t$ for stationary translation.
For any real $d'$ of sufficiently small absolute value the translated
prefix $P_{-d'\chi(v)}\gamma(v)$ stays timelike in the direction of
$\gamma$. After pulling back by the translation its tangent is
$\dot\gamma-d'\chi' T$. This follows on the interval by compactness
and openness of the timelike cone, and elsewhere by constant
translation. Translations are defined for all real times and preserve
the time orientation by continuity from the identity. Choose $d>0$
so that the entire range $|d'|\le7d$ is admitted and
$d<|a|P_\psi$, where $P_\psi\equiv2\pi/\XiC$.

Choose a later visit $q_{\rm v}\equiv\gamma(v_1)$ of sufficiently small radius
$R>0$. The smallness conditions on $R$ below depend on $d$ and the
cone constants alone. Such visits occur arbitrarily late. Choose $e$
so $eT$ is co-directed with $\dot\gamma(v_1)$, fix a real lift $u_q$ of
its axial coordinate, and put $s_q\equiv t(q_{\rm v})-au_q$. On the angular
lift use $(s,u)=(t-au,u)$, so $T=\partial_s$ and $U_{\rm ax}=\partial_u$.
The coordinate $s$ parametrizes only the paths we now prescribe.
The reference curve may turn in the transverse disk, wind around the
puncture or the axial circle, or leave the inner collar between visits.

On a prefix slot follow $P_{-7e\varsigma d\chi(v)}\gamma(v)$ up to $v_1$,
with $0\le\varsigma\le1$. On an appended slot $0\le b'\le7d$ keep
$z=z(q_{\rm v})$ and $u=u_q$, and set
$s=s_q+e\varsigma(b'-7d)$. The pieces join and the two outer endpoints
are $\gamma(v_0),q_{\rm v}$ for every $\varsigma$. At zero this is the original
segment with a terminal pause, obtained by nondecreasing
reparametrization. At one the last slot is a stationary segment of
duration $7d$. We retain this translated prefix for all further paths.

\emph{The excursions.}
With the two tips and $d$ fixed, choose the transverse disk
$B_R\equiv B((R,0),R/4)$ and the real interval
$I\equiv s_q+e(-4d,-3d)$ of $s$-values. Both are independent of the
displacement and of the point to be visited in the disk.
For a real displacement $m$ set
\[
 r_m\equiv\min\left\{R/2,\sqrt{\frac{c_1d}{2(1+|m|)}}\right\}>0 .
\]
For each $z_*\in B_R$ define the following continuous spatial path
$\eta_{m,z_*}=(z,u)$ on $[0,3d]$. On the circle use a fixed arc from
$z(q_{\rm v})$ to $(R,0)$ of angle at most $\pi$ in absolute value. Use constant
angular speed on the arc and affine parameters on all straight pieces.
\begin{center}
\begin{tabular}{@{}lll@{}}
Time & Transverse position or motion & Lifted axial coordinate\\
\hline
$[0,d/2]$ & chosen arc on $|z|=R$ & $u_q$\\
$[d/2,d]$ & $(R,0)$ to $(r_m,0)$ & $u_q$\\
$[d,2d]$ & $(r_m,0)$ & $u_q$ to $u_q+m$\\
$[2d,5d/2]$ & $(r_m,0)$ to $(R,0)$ & $u_q+m$\\
$[5d/2,3d]$ & $(R,0)$ to $z_*$ & $u_q+m$
\end{tabular}
\end{center}
The arc exists on the full punctured disk, including for a visit on the
negative radial side. The final line segment stays in $r>0$. All these
points have $0<|z|\le5R/4$. The inverse change from $(r,y)$ to
$(r,\theta)$ has bounded derivative here since $a\ne0$ and
$\sin\theta$ stays away from zero. Thus the transverse speeds in
$(r,\theta)$ are at most $K_0R/d$ for one $K_0$ independent of
$m,z_*,q_{\rm v}$. Choose the visit so that $(5R/4)^2\le\sigma_1$ and
$H_{\rm sw}(5R/4)^2K_0R/d<1$. The signed axial speed on the third slot
satisfies $r_m^2|m|/d\le c_1/2$. Both these bounds apply also to the
reversed spatial motions.

For $0\le\alpha\le1$ replace the appended slot by
\begin{equation}\label{eq:volume-class-sweep}
 \begin{split}
 s(b')&=s_q+e(b'-7d),\qquad t(b')=s(b')+a u(b'),\\
 (z,u)(b')&=\eta_{m,z_*}\!\left(\alpha
 \begin{cases}
 b',&0\le b'\le3d,\\
 3d,&3d\le b'\le4d,\\
 7d-b',&4d\le b'\le7d .
 \end{cases}\right)
 \end{split}
\end{equation}
The three pieces coincide at their joins. For $\alpha=0$ this is the
stationary segment just obtained. For $\alpha=1$ the real displacement
$m$ is made at $r_m$, retained during the disk visit, and repaid at
$r_m$ on the return. At every intermediate $\alpha$ both outer endpoints
are fixed, since the spatial argument begins and ends at zero. Clipping
the spatial path scales its velocity by $\alpha$ or $-\alpha$.
On the signed angular leg the physical tangent is $eT+wU_{\rm ax}$ with
$|w|\Sigma\le c_1/2$, also as the leg passes through successive angular
periods. On every transverse leg it is $eT+W$ with $H_{\rm sw}\Sigma|W|<1$,
both at $[u_q]$ and at $[u_q+m]$. Equations~\eqref{eq:volume-orbit-cone}
and~\eqref{eq:volume-transverse-cone} test these tangents against the
metric at the point reached. The stationary pieces follow $eT$. The slot formulas are jointly continuous in $b',\alpha,m,z_*$,
including $m=0$ and collapsed spatial arcs. They agree with the first
stage at its terminal parameter for every $m,z_*$. Projecting $u$
modulo $P_\psi$ gives the required homotopies in the base collar.

Throughout $3d<b'<4d$ the completed path has $z=z_*$,
$u=u_q+m$. Its $s$-values run through $I$ for every $m,z_*$. Thus the union of this
single fixed-tip class contains the image of
\[
 I\times\R\times B_R\longrightarrow\mathcal C_\rho,\qquad
 (s,u,z)\longmapsto(s+au,[u],z).
\]
Coincidence of images implies $z'=z$, $u'-u=nP_\psi$ and
$s'-s=-anP_\psi$. Since $|I|=d<|a|P_\psi$, necessarily $n=0$.
This injective local diffeomorphism embeds the strip as an open set.
In $(t,\psi,r,y)$ stationarity gives the positive continuous
metric density $\omega([u],z)$, periodic in the real angular lift.
The displayed map has Jacobian determinant one. For any closed disk
$D_0\Subset B_R$ of positive area, compactness gives
\[
 \min_{([u],z)\in(\R/P_\psi\Z)\times D_0}\omega([u],z)>0.
\]
Integration over $I\times\R\times D_0$ now gives infinite volume
already on the base.

If $\iota\gamma$ had an endpoint, take $v_0$ with the entire embedded
tail in the inner cube of an endpoint chart satisfying
\eqref{eq:charged-chart-bounds}. For those tips the preceding homotopies
sweep the infinite-volume strip. Lemma~\ref{lem:fixed-tip-volume},
with the identity covering, gives a contradiction.
\end{proof}

\begin{corollary}[Ring endpoints on connected covers]\label{cor:cover-volume}
Let $h\equiv F(g+p)$ on $\mathcal C_\rho$ satisfy the hypotheses of
Proposition~\ref{prop:class-volume}, including the full angular
period of the stationary coefficients. For every connected covering
$\pi:\widehat{\mathcal C}\to\mathcal C_\rho$ equip
$\widehat{\mathcal C}$ with $\widehat h\equiv\pi^*h$. If a $C^1$
timelike curve $\widehat\gamma:[0,b)\to\widehat{\mathcal C}$ in
either time direction satisfies
$\liminf_{v\uparrow b}\Sigma(\pi\widehat\gamma(v))=0$, $b\le\infty$,
it has no endpoint at $b$ in any four-dimensional $C^0$ Lorentzian
extension in the sense of Definition~\ref{def:C0-extension}.
\end{corollary}

\begin{proof}
Choose the first tip with the whole remaining tail in the inner cube of an endpoint chart as in Lemma~\ref{lem:fixed-tip-volume}. Its projection is timelike and has terminal lower limit zero in $\Sigma$. Proposition~\ref{prop:class-volume} gives one later tip for which homotopies from this projected segment sweep an open set of infinite base volume. Lift each homotopy from the original segment. The two tip tracks are constant in discrete fibers, and every point of the swept set occurs in the projection of a lifted slice. Lemma~\ref{lem:fixed-tip-volume} bounds its base volume by that of the compact chart box, a contradiction.
\end{proof}

Corollary~\ref{cor:cover-volume} allows every finite $C$ for endpoint
exclusion on covers of the collar. Its comparison uses the density of
one base metric on every sheet. Multiplying $\pi^*h$ by a positive
continuous function $G$ multiplies the four-volume density by $G^2$.
For a freely chosen $G$ upstairs the equality of the two measures
on each injective piece need no longer hold.

\subsection{Momentum along the stationary field and subsequential ring visits}\label{subsec:mixed-global}

\begin{lemma}[Continuation on a tail separated from the rings]\label{lem:mixed-continuation}
Let $h$ satisfy~\eqref{eq:mixed-class} with its stated hypotheses. On any connected cover, a unit timelike geodesic with a finite proper-time end and positive lower limit of $\Sigma$ at that end continues across it.
\end{lemma}
\begin{proof}
Parametrize toward the finite end $S$ and let $v=\dot\gamma$ be the
velocity of the projection to the base. Choose a terminal interval on
which $\Sigma\ge\delta>0$, decreasing $\delta$ so that $\delta<\rho$.
Since $k=g$ and $F=1$ outside the selected collars, $T$ is globally Killing for $k$ and $\mathcal L_T h=(T\log F)h$. For $P_T\equiv h(T,v)$, metric compatibility and the affinely parametrized geodesic equation give
\begin{equation}\label{eq:mixed-momentum-drift}
 \frac{dP_T}{ds}
 =h(\nabla^h_v T,v)
 =\tfrac12(\mathcal L_T h)(v,v)=-\tfrac12 T\log F .
\end{equation}
The last derivative vanishes on the unchanged exterior. Hence on a tail $[s_0,S)$ as above,
$|P_T|\le P_*\equiv |P_T(s_0)|+B_\delta(S-s_0)/2$, even if the tail visits infinitely many selected blocks.
On every selected collar the inner estimate and the outer bound meet at
$\sigma$, giving $-k(T,T)\ge\eta\equiv\min\{q^2/(4\sigma),\eta_T\}>0$.
In the component frame $(t,\psi,r,\theta)$ define
\[
 Q_T\equiv k+\frac{2\,k(T,\cdot)\otimes k(T,\cdot)}{-k(T,T)} .
\]
The $k$-orthogonal splitting into $\mathrm{span}\{T\}$ and $T^\perp$ shows
that $Q_T$ reverses the sign on the first summand and preserves the
positive definite restriction to the second. In particular
$\det Q_T=-\det k$. On $\delta\le\Sigma<\rho$ we have
$\|k(T,\cdot)\|\le H_\delta$, since the component vector of $T$
has Euclidean length one. Thus every eigenvalue of $Q_T$ is at most
$L_\delta\equiv H_\delta+2H_\delta^2/\eta$. Their product is at least
$d_\delta$, so $Q_T\ge c_\delta I$ with $c_\delta\equiv d_\delta/L_\delta^3$.
This bound is common to all angles and all selected blocks.

Since $k(v,v)=-1/F$ and $k(T,v)=P_T/F$, the estimate on each such annulus is
\begin{equation}\label{eq:stationary-energy-annulus}
 c_\delta F^2|v|^2\le F^2 Q_T(v,v)
     =-F+\frac{2P_T^2}{-k(T,T)}\le \frac{2P_*^2}{\eta}.
\end{equation}
Thus $F|v|\le K_\delta$ for one finite $K_\delta$. On the unchanged buffer $F=1$, so all four coordinate velocities there are bounded. Since $d\Sigma$ has uniformly bounded components on the collars, a common $D_\delta>0$ bounds $|\dot\Sigma|$ on the buffer portion of this tail.
In each changed block $b$ put $K_b\equiv\{0<\Sigma\le\rho/2\}$
and $V_b\equiv\{0<\Sigma<3\rho/4\}$. If a terminal interval misses
all $K_b$, it solves the background geodesic equation there.
Theorem~\ref{thm:KNAdS-completeness} extends the background solution from
data on this interval through $S$. Any background axial momentum used in
that theorem is determined by these data and is conserved along this
background solution. The proof uses the regular polar and disk charts,
an ingoing or outgoing chart at a noncritical horizon, and the bifurcation
chart at a critical simple horizon. It excludes finite arrival at a
critical multiple horizon and escape to radial infinity in finite proper
time. We therefore have limiting position and tangent in the regular
Carter atlas. The smooth $h$-geodesic equation continues the curve
from these data, including at the edge of the support, where the first
jets agree.

Otherwise take a visit to some $K_b$ with remaining proper time less
than $\rho/(4D_\delta)$. A first exit from $V_b$ before $S$ must reach
$\Sigma=3\rho/4$ in this same block. The transverse region is away
from horizons and axes, $\Sigma\ge\delta$, and the block is a component
as in Lemma~\ref{lem:block-components}. Before that first exit take the last crossing of $\Sigma=\rho/2$. Between this crossing and the exit the geodesic is in the unchanged buffer. The crossing therefore costs at least $\rho/(4D_\delta)$ in proper time. This contradicts the time remaining at the visit. Hence the tail stays in $V_b$.

Within this one block write $f=f_{b,\delta}$ and $\mathcal T_b(t)\equiv\int_0^t f(u)\,du$. Equation~\eqref{eq:stationary-energy-annulus} gives $|\dot t|\le K_\delta/F$ throughout the trapped tail, including the portion on which $F=1$. There $f\le1$, and everywhere else on the annulus $f\le F$ by hypothesis. Consequently
\[
 \left|\frac{d}{ds}\mathcal T_b(t(s))\right|
 \le K_\delta \frac{f(t(s))}{F(\gamma(s))}\le K_\delta .
\]
Since $S$ is finite, $\mathcal T_b(t(s))$ stays bounded. Its limits at the two time infinities are $-\infty$ and $+\infty$ by~\eqref{eq:mixed-factor-integrals}, so $|t|\le T_{\max}$ on the tail. Now $F\ge\min_{[-T_{\max},T_{\max}]}f>0$. Equation~\eqref{eq:stationary-energy-annulus} bounds all four velocities there. The angular circle and the closed transverse annulus $\delta\le\Sigma\le3\rho/4$ are compact in this regular block, including both disks. Together with the bounded time range and velocities this puts the tangent lift in a compact subset of the tangent bundle. Lemma~\ref{lem:escape} continues the geodesic.
In either case lift the extended base path from the actual point of the
given lift at any sufficiently late parameter before $S$. Uniqueness
of path lifting recovers that lift up to $S$, and the covering local
isometry makes its continuation a geodesic. Reversing the proper-time
parameter gives the same conclusion at a past end.
\end{proof}

\begin{lemma}[Subsequential visits for the mixed metric]\label{lem:mixed-visits}
Let $h$ satisfy~\eqref{eq:mixed-class} with its stated hypotheses and let $\pi$ be a connected cover. If a $C^1$ timelike curve $\hat\gamma:[0,b)\to(\widehat{\mathcal M},\pi^*h)$ in either time direction satisfies $\liminf_{u\uparrow b}\Sigma(\pi\hat\gamma(u))=0$, its image has no endpoint under any embedding of Definition~\ref{def:C0-extension}.
\end{lemma}
\begin{proof}
Write $\gamma\equiv\pi\hat\gamma$. Lemma~\ref{lem:ring-visits} gives the complete stationary action $P_s$ across all regular Carter charts. It fixes $(r,\theta,\psi)$ on each collar, preserves $k$ globally, and satisfies
\[
 P_s^*h=((F\circ P_s)/F)h.
\]
The multiplier is positive and $P_s$ is joined to the identity, so it preserves the directed cones.

Set $y\equiv a\cos\theta$, $z\equiv(r,y)$ and $U_{\rm ax}\equiv aT+\partial_\psi$. Choose $\sigma_1>0$ and $c_1,H_{\rm sw}>0$ by the cone estimates in Proposition~\ref{prop:class-volume}: $c_1$ is the angular-speed bound in units of $\Sigma^{-1}$ and $H_{\rm sw}$ is chosen using the transverse bound $k(W,W)\le L_\perp\Sigma|W|^2$ in that proof. These are pointwise estimates and therefore apply at every time, without a stationarity assumption on the metric coefficients. Thus $eT+wU_{\rm ax}$ when $|w|\Sigma\le c_1$, and $eT+W$ when $H_{\rm sw}\Sigma|W|\le1$, are timelike in the component of $eT$ for $e=\pm1$ and transverse $W$ in $(r,\theta)$. Take $\sigma_1$ no larger than the $\sigma$ in the mixed-class hypothesis. On $0<\Sigma\le\sigma_1$ the constants are common to every block and angle, since only the common operator bound enters the calculation. Use $p=0$ on unchanged collars.

Suppose $\iota\hat\gamma$ has an endpoint. In a chart $\mathcal U$ about it
satisfying~\eqref{eq:charged-chart-bounds} with coordinate radius $l$,
take $v_0$ so the image tail lies in the concentric cube of radius $l/16$.
On a compact interval in $(v_0,b)$ choose a smooth cutoff $\chi$ rising
from zero to one and constant on either side. Compactness and openness
of the timelike cone give a $d>0$, with $d<|a|P_\psi$,
$P_\psi\equiv2\pi/\XiC$, such that
$\dot\gamma-\xi\chi'T$ is timelike in the direction of $\dot\gamma$
whenever $|\xi|\le7d$. Only now choose a later visit
$q_{\rm v}\equiv\gamma(v_1)$ with $R(q_{\rm v})$ sufficiently small for the excursions
below, where $R(q_{\rm v})\equiv\sqrt{\Sigma(q_{\rm v})}$. Such visits occur arbitrarily late, possibly in different
blocks. Since $A(0)>0$, this visit belongs to a ring block.
Write $R\equiv R(q_{\rm v})$ and choose the sign $e$ for which $eT$ is
co-directed with $\dot\gamma(v_1)$ there. Fix a real lift $u_q$
of its angle, $s_q\equiv t(q_{\rm v})-au_q$, the disk $B_R\equiv B((R,0),R/4)$
in $(r,y)$, and the interval $I\equiv s_q+e(-4d,-3d)$.
Both tips and these sets will serve for every excursion.
First follow $P_{-7e\varsigma d\chi(v)}\gamma(v)$ to $v_1$, then
follow the stationary segment from $P_{-7e\varsigma d}q_{\rm v}$ to $q_{\rm v}$.
For $0\le\varsigma\le1$ the translated tangent pulls back to
$\dot\gamma-7e\varsigma d\chi'T$. Thus this homotopy through timelike
paths with pauses translates the entire intervening prefix, regardless
of its visits to other blocks, axes or horizons.
Keep the prefix at $\varsigma=1$ and apply~\eqref{eq:volume-class-sweep} in the last $7d$ slot. Let $K_0$ be the common bound coefficient for transverse speed $K_0R/d$ in the sweep of Proposition~\ref{prop:class-volume}. At the choice of $q_{\rm v}$ require $(5R/4)^2\le\sigma_1$ and $H_{\rm sw}(5R/4)^2 K_0R/d<1$. For every $m\in\R$ and $z_*\in B_R$, the transverse speed is at most $K_0R/d$ and the angular speed satisfies $r_m^2|m|/d\le c_1/2$. These bounds test each truncated and reversed motion at its actual angle in the chosen block. Each slice goes from $P_{-7ed}q_{\rm v}$ to $q_{\rm v}$ with zero real angular displacement, beginning with the stationary slot.

The completed excursions sweep the strip $S=\{(s+au,[u],z):s\in I,\ u\in\R,\ z\in B_R\}$. It is open and embedded because $|I|<|a|P_\psi$ gives injectivity on the angular lift, and the ring collar embeds in a single component of $\{A\ne0\}$ by Lemma~\ref{lem:block-components}.

Write $\omega_k([u],z)$ for the density of $k$ in $(t,\psi,r,y)$ in the block of $q_{\rm v}$. It is independent of $t$, positive and continuous across the angular seam. Choose a closed disk $D_0\Subset B_R$ of positive Euclidean area and $0<\delta_0\le\min_{D_0}|z|^2$. Compactness gives
\[
 \omega_0\equiv\min_{(\R/P_\psi\Z)\times D_0}\omega_k>0.
\]
On this disk use $f=f_{b,\delta_0}$ for the block of $q_{\rm v}$, or $f\equiv1$ if that block is unchanged. In four dimensions the density of $h$ is $F^2\omega_k$. The shear $t=s+au$ has absolute Jacobian one. Tonelli's theorem and $a\ne0$ give
\begin{align*}
 \operatorname{Vol}_h(S)
 &\ge\omega_0 |D_0|\int_I\int_\R f(s+au)^2\,du\,ds\\
 &=\frac{\omega_0 |D_0|\,|I|}{|a|}\int_\R f(t)^2\,dt=\infty .
\end{align*}
Each real angular line covers both time half-lines for either orientation of the excursion. Only this fixed block and disk enter the density estimate.
For every point of $S$, one of these fixed-endpoint homotopies reaches
it on the middle slot. Their common initial path lifts to the actual
segment of $\hat\gamma$ with its pause, contained in the inner cube.
Lemma~\ref{lem:fixed-tip-volume} applied to the full covering would
give finite $h$-volume to $S$, contrary to the integral above.
\end{proof}

\subsection{The helical action and global inextendibility}\label{subsec:helical-global}

Near a ring the helical flow moves the entire prefix of a timelike path.
Away from the rings its conserved momentum controls the geodesic
velocity on the changed annuli.

\begin{lemma}[The global helical action]\label{lem:helical-action}
For the helical class~\eqref{eq:helical-class}, $Z$ generates a complete one-parameter group of time-orientation-preserving isometries of $h$.
\end{lemma}
\begin{proof}
The real action $P_{b,c}$ of Lemma~\ref{lem:ring-visits} translates $(t,\phi)$ by $(b,\XiC c)$ on each block. Its formulas in the regular axis, disk and horizon coordinates give a complete action on the full extension. In particular the subgroup $H_b\equiv P_{b,\Omega b}$ has generator $T+\Omega\XiC X=Z$.

On a changed collar it fixes $r,\theta$ and the phase
$\psi-\Omega t$ modulo $P_\psi$, and preserves the coordinate
differentials, so $H_b^*k=k$ and $H_b^*F=F$. The subgroup preserves
each block and $\Sigma$. On the buffer and the rest of the unchanged
spacetime it preserves $g$. Hence $H_b^*h=h$ globally.
On each selected collar the timelike field $Z$ is oriented by its
sign on the connected unchanged buffer. This agrees with the
background time orientation there and defines the orientation of $h$
throughout the collar. The isometries $H_{ub}$, $0\le u\le1$, join
the identity to $H_b$, so they preserve the directed cones.
\end{proof}

\begin{proposition}[Ring visits under the helical flow]\label{prop:helical-fixed-tip}
Let $h$ belong to the helical class~\eqref{eq:helical-class}, and let
$\pi:\widehat{\mathcal M}\to\Mcar$ be any connected cover. Suppose
$\widehat\gamma:[0,b)\to\widehat{\mathcal M}$ is $C^1$ timelike for
$\pi^*h$ in either time direction and
$\liminf_{v\uparrow b}\Sigma(\pi\widehat\gamma(v))=0$.
For each $v_0<b$ and arbitrarily late $v_1>v_0$, paths in the
fixed-endpoint causal homotopy class of
$\widehat\gamma|_{[v_0,v_1]}$ project onto a set containing an open
strip of infinite $h$-four-volume. The curve has no endpoint under
an embedding of Definition~\ref{def:C0-extension}.
\end{proposition}

\begin{proof}
Write $\gamma\equiv\pi\widehat\gamma$, $U_{\rm ax}\equiv aT+\partial_\psi$,
$\tau\equiv dt-a\,d\psi$, and put
\[
 \beta_\Omega\equiv\frac{\Omega}{1-a\Omega},\qquad
 Z_0\equiv\frac{Z}{1-a\Omega}=T+\beta_\Omega U_{\rm ax},\qquad
 V_{\rm hel}\equiv2Z_0-T=T+2\beta_\Omega U_{\rm ax}.
\]
Here $\tau(Z_0)=\tau(V_{\rm hel})=1$. By Lemma~\ref{lem:helical-action} the global flow $Q_x$ of $Z_0$ preserves $h$. Fix a compact nontrivial interval $J\subset(v_0,b)$ and a
smooth function $\chi$ increasing from zero to one there, constant on
either side. Compactness in the tangent bundle and openness of the
timelike cone give $d>0$, with $d<|a|P_\psi$, such that
$\dot\gamma-x\chi' Z_0$ is timelike in the direction of $\dot\gamma$
on $J$ for every $|x|\le14d$. Outside $J$ this vector equals
$\dot\gamma$. For each such $x$ the tangent to
$Q_{-x\chi(v)}\gamma(v)$ is
\[
      (dQ_{-x\chi(v)})_{\gamma(v)}
                (\dot\gamma(v)-x\chi'(v)Z_0).
\]
The global, orientation-preserving isometry transports this tangent
through every block met by the prefix, including its horizon crossings.

Choose the inner collar radius in the variable $\Sigma$, $\sigma_1>0$, and the angular and transverse constants $c_1,H_{\rm sw}>0$ by the pointwise estimates in Proposition~\ref{prop:class-volume}, using its transverse bound $k(W,W)\le L_\perp\Sigma|W|^2$. They apply with the common operator bound at all phases, including unchanged blocks with $p=0$. Thus on $0<\Sigma\le\sigma_1$, $eT+wU_{\rm ax}$ for $\Sigma|w|\le c_1$ and $eT+W$ for $H_{\rm sw}\Sigma|W|\le1$ belong to the timelike component of $eT$, $e=\pm1$. Take $\sigma_1$ no larger than the $\sigma$ in the helical-class hypothesis, and shrink it so $2|\beta_\Omega|\sigma_1\le c_1$. Both $eZ_0$ and $eV_{\rm hel}$ then belong to this component.

Now take a visit $q_{\rm v}\equiv\gamma(v_1)$ after $J$, with
$R\equiv\sqrt{\Sigma(q_{\rm v})}$ small as specified below. The terminal
lower limit gives such visits arbitrarily late. Since $A(0)>0$ each
one lies in a full ordinary ring collar. Choose $e$ so that $eT$ is
co-directed with $\dot\gamma(v_1)$ there. Put $z\equiv(r,a\cos\theta)$,
choose a real lift $u_q$ of $\psi(q_{\rm v})$, and fix
\[
 s_q\equiv t(q_{\rm v})-au_q,\qquad B_R\equiv B((R,0),R/4),\qquad
 I\equiv\{s_q+ex:-4d<x<-3d\}.
\]
Both tips, $B_R$, and $I$ are now fixed.

Use three fixed path slots. For $0\le\varsigma\le1$ follow the prefix
$Q_{-14e\varsigma d\chi(v)}\gamma(v)$ up to $v_1$. In real $(t,u)$
coordinates at $z(q_{\rm v})$ join $q_{\rm v}-14e\varsigma d Z_0$ by a straight segment
to $q_{\rm v}-7e\varsigma d T$, then by a stationary segment to $q_{\rm v}$.
The two displacements, in order, are $7e\varsigma d V_{\rm hel}$ and
$7e\varsigma d T$ and sum to $14e\varsigma d Z_0$. Thus both coordinates
are restored before reducing $u$ modulo $P_\psi$. For $\varsigma>0$ the
two segments are co-directed timelike at all the times and phases
traversed. Their component matches the final prefix tangent because
$Q_x$ preserves the orientation and carries $T$ to $T$ in the collar.
At $\varsigma=0$ both segments are pauses. Affine parametrization on
the fixed slots gives a continuous homotopy relative to the two tips,
starting at the reference segment with pauses. A linear homotopy of its
nondecreasing path parameters attaches these pauses to the original
segment while fixing its endpoints.

Keep the prefix and connecting segment fixed at $\varsigma=1$. In the last slot use the sweep~\eqref{eq:volume-class-sweep} for every $m\in\R$ and $z_*\in B_R$. Here $K_0$ is the uniform constant bounding the transverse speeds of the excursions by $K_0R/d$ in Proposition~\ref{prop:class-volume}. At the choice of $q_{\rm v}$ require $(5R/4)^2\le\sigma_1$ and $H_{\rm sw}(5R/4)^2K_0R/d<1$. The transverse tangents $eT+W$ satisfy $H_{\rm sw}\Sigma|W|<1$, and the signed angular tangents $eT+wU_{\rm ax}$ at $r_m$ have $r_m^2|w|\le c_1/2$. Time and phase along a leg are unrestricted in these estimates. The same bounds hold for its truncations and reversals. Each slice restores $7ed$ in $t$ and zero in the real angle.

At $\alpha=1$ and $3d<x<4d$ the paths visit $(z_*,u_q+m)$ over
all $s\in I$. Their union therefore contains the image $S$ of
\[
   I\times\R\times B_R\longrightarrow\Mcar,\qquad
   (s,u,z')\longmapsto (s+au,[u],z').
\]
This is a local diffeomorphism into one embedded block collar.
Coincidence requires $u'-u=nP_\psi$ and $s'-s=-anP_\psi$.
The width $d<|a|P_\psi$ forces $n=0$, so $S$ is an embedded open strip.
On a closed positive-area disk $D_0\Subset B_R$, the volume density of
$h$ in $(t,\psi,r,a\cos\theta)$ is
$F^2\sqrt{|\det k|}/(|a|\sin\theta)$, where the determinant is in
$(t,\psi,r,\theta)$. This positive continuous function depends only
on $z'$ and the phase $[u-\Omega t]$. On $D_0$ times the phase circle
its minimum $m_0$ is positive, also directly by the positive annular
lower bounds on $F$ and $|\det k|$. In an unchanged block use the
background density. The shear has absolute Jacobian one, whence
$\operatorname{Vol}_h(S)\ge m_0 |I|\,|D_0|\int_{\R}du=\infty$.

Lift each of the concatenated homotopies from the actual segment of
$\widehat\gamma$ with its pauses. Both lifted endpoints remain fixed
in discrete fibers, and the union of the projections covers $S$.
If the given lift had an endpoint, one could first choose $v_0$ with
the entire image tail in the inner cube of an endpoint chart satisfying
\eqref{eq:charged-chart-bounds}. Lemma~\ref{lem:fixed-tip-volume}
bounds the volume of $S$ by the finite volume of the compact chart box.
This contradiction applies to the identity cover as well.
\end{proof}

\begin{proposition}[Continuation with helical energy]\label{prop:helical-continuation}
Let $h$ belong to the helical class~\eqref{eq:helical-class}. On every
connected cover, a unit timelike geodesic with a finite proper-time end
and positive lower limit of $\Sigma$ there continues through that end.
\end{proposition}
\begin{proof}
Direct the parameter toward the finite end $S$ and project the geodesic
to $\gamma$ on $\Mcar$. Write $v\equiv\dot\gamma$.
Lemma~\ref{lem:helical-action} and metric compatibility give
\[
 E_Z\equiv-h(Z,v),\qquad
 \dot E_Z=-h(Z,\nabla^h_vv)-\tfrac12(\mathcal L_Zh)(v,v)=0
\]
on the entire interval, including all unchanged blocks and horizons.
Take a tail with $\Sigma\ge\delta>0$, where $\delta<\rho/2$.
On the selected annuli let $H_\delta,d_\delta,m_\delta,\eta_\delta$
be common bounds such that $\|k\|_{\rm op}\le H_\delta$,
$|\det k|\ge d_\delta$, $F\ge m_\delta$ and $-k(Z,Z)\ge\eta_\delta$,
the last three bounds being positive.
In the component frame of~\eqref{eq:mixed-class} put
\[
 Q_Z\equiv k+\frac{2k(Z,\cdot)\otimes k(Z,\cdot)}{-k(Z,Z)},\quad
 L_\delta\equiv H_\delta+
 \frac{2H_\delta^2(1+\Omega^2)}{\eta_\delta},\quad
 c_\delta\equiv d_\delta/L_\delta^3 .
\]
In the $k$-orthogonal decomposition $\R Z\oplus Z^{\perp_k}$ this
form changes the sign on the line and agrees with $k$ on the
complement. Thus $Q_Z$ is positive definite and
$\det Q_Z=|\det k|$. Since $|Z|^2=1+\Omega^2$ in this frame,
each eigenvalue is at most $L_\delta$ and their product is at least
$d_\delta$. It follows that $Q_Z\ge c_\delta I$. On all the selected
annuli the unit-speed and energy identities now give
\begin{equation}\label{eq:helical-energy-bound}
 c_\delta F^2|v|^2\le F^2Q_Z(v,v)
 =-F+\frac{2E_Z^2}{-k(Z,Z)}
 \le\frac{2E_Z^2}{\eta_\delta}.
\end{equation}
As $|d\Sigma|$ is bounded on the collar, this also bounds $|\dot\Sigma|$. Every component of $v$ is bounded there by the same
constant along this geodesic. On the unchanged buffer $F=1$, and
$|d\Sigma|$ in these coordinates is uniformly bounded since
$\Sigma=r^2+a^2\cos^2\theta$. Fix $D_\delta>0$ with
$|\dot\Sigma|\le D_\delta$ there.

In each selected block let $K_b\equiv\{0<\Sigma\le\rho/2\}$ and
$V_b\equiv\{0<\Sigma<3\rho/4\}$. If a terminal interval avoids their
union $\bigcup_b K_b$, it is a unit timelike background geodesic there.
Theorem~\ref{thm:KNAdS-completeness} continues the background solution
from any data on this interval past $S$. Its proof supplies regular
position and tangent at a noncritical horizon crossing in an Eddington
chart, at a critical simple horizon in the bifurcation chart, and
also in the axis and disk charts. It excludes finite arrival at a
critical multiple horizon and escape to radial infinity.
At $S$ use the limiting data in the smooth $h$-geodesic equation.
The metrics have matching first jets on the unchanged side and its
boundary, so this gives an $h$-geodesic continuation.

Otherwise choose a return to some $K_b$ so late that
$S-s<\rho/(4D_\delta)$. An exit from $V_b$ before $S$ must reach
$\Sigma=3\rho/4$ in this same block. Indeed the closed transverse
annulus is interior to a component of $\{A\ne0\}$ and avoids the axes,
and the two disks are regular parts of that block
(Lemma~\ref{lem:block-components}). Between the last crossing of
$\rho/2$ and the first exit, $\Sigma$ increases by $\rho/4$ in the
unchanged buffer. That passage takes at least $\rho/(4D_\delta)$ in
proper time. Thus the tail remains in this $V_b$. By
\eqref{eq:helical-energy-bound} and $F\ge m_\delta$, its time coordinate
stays bounded on the finite interval. The axial circle and the closed
transverse annulus $\delta\le\Sigma\le3\rho/4$ are compact in the
regular block, and all velocity components are bounded. Its tangent
lift has compact closure there, so Lemma~\ref{lem:escape} gives
continuation.

In either case lift the continued base path from the actual lifted
point at a time before $S$. Uniqueness of lifting reproduces the
original geodesic up to $S$, and local isometry extends it as a
geodesic across $S$. The argument with reversed parameter includes
past ends.
\end{proof}

\paragraph{Application of the swept-volume criterion.}
In Lemma~\ref{lem:mixed-visits} and
Proposition~\ref{prop:helical-fixed-tip}, the first tip can be taken
on any terminal interval. A compact part of the following timelike
arc fixes the translation width $d$ before the second tip is chosen
at a sufficiently deep ring visit. For these same tips the homotopies
in~\eqref{eq:volume-class-sweep} sweep the injective strip
$(s,u,z)\mapsto(s+au,[u],z)$, with $u\in\R$.
In the mixed class the annular lower bound gives an integral
proportional to $\int_\R f_{b,\delta}(t)^2\,dt$.
In the helical class compactness of the phase circle supplies a
positive lower bound for the density on a smaller transverse disk.
Both strips have infinite volume in a single visited block.
Proposition~\ref{prop:fixed-tip-obstruction} excludes the endpoint
on every cover by lifting from the actual segment.

The transverse class permits the same volume argument. Indeed, write
$p=k-g_\perp$ on the transverse plane and extend it by zero on orbit
directions. For the coordinate norm of~\eqref{eq:mixed-class},
\[
 |p(v,v)|\le\max\{C-1,1-c\}\,g_\perp(v_\perp,v_\perp)
             \le C'\Sigma |v|^2 .
\]
The common bound follows from $A,B>0$ on the closed transverse disk.
On closed positive annuli, $g_{\rm orb}+k$ has bounded norm and
$|\det(g_{\rm orb}+k)|\ge c^2|\det g|$. Its stationary coefficient
is $g(T,T)\le-q^2/(2\rho)$. Use stationarity of $F$ and the
constant minorant $\min\{1,m_\delta\}$. After decreasing $\sigma$
these bounds verify all the mixed hypotheses. The proof below also
gives the closed-detour argument specific to the transverse class.

\subsection{Proof of global inextendibility}

\begin{proof}[Proof of Theorem~\ref{thm:global-direct}]
Fix a connected cover $\pi:\widehat{\mathcal M}\to\Mcar$ and suppose that $(\widehat{\mathcal M},\pi^*h)$ embeds by $\iota$ as a proper open subset of a target as in Definition~\ref{def:C0-extension}. On the time-orientation double cover of the target, the orientation of the source gives a section over the image. The lifted embedding sends each point $x$ to the pair consisting of $\iota(x)$ and its pushed-forward future cone. Its image is open and relatively closed in the preimage of $\iota(\widehat{\mathcal M})$, as the other choice of orientation gives the complementary open section. The connected component containing the selected section projects onto the connected target by path lifting. It therefore contains a point over the complement of $\iota(\widehat{\mathcal M})$. The component is a connected, Hausdorff, second-countable smooth four-manifold, with the pulled-back continuous Lorentzian metric. The lifted embedding has proper open image, and every boundary point of its image projects outside the original image.

The future cones of the continuous nondegenerate metric, with length function $v\mapsto\sqrt{-\widetilde h(v,v)}$, define a continuous proper Lorentz-Finsler structure. The $C^1$ isometric embedding preserves its cones and lengths. By~\cite[Lemma~2.2 and Theorem~2.3]{MinguzziSuhr}, in one time direction there is a locally maximizing causal curve of finite positive length whose interior lies in the source and whose terminal point belongs to the added boundary. On any sufficiently short interior subarc, the Lorentzian Gauss lemma in a source convex normal neighborhood identifies the maximizer with a causal geodesic up to increasing reparametrization, after deleting pauses. Overlaps give constant causal character on the connected open arc, and its positive length forces timelike character. In proper time this gives a unit timelike geodesic $\hat\gamma:[0,S)\to\widehat{\mathcal M}$, $0<S<\infty$, whose image tends to the added point. Its projection $\gamma\equiv\pi\hat\gamma$ is a unit timelike geodesic of $h$.

Since $\Sigma$ is positive and continuous on the full realization, either every terminal interval contains points with arbitrarily small $\Sigma$, or there exist $s_0<S$ and $\delta>0$ with $\Sigma(\gamma(s))\ge\delta$ for $s_0\le s<S$. In the first alternative choose $s_j\uparrow S$ with $\Sigma(\gamma(s_j))\to0$. The block containing the visit can depend on $j$.

For the helical class~\eqref{eq:helical-class}, Proposition~\ref{prop:helical-fixed-tip} excludes a boundary endpoint in the first alternative. In the second, Proposition~\ref{prop:helical-continuation} continues the same lifted geodesic through $S$. Its image then converges to an interior point, contradicting uniqueness of limits in the Hausdorff target.

For the mixed class, Lemma~\ref{lem:mixed-visits} rules out the first alternative by the four-volume swept out between two interior tips. In the second, Lemma~\ref{lem:mixed-continuation} extends the geodesic on its actual sheet beyond $S$. Its image then has an interior limit at $S$, contradicting uniqueness of limits in the Hausdorff target. Section~\ref{subsec:mixed-incomplete} constructs the axisymmetric mixed member, its angular perturbation and a time-dependent factor preserving the two incomplete geodesics. Section~\ref{subsec:supercritical-global} gives the example above $C_*$.

Now let $h$ belong to~\eqref{eq:transverse-class}. If $\liminf_{s\uparrow S}\Sigma(\gamma(s))=0$, Lemma~\ref{lem:transverse-visits}, applied to the actual metric $\pi^*h$, excludes this endpoint. Otherwise take a tail with $\Sigma\ge\delta>0$. The stationary and axial generators $T$ and $X$ are Killing for $h$ on the entire source. For $v=\dot\gamma$ and $Y=T,X$, the geodesic equation gives
\[
 \frac{d}{ds} h(v,Y)=\tfrac12(\mathcal L_Y h)(v,v)=0.
\]
Write $E\equiv-h(v,T)$ and $L\equiv h(v,X)$. The positive definite form $\mathcal Q_Y$ of~\eqref{eq:positive-momentum-forms} gives, wherever $g(Y,Y)<0$ in a collar,
\begin{equation}\label{eq:split-velocity-coercivity}
 \mathcal Q_Y(h)\ \ge\ F^2\min\{1,c\}\mathcal Q_Y(g),\qquad
 \mathcal Q_Y(h)(v,v)=2h(v,Y)^2+h(Y,Y)\le 2h(v,Y)^2 .
\end{equation}
Indeed \eqref{eq:transverse-class} gives $h(Y,\cdot)=Fg(Y,\cdot)$. After division by $F^2$, the orbit block of $\mathcal Q_Y(h)$ agrees with that of $\mathcal Q_Y(g)$, its transverse block equals $-g(Y,Y)k$, and the mixed block vanishes.
By the charged axial gap choose $0<\sigma<\rho/2$ with $X$ timelike on $0<\Sigma\le\sigma$. Use $Y=X$ on $\delta\le\Sigma\le\sigma$ and $Y=T$ on $\max\{\delta,\sigma\}\le\Sigma\le3\rho/4$, where $T$ is timelike by~\eqref{eq:stationary-ring-limit} and the choice of $\rho$. On each nonempty compact transverse annulus the least eigenvalue of the corresponding $\mathcal Q_Y(g)$ in the frame for $dt,d\phi,dr,d\theta$ is bounded below by a positive constant. This constant works in every copy of the block and at every orbit point. The lower bound for $F$ and~\eqref{eq:split-velocity-coercivity}, with $L$ or $E$, bound all four actual block velocities by a common constant wherever the tail meets a changed collar with $\Sigma\le3\rho/4$. In particular $|\dot\Sigma|\le B_\delta$ there, for some $B_\delta>0$.

In each changed block $b$ put $K_b\equiv\{0<\Sigma\le\rho/2\}$ and $V_b\equiv\{0<\Sigma<3\rho/4\}$. If the tail eventually avoids all $K_b$, it is a background geodesic there. Theorem~\ref{thm:KNAdS-completeness} continues the background initial data beyond $S$ on the full Carter spacetime. Its proof uses the regular ingoing or outgoing chart at a noncritical crossing, the bifurcation chart at a critical simple root, and excludes finite arrival at a critical multiple root. The present metric equals $g$ in all those neighborhoods. Thus the terminal position and velocity of this tail exist in the source. The smooth $h$-geodesic equation continues it through those data, including if they lie at the edge of a changed region.

Otherwise choose a visit to some $K_b$ so late that $S-s<\rho/(4B_\delta)$. To leave $V_b$ the curve would have to reach $\Sigma=3\rho/4$ in that block. Indeed, as long as $\Sigma\le3\rho/4$ the transverse coordinates stay in the interior of its ordinary radial interval away from axes and horizons, and the component of $\{A\ne0\}$ cannot change. Up to the first such exit the velocity bound costs at least $\rho/(4B_\delta)$ in proper time. The remaining curve is therefore in this one $V_b$. Its $t$ coordinate is bounded by the velocity estimate on the finite time interval, $\phi$ lies on the circle, and $\delta\le\Sigma\le3\rho/4$ is transversely compact. The bounded tangent lift has compact closure in the regular block, so Lemma~\ref{lem:escape} continues it across $S$. This buffer version of the excursion argument in Lemma~\ref{lem:modified-continuation} permits arbitrarily many previous excursions and repeated crossings of $\partial K_b$.

Lift the continued projection as an $h$-geodesic from the actual initial point and velocity on the given tail. Path-lifting uniqueness recovers $\hat\gamma$ through every parameter below $S$. The lift then has a point at $S$ in the source cover. Its image in the Hausdorff target would have to equal the added boundary point. This contradiction proves the global conclusion, including the identity cover. The equatorial calculation in Corollary~\ref{cor:polar-incomplete} supplies the incomplete member using only Proposition~\ref{prop:vanishing-factor} and equatorial reflection.
\end{proof}

\subsection{An equatorial geodesic for a rapidly vanishing factor}

\begin{proposition}\label{prop:vanishing-factor}
In one ring block take the changed region to be $\mathcal C_\rho$. There is a smooth stationary, axisymmetric, equatorially symmetric factor equal to $\exp(-1/\Sigma)$ on $0<\Sigma\le\rho/4$ and equal to one outside the changed region. On each radial side the rescaled metric admits an inward equatorial timelike geodesic of finite remaining proper time with $E=1$, $\XiC L=aE$, and $\Sigma\to0$. Every fixed stationary return along this geodesic has length tending to zero. The geodesic and its lifts have no endpoint under the full-collar embeddings of Proposition~\ref{thm:direct-main}.
\end{proposition}
\begin{proof}
Choose a smooth $\zeta:[0,\infty)\to[0,1]$ equal to one on $[0,\rho/4]$ and zero on $[\rho/2,\infty)$. Put $F\equiv\exp[-\zeta(\Sigma)/\Sigma]$ in the chosen block and $F=1$ elsewhere. The cutoff keeps its support of variation away from the block boundaries. Equatorial reflection is an isometry, so uniqueness for the geodesic equation keeps equatorially tangent initial data in its fixed hypersurface.

We specialize the geodesic calculation of Proposition~\ref{prop:shell-sharp}. Dots denote derivatives in $h$-proper time and $E\equiv-h(\dot\gamma,T)$, $L\equiv h(\dot\gamma,\partial_\phi)$ are conserved by the Killing equations. On the equator put $U\equiv\dot t-a\dot\psi$ and $V\equiv a\dot t-(r^2+a^2)\dot\psi$. Then
\[
 E=F(AU-aV)/r^2,\qquad
 \XiC L=F\{aAU-(r^2+a^2)V\}/r^2 .
\]
Setting $E=1$ and $\XiC L=aE$ gives $FV=aE-\XiC L=0$. Thus
\[
 \dot t=\frac{(r^2+a^2)E}{FA},\qquad \dot\psi=\frac{aE}{FA},\qquad
 F^2\dot r^{\,2}=E^2-\frac{A(r)F}{r^2},
\]
where the last identity is unit timelike normalization. Write $r=\varepsilon s$, $\varepsilon=\pm1$, and choose $s_0>0$ with $s_0^2<\rho/4$ so small that $A(\varepsilon s)e^{-1/s^2}/s^2\le1/2$ on $0<s\le s_0$. Take $\dot s=-F^{-1}\sqrt{E^2-A(\varepsilon s)F/s^2}$. These velocities give an actual geodesic. At the chosen momenta and $p_\theta=0$ the reduced Hamiltonian is
\[
 \mathcal H(r,p_r)=\frac{A(r)p_r^2-E^2r^4/A(r)}{2Fr^2}.
\]
Here $p_r=Fr^2\dot r/A$ and $\partial_{p_r}\mathcal H=\dot r\ne0$. Differentiating $\mathcal H(r,p_r(r))=-1/2$ yields $\dot p_r=-\partial_r\mathcal H$. The orbit equations integrate on every compact subinterval of $(0,s_0]$. The remaining proper time is
\[
 \int_0^{s_0}\frac{e^{-1/s^2}}{\sqrt{E^2-A(\varepsilon s)e^{-1/s^2}/s^2}}\,ds
 \le\sqrt2\int_0^{s_0}e^{-1/s^2}\,ds<\infty .
\]
Since $\Sigma=s^2$, the stationary segment of coordinate duration $d$ has length $d\sqrt{-Fg(T,T)}$. Thus for every $d>0$,
\[
 L_d(\gamma)=\frac{d}{s}\sqrt{A(\varepsilon s)-a^2}\,e^{-1/(2s^2)}
          \longrightarrow0.
\]
The square root tends to $\sqrt{q^2}$. Proposition~\ref{thm:direct-main} applies to this timelike approach and to each lift with the pulled-back metric.
\end{proof}

\begin{corollary}[An incomplete deformation with narrower cones]\label{cor:polar-incomplete}
Use the block $b_0$, the cutoff $\zeta$ and the factor $F_*$ of~\eqref{eq:global-exponential}. For $\beta\ge0$ define, in the selected collar,
\begin{equation}\label{eq:polar-incomplete}
 h_\beta\equiv F_*\left(g+\beta\zeta(\Sigma)\frac{\Sigma}{B(\theta)}\,d\theta^2\right),
\end{equation}
and take $h_\beta=g$ elsewhere. For $\beta>0$ the metric is nonconformal to $g$ and has strictly narrower cones throughout $0<\Sigma\le\rho/4$ in $b_0$. Each radial side of this ring admits an inward unit timelike geodesic with $E=1$, $\XiC L=aE$ and finite remaining proper time. The same branches lift from every point above their initial data. For every $\beta\ge0$, $h_\beta$ and its pullback to each connected cover are $C^0$-inextendible.
\end{corollary}
\begin{proof}
The multiplier of the polar coefficient inside the parentheses is $1+\beta\zeta(\Sigma)$. It equals $1+\beta$ in the inner collar, a neighborhood of the equator on both radial sides for sufficiently small $|r|$. The radial and orbit coefficients inside the parentheses are those of $g$. Thus $g_\perp\le k\le(1+\beta)g_\perp$. Both changes vanish on $\Sigma\ge\rho/2$, so the formula glues smoothly through the buffer. On $\Sigma\ge\delta>0$ one has $F_*\ge e^{-1/\delta}$. Theorem~\ref{thm:global-direct} gives inextendibility for all the indicated pullbacks, including $\beta=0$.

For $\beta>0$ the added square is nonnegative and the orbit form fixes the possible conformal ratio at $F_*$. Wherever $\zeta>0$ the polar coefficient rules out that ratio. Thus every $h_\beta$-causal vector is $g$-causal, and null vectors with $d\theta=0$ retain their common null directions. Strict narrowing means proper inclusion of the causal cones at a point. To verify the inclusion is proper, put
\[
 W(u)\equiv T+u\sqrt{\frac{-g(T,T)}{g_{\theta\theta}}}\,\partial_\theta.
\]
For $(1+\beta\zeta)^{-1/2}<u<1$ this vector is $g$-timelike and $h_\beta$-spacelike. The inequality holds at points arbitrarily close to the ring.

Equatorial reflection preserves all coefficients and the added polar square. Uniqueness for the geodesic equation makes its fixed equator totally geodesic. On equatorial tangents $d\theta=0$, and the induced metric is
\[
 F_*\left[-\frac{A}{r^2}(dt-a\,d\psi)^2
       +\frac{r^2}{A}\,dr^2
       +\frac{1}{r^2}\big(a\,dt-(r^2+a^2)d\psi\big)^2\right],
 \qquad \psi=\phi/\XiC .
\]
It agrees with the equatorial restriction of $F_*g$ and is Lorentzian for $r\ne0$ in the collar. Hence the actual geodesics of Proposition~\ref{prop:vanishing-factor}, with their original proper-time parameters and Killing momenta, remain geodesics of $h_\beta$. Indeed, with $r=\varepsilon s$, $\varepsilon=\pm1$, $E=1$ and $\XiC L=aE$, the inward equation on $0<s^2\le\rho/4$ is
\[
 F_*\dot s=-\sqrt{1-A(\varepsilon s)e^{-1/s^2}/s^2}.
\]
Since $A(0)=a^2+q^2$, we can choose $s_0>0$ so that the radicand is at least $1/2$ on $(0,s_0]$ on both sides. The remaining proper time is at most $\sqrt2\int_0^{s_0}e^{-1/s^2}\,ds$. Path lifting and local isometry preserve the geodesic and its proper time. A continuation of any lift at this finite end would give a source point at which $\Sigma\circ\pi=0$, contrary to ring deletion.
\end{proof}

\subsection{An incomplete mixed example with a time-dependent conformal factor}
\label{subsec:mixed-incomplete}

In the block of~\eqref{eq:global-exponential} let $d\equiv\mu/2$,
where $0<\mu<C_*$. Choose $0<\sigma<\rho/4$ and a smooth
$0\le\chi\le1$ equal to one on $[0,\sigma/2]$ and zero from
$\sigma$ onwards. For a real constant $\eta$ put
\[
 \begin{split}
 p_\eta &\equiv \chi(\Sigma)\Sigma
   \bigl[d(dt+dr)^2+\eta\cos^2\theta\cos(\XiC\psi)\,dr^2\bigr],\\
 k_\eta &\equiv g+p_\eta,\qquad h_\eta\equiv F_* k_\eta
 \end{split}
\]
on the collar and use the background elsewhere. The second term is
periodic with period $2\pi/\XiC$ in $\psi$ and is smooth across each
regular disk. Its support avoids the axes, the horizons and the outer
buffer. The norm satisfies
$\|p_\eta\|_{\rm op}\le(\mu+|\eta|)\chi(\Sigma)\Sigma$ because
$|dt+dr|^2=2$. Take $|\eta|$ small enough that
$|\eta|\sup_{\Sigma\le\rho} A(r)<1/2$ and $\mu+|\eta|<C_*$,
and choose $\sigma$ with $(\mu+|\eta|)\sigma^2\le q^2/4$.

Adding the signed radial term alone leaves the radial coefficient at
least $\Sigma/(2A)$, the polar coefficient positive, and the Lorentzian
orbit block orthogonal to those two directions. The nonnegative term
$d\chi\Sigma(dt+dr)^2$ thus preserves a spacelike three-plane.
By~\eqref{eq:stationary-ring-limit} the field $T$ is still timelike
on the support, so $k_\eta$ is nondegenerate of index one.
On $\sigma\le\Sigma<\rho$ we have $k_\eta=g$ and
$-g(T,T)\ge q^2/(2\rho)$. For $\delta\le\Sigma\le\rho$,
compactness in $(r,\theta,[\psi])$ gives a finite upper matrix
bound and a positive lower bound for $|\det k_\eta|$, while
$F_*\ge e^{-1/\delta}$. These estimates are uniform in the angle.
The only changed block is the one chosen above.

On the inner collar $(h_\eta)_{tr}=F_*d\Sigma>0$. If $\eta\ne0$,
choose any off-equatorial point there with $\psi=0$. Since
$(h_\eta)_{rr}>0$ and $(h_\eta)_{tt}<0$, there is a real $\nu_T$
for which $N_0\equiv\partial_r+\nu_T T$ is null at this point.
The background half-rotation $\psi\mapsto\psi+\pi/\XiC$ preserves
the components of $N_0$. At the rotated point the squared norm of its
image is $-2F_*\eta\Sigma\cos^2\theta\ne0$. Such points occur
arbitrarily close to the deleted ring.

Consider the planes orthogonal to the background group orbits.
Their defining equations involve only the orbit block and its mixed
columns, both independent of $\eta$. In the inner collar
the orbit-orthogonal polar vector is $\partial_\theta$. Subtract
$U^t\partial_t+U^\psi\partial_\psi$ from $\partial_r$ to obtain the
orbit-orthogonal radial lift. If $G_0$ denotes the background orbit
matrix, then
\[
 V\equiv\Sigma(G_0^{-1})^{tt}
     =\frac{a^2\sin^2\theta}{B(\theta)}-\frac{(r^2+a^2)^2}{A(r)},
 \qquad U^t=\frac{dV}{1+dV}.
\]
Indeed the orbit update and its mixed column are
$d\Sigma\,e_te_t^{\mathsf T}$ and $d\Sigma\,e_t$ in the coordinate
basis, where $e_t=(1,0)^{\mathsf T}$.
The denominator is positive close to the ring since
$V\to a^2q^2/A_0$. Now $\partial_\theta V=
2a^2\XiC\sin\theta\cos\theta/B(\theta)^2$. Off the equator near the
ring the bracket of the two lifts has a nonzero vertical component and
is entirely tangent to the orbit. Thus the orbit-orthogonal planes
fail the Frobenius condition there.

To construct the two geodesics, first take $\eta=0$.
Equatorial reflection is an isometry of $h_0$, so its fixed equator
is totally geodesic by uniqueness. Work at $r^2<\sigma/2$ there,
where $F\equiv F_*=e^{-1/r^2}$. Seek a solution to the equatorial
Hamilton equations with $(p_t,p_\psi)^{\mathsf T}=\ell\equiv
(-1,a)^{\mathsf T}$. These two prescribed constant components satisfy
their momentum equations since the equatorial Hamiltonian of $h_0$
is independent of $t$ and $\psi$. Write $w\equiv r^2+a^2$ and set
\[
 b\equiv d r^2,\qquad
 D\equiv1+b(G_0^{-1})^{tt}=1+d(a^2-w^2/A),\qquad
 G\equiv G_0+b e_te_t^{\mathsf T}.
\]
Inverting the equatorial Carter squares gives
$(G_0^{-1})^{tt}=(a^2-w^2/A)/r^2$,
$G_0^{-1}\ell=(w/A,a/A)^{\mathsf T}$ and
$\ell^{\mathsf T}G_0^{-1}\ell=-r^2/A$.
The rank-one inverse formula consequently gives
\[
 \ell^{\mathsf T}G^{-1}\ell=-\frac{r^2(1+d a^2)}{AD},\qquad
 b e_t^{\mathsf T}G^{-1}\ell=\frac{bw}{AD},\qquad
 S_r\equiv\frac{r^2}{A}+b-b^2 (G^{-1})^{tt}
       =r^2\left(\frac1A+\frac dD\right).
\]
Here $S_r$ is the radial Schur complement on the equator. For the
canonical radial momentum $p_r$ the reduced geodesic Hamiltonian is
\[
 2F\mathcal H=\ell^{\mathsf T}G^{-1}\ell+
               \frac{(p_r-bw/(AD))^2}{S_r}.
\]
In proper time, $\dot r=(p_r-bw/(AD))/(F S_r)$. The level
$\mathcal H=-1/2$ gives
\begin{equation}\label{eq:mixed-inward}
 F^2\dot r^{\,2}=
 J(r),\qquad J(r)\equiv\frac{1+d a^2-A D F/r^2}{D+d A}.
\end{equation}
As $r\to0$ from either side, $D\to D_0\equiv1+d a^2q^2/A_0>0$
and $J(r)\to (1+d a^2)/(D_0+d A_0)>0$.
Write $r=\varepsilon s$, $\varepsilon\in\{-1,1\}$, and choose $s_0$
with $s_0^2<\sigma/2$ so that $J\ge j>0$ on both sides.
The branch $\dot s=-\sqrt{J(\varepsilon s)}/F$ is realized by the
smooth momentum $p_r=bw/(AD)+F S_r\dot r$ for $0<s\le s_0$.
It satisfies the radial Hamilton equations. Differentiating
$\mathcal H(r,p_r(r))=-1/2$ uses
$\partial_{p_r}\mathcal H=\dot r\ne0$ and gives
$\dot p_r=-\partial_r\mathcal H$. The two orbit equations are
\[
 (\dot t,\dot\psi)^{\mathsf T}
 =G^{-1}(\ell/F-b e_t\dot r).
\]
Their coefficients are smooth on each compact radial subinterval, so
integration gives the geodesic throughout $0<s\le s_0$.
Its remaining proper time is at most
$j^{-1/2}\int_0^{s_0}e^{-1/s^2}\,ds<\infty$.
Along the whole equator $h_\eta-h_0$ and all its first
coordinate derivatives vanish. Indeed the coefficient
$F_*\eta\chi(\Sigma)\Sigma\cos^2\theta\cos(\XiC\psi)$ contains
a double zero in the polar direction. Thus both metrics have the same
Christoffel symbols along each of these geodesics, and their proper
time parametrizations solve the full $h_\eta$ geodesic equation.
Every lift has the same finite proper time by local isometry. Any
continuation at that end would project to a point with $\Sigma=0$,
which is absent from the full spacetime.

The same two geodesics occur for a time-dependent conformal factor.
Indeed, write $r=\varepsilon s$ on either inward branch. Since
$F_*\dot r=-\varepsilon\sqrt{J(r)}$, the orbit equation gives
\[
 \frac{dt}{dr}
 =-\varepsilon\frac{r^2+a^2}{A D\sqrt{J(r)}}-\frac{D-1}{D}.
\]
Here $e_t^{\mathsf T}G^{-1}\ell=(r^2+a^2)/(AD)$ and
$b(G^{-1})^{tt}=(D-1)/D$. The right-hand side stays bounded as
$r\to0$ from either side because $A(0)>0$, $D_0>0$ and $J\ge j$.
Thus $t$ has a finite limit on each branch. Choose $R>0$ so that the
closures of both time ranges lie in $(-R,R)$.

Fix $0<\alpha\le1/2$. Let $0\le\xi_R\le1$ be a smooth function
vanishing on $[-R,R]$ and equal to one for $|t|\ge R+1$. Set
\[
 W(t)\equiv\exp\bigl[-(\alpha/2)\xi_R(t)\log(1+t^2)\bigr],
 \qquad F\equiv F_* W(t)^{\chi(\Sigma)},\qquad h\equiv F k_\eta
\]
in the chosen block and use $g$ elsewhere. The function $W$ is positive,
at most one, and has bounded logarithmic derivative. The cutoff gives
smooth agreement with the background before the outer buffer. On
$\delta\le\Sigma<\rho$ we have
\[
 |T\log F|\le \| (\log W)'\|_\infty,\qquad
 F\ge e^{-1/\delta} W(t).
\]
The last function and its square have divergent integrals at both ends
since $W(t)=(1+t^2)^{-\alpha/2}$ for $|t|\ge R+1$.
For each fixed spatial point with $\chi(\Sigma)>0$, $F\to0$ at both
time ends. In fact the convergence is uniform on any closed positive
subannulus on which $\inf\chi>0$. On the open slab $|t|<R$ the metric
equals $h_\eta$, so the same two proper-time geodesics and their lifts
are incomplete. At points with $\chi>0$ and $W'\ne0$ we have
$\mathcal L_T h=\chi(W'/W)h\ne0$. The cones remain stationary and, for
$\eta\ne0$, vary under the background rotations. This construction
prescribes metrics and imposes no Einstein-Maxwell evolution equations.

\subsection{A helical metric with bounded proper time}
\label{subsec:supercritical-global}

A single closed one-form bounds the proper time of every causal path
in each fixed-endpoint homotopy class in the inner collar. We first
construct the stationary seed, then vary its radial coefficient along
a helical phase. Choose $c>C_*$ and one ring block. In the coordinates
of~\eqref{eq:mixed-class} put
\[
 \kappa\equiv(1+a^2)c,\qquad \eta\equiv(a\,dt+d\psi)/(1+a^2),
 \qquad k_0\equiv g+\kappa\Sigma\,\eta\otimes\eta,\qquad
 \tau_0\equiv dt-a\,d\psi .
\]

Set $U\equiv aT+\partial_\psi$, $y\equiv a\cos\theta$ and
$D_\theta\equiv B\sin^2\theta$. Since $\eta(U)=1$, the orbit squares
in~\eqref{eq:carter-metric} give
\begin{equation}\label{eq:supercritical-orbit-margin}
 \frac{k_0(U,U)}{\Sigma}=\kappa-\frac{A}{a^2}
       \left(\frac{y^2}{\Sigma}\right)^2+
       D_\theta\left(\frac{r^2}{\Sigma}\right)^2
 \ \ge\ \kappa-\frac{A}{a^2}.
\end{equation}

Here $\kappa>A(0)/a^2$, so the last expression is positive on a
sufficiently small collar.
The forms $d\psi$ in different angular lifts agree. Choose $s>0$
with $2s<\rho/2$ and $cs^2\le q^2/4$. Shrink $s$ until, on
$0<\Sigma<2s$, $k_0(T,T)\le-q^2/(4\Sigma)$ and
$k_0(aT+\partial_\psi,aT+\partial_\psi)>0$.
These bounds follow uniformly in the transverse angle from
\eqref{eq:stationary-ring-limit} and~\eqref{eq:supercritical-orbit-margin}. Thus $\ker\tau_0$ is spacelike there, with positive
transverse block orthogonal to $aT+\partial_\psi$. Set
$F_0\equiv-k_0^{-1}(\tau_0,\tau_0)>0$ there.
Choose a smooth function $0\le j\le1$ of $\Sigma$ equal to one
for $\Sigma\le s$ and zero for $\Sigma\ge 3s/2$. On
$0<\Sigma<2s$ define
\[
 p\equiv j\kappa\Sigma\,\eta\otimes\eta,\qquad
 F\equiv\exp(j\log F_0),\qquad h\equiv F(g+p).
\]
Use $(F,p)=(1,0)$ on the rest of the realization. The formulas agree
on an open overlap, including both regular disk components. All changes
are supported in the selected collar, in $\{\Sigma\le3s/2\}$ below the unchanged buffer. The nonnegative update preserves positivity on every
$g$-spacelike three-plane. Also $(g+p)(T,T)\le k_0(T,T)$ in the
transition. Thus $g+p$ has index one and is nondegenerate, and the
choice of the sign of $T$ agrees with the background across the buffer.
On the collar $\|p\|_{\rm op}=jc\Sigma$, with equality to $c\Sigma$
throughout $0<\Sigma\le s$. On $s\le\Sigma<\rho$ one has
$(g+p)(T,T)\le-q^2/(4\rho)$ by the estimate just obtained and
\eqref{eq:stationary-ring-limit}. On every closed transverse annulus
away from the ring the coefficients extend smoothly to its outer
edge, $F>0$ and $|\det(g+p)|>0$. Compactness gives the required
annular bounds. Theorem~\ref{thm:global-direct} applies to this metric
and to its pullback to every connected cover.

For this seed $h^{-1}(\tau_0,\tau_0)=-1$ on $\Sigma<s$.
The same identity persists under the following deformation.
\begin{proposition}[A helical example with bounded proper time in each collar class]
\label{prop:helical-example}
For every $c>C_*$ and all sufficiently small nonzero $\Omega$ there is a
smooth metric on the full spacetime with $Z=T+\Omega\partial_\psi$
Killing and $\|k-g\|_{\rm op}=c\Sigma$ on one full inner collar.
Each of the two separate one-parameter groups changes its cones. This metric and its pullbacks to all
connected covers are $C^0$-inextendible. On the inner collar the
proper-time supremum is finite in every fixed-endpoint causal homotopy
class, also after pullback to every connected cover of the collar.
\end{proposition}
\begin{proof}
Use the strictly supercritical seed $k_0=g+\kappa\Sigma\,\eta^2$,
the radius $s$, the cutoff $j$ and the function
$F_0=-k_0^{-1}(\tau,\tau)$ just constructed,
where $\tau\equiv dt-a\,d\psi$. Thus $j=1$ on $\Sigma\le s$ and
$j=0$ on $\Sigma\ge3s/2$. In the chosen block set
\[
 k_j\equiv g+j\kappa\Sigma\,\eta^2,\qquad
 w\equiv\cos\bigl(\XiC(\psi-\Omega t)\bigr),\qquad
 k\equiv k_j+\varepsilon j\Sigma w\,dr^2 .
\]
Set $F=\exp(j\log F_0)$ on $0<\Sigma<2s$ in the chosen block and $F=1$ elsewhere.
For $\Sigma\ge2s$ and outside the selected collar take $k=g$, and put $h\equiv Fk$ on the full
realization. The cosine has period $2\pi/\XiC$ in the phase.
The formulas are smooth across both regular disks and agree with the
background on an open neighborhood of the buffer. Each coefficient in
the collar is invariant under the simultaneous translations
$(t,\psi)\mapsto(t+u,\psi+\Omega u)$.

Take $A_{\max}\equiv\max_{|r|\le\sqrt\rho} A(r)$ and
$0<|\varepsilon|<\min\{c,(2 A_{\max})^{-1}\}$. The orbit block is
the Lorentzian orbit block of $k_j$. The orthogonal transverse block is
diagonal, with entries $\Sigma(A^{-1}+\varepsilon j w)\ge\Sigma/(2A)$
and $\Sigma/B>0$. The two perturbations act in orthogonal Euclidean
component directions and their operator norms are $jc\Sigma$ and
$|\varepsilon j w|\Sigma$. Thus $k$ has index one and
$\|k-g\|_{\rm op}=jc\Sigma$. In particular
\[
 |\det k|=(1+\varepsilon j A w)|\det k_j|\ge\tfrac12|\det k_j|.
\]
The rescaled orbit coefficients $\Sigma(k_j)_{AB}$, for
$A,B\in\{t,\psi\}$, extend continuously to the closed transverse
disk, including its center, by~\eqref{eq:carter-metric}.
The cutoff estimates above
give $\Sigma k_j(T,T)\le-q^2/4$ throughout. By compactness, for all
sufficiently small $|\Omega|$ with $|a\Omega|<1/2$ we have
$\Sigma k(Z,Z)=\Sigma k_j(Z,Z)\le-q^2/8$ there. On each closed
positive annulus, compactness in $(r,\theta,\psi-\Omega t)$ modulo
the phase period bounds $F$ above and below by positive constants,
bounds $\|k\|_{\rm op}$ above, and gives a positive lower bound for
$|\det k|$. Thus Theorem~\ref{thm:global-direct} applies to this
single base metric and its pullbacks.

At an inner point with phase zero the vector $N\equiv T+b\partial_r$,
where
\[
 b^2\equiv\frac{-k_0(T,T)}{\Sigma(A^{-1}+\varepsilon)},
\]
is null. A pure rotation by $\pi/\XiC$ or a pure time translation by
$\pi/(\XiC\Omega)$ carries it to the same coordinate vector at a point where the phase cosine is $-1$. Its squared $k$-norm there is
$-2\varepsilon\Sigma b^2\ne0$. This detects the change of cones at
arbitrarily small radii on both radial sides.

On the entire inner collar the inverse orbit block agrees with that
of $k_0$. Since $F=F_0$ there, we obtain
\[
 h^{-1}(\tau,\tau)=F_0^{-1}k_0^{-1}(\tau,\tau)=-1 .
\]
For any co-directed causal curve $\alpha$, reverse Cauchy-Schwarz
and the constant sign of $\tau(\dot\alpha)$ away from pauses give
$L_h(\alpha)\le|\int_\alpha\tau|$. The angular one-form $d\psi$ is
globally defined on the collar, so $d\tau=0$. A primitive on the
universal cover evaluates the integral by the lifted endpoints, which
are constant in a fixed-endpoint homotopy. The same argument applies
to the pullback one-form on any connected cover of the collar.
For instance, the curves $t=v$, $r=\pm(r_0-v)$, $\theta=\pi/2$,
$\psi$ constant, $0\le v<r_0$, are timelike for small $r_0>0$
since $k_0(T,T)\le-q^2/(4r^2)$ and $k_{rr}=O(r^2)$.
Their segments have proper time bounded by their elapsed coordinate
time all the way to the deleted ring.
\end{proof}

\subsection{An ultrastatic core at a charged ring}
\label{subsec:ultrastatic-ring}

Choose one ring block and a full collar as in
Section~\ref{subsec:global-classes}. Put $y\equiv a\cos\theta$,
$R\equiv(r^2+y^2)^{1/2}$ and
$\alpha\equiv\arg(r+iy)\in\R/(2\pi\Z)$.
The axial coordinate $\psi=\phi/\XiC$ has period $P_\psi=2\pi/\XiC$.
Fix $0<R_0<\min\{1,\sqrt\rho/4\}$. On $0<R\le R_0$ prescribe
\begin{equation}\label{eq:ultrastatic-core}
 h_0\equiv-dt^2+H_0,\qquad
 H_0\equiv dR^2+R^2d\alpha^2+R^{-4}d\psi^2 .
\end{equation}
Here $d\alpha$ and $d\psi$ denote the global angular one-forms. The
coordinate $t$ is single valued on the whole core.

For definiteness, let $e(s)=\exp(-1/s)$ for $s>0$ and $e(s)=0$
otherwise, and $S(s)\equiv e(s)/(e(s)+e(1-s))$.
On the collar write $g=-V^2(dt+\beta)^2+G_{\rm sp}$, with
$V^2=-g(T,T)>0$, $\beta=-V^{-2}g(T,\cdot)-dt$ and $G_{\rm sp}$ positive
definite on the spatial coordinates. With $c\equiv S(R/R_0-1)$ set
\[
 h\equiv-\bigl(1-c+cV^2\bigr)(dt+c\beta)^2+(1-c)H_0+cG_{\rm sp}.
\]
The spatial form is positive definite and $T$ is timelike. For
$R\ge2R_0$ the formula gives $g$, so it extends by $g$ throughout the
Carter spacetime with its time orientation. All expressions are smooth
on the punctured transverse disk, including at $r=0$, $y\ne0$.
The parameters are those of Theorem~\ref{thm:global-direct}.

This metric lies outside each class in that theorem. In
\eqref{eq:transverse-class} the orbit form retains the timelike axial
circles near the ring. In both~\eqref{eq:mixed-class}
and~\eqref{eq:helical-class}, \eqref{eq:intro-axial-ring-limit} gives
a negative term of order $R^{-2}$ in $g(X,X)$, whereas $p(X,X)=O(R^2)$.
A positive factor preserves its sign. Hence every sufficiently small
full collar in those ends contains a closed timelike curve. The core
of~\eqref{eq:ultrastatic-core} admits the temporal function $t$.
This distinction of the marked ends persists under diffeomorphism and
positive conformal rescaling.

\begin{proposition}[A globally inextendible metric with an ultrastatic ring core]
\label{prop:expanding-circle}
The metric $h$ above and its pullback to every connected cover are
$C^0$-inextendible. In the core the equatorial line
$R=-t/16$, $t<0$, $\alpha=\psi=0$, parametrized by proper time,
is a timelike geodesic incomplete at $R=0$. The same holds for its
reflection in $t$ and for every lift of either line. For every sufficiently
late pair $p,q$ on either ring approach, the proper time of every curve
in the fixed-endpoint directed causal homotopy class of the intervening
segment is at most $|t(q)-t(p)|$, including homotopies in the full
spacetime or its cover.
\end{proposition}

\begin{proof}\emph{The geodesic and its fixed-endpoint classes.}
In the core $\nabla_{\partial_t}\partial_t=
\nabla_{\partial_t}\partial_R=\nabla_{\partial_R}\partial_R=0$,
as follows from~\eqref{eq:ultrastatic-core}. Along the line,
$d\tau=\sqrt{255}\,|dt|/16$. The missing edge is reached in finite
proper time and $\Sigma=R^2\to0$ precludes an interior limit, also on
a cover.

Order $p,q$ toward the deleted edge, with $R(p)<R_0/18$. Consider a
directed causal homotopy in the full source starting at the intervening
segment. The parameters for which the entire slice stays in the chosen
open core $R<R_0$ form an open set by compactness of the parameter
interval of a slice. On each such slice $t$ is monotone and
$|dR|\le |dt|$. Its radius is bounded throughout by
\[
 R(p)+|t(q)-t(p)|\le 17R(p)<R_0 .
\]
A limit slice stays in the closure of the core within the source, whose
only boundary there is the regular shell $R=R_0$. Continuity of $\Sigma$
excludes this shell by the same bound. The parameter set is thus closed
and is the whole interval. Throughout each slice
$\sqrt{-h(\dot\gamma,\dot\gamma)}\le|\dot t|$ almost everywhere.
Integration gives the asserted bound, including locally Lipschitz
causal slices. Projection gives the identical bound on a cover.
For example, the tips $R=L,L/2$ give the bound $8L$.

\paragraph{Ring visits for the deformed metric.}
Let $\widehat\gamma:[0,b)\to\widehat{\mathcal M}$ be a $C^1$
timelike curve on a connected cover, in either direction, with
$\liminf_{v\uparrow b}\Sigma(\pi\widehat\gamma(v))=0$. Write
$\gamma=\pi\widehat\gamma$. We give the construction on an arbitrary
tail, before taking any lift. The stationary translations $P_x$ of
Lemma~\ref{lem:ring-visits} are defined on the whole Carter spacetime.
They preserve this $h$ and its time orientation, including on portions
of the curve outside the selected block.

Fix $v_0<b$ and a compact interval of positive length in $(v_0,b)$.
Let $\chi$ rise smoothly from zero to one on this interval and be
constant on either side. Choose $d>0$, with $d<|a|P_\psi$, so that
$\dot\gamma-x\chi'T$ is timelike in the component of $\dot\gamma$
for every $|x|\le7d$. Compactness on the support of $\chi'$ and
openness of the timelike cones give this choice. At any later ring
visit $q_{\rm v}=\gamma(v_1)$ of sufficiently small $R$ write $e=\pm1$ for
the sign for which $eT$ is co-directed there. For $0\le\varsigma\le1$,
translate the prefix by $P_{-e\varsigma \ell_t\chi(v)}$ and append the
stationary segment from $P_{-e\varsigma \ell_t}q_{\rm v}$ to $q_{\rm v}$, where
$0<\ell_t\le7d$. Its initial slice is the actual segment with a terminal
pause. The translated tangent is the image of
$\dot\gamma-e\varsigma \ell_t\chi'T$. The two endpoints are fixed
throughout. All motions in the added slot take place in the block of
the visit.

If arbitrarily small visits occur in unchanged ring blocks, use
$\ell_t=7d$ and the paths~\eqref{eq:volume-class-sweep} in any one such
block at sufficiently small $R$. All coefficients in that slot are
the background coefficients. The embedded strip has infinite volume
by the computation in Proposition~\ref{prop:class-volume}.
The prefix just constructed supplies the homotopy from the actual
path, regardless of which blocks it traverses.

Otherwise take arbitrarily late visits in the changed block with
$R=R(q_{\rm v})<\min\{R_0,d/8\}$. Use $\ell_t=4d$. At radius $R$ take real
angular increments $\Delta_\alpha,\Delta_\psi$ with
\[
 |\Delta_\alpha|<1/4,\qquad |\Delta_\psi|<w,\qquad
 w\equiv\min\{P_\psi/4,dR^2/8\}.
\]
Choose $0<r_*<R/2$. Make a spatial path $\eta:[0,d]\to\{0<R'\le R\}$
starting at the spatial point of $q_{\rm v}$. In its first half move at
constant angular speeds by $(\Delta_\alpha,\Delta_\psi)$ with radius fixed. In its second
half move affinely to radius $r_*$ holding the new angles fixed. In
the metric $H_0$ of~\eqref{eq:ultrastatic-core} the speed on the
first half is bounded by
$2(R|\Delta_\alpha|+R^{-2}|\Delta_\psi|)/d<1/2$, and on the second by $2R/d<1/4$.
Replace the appended slot at $\varsigma=1$ by paths with time
$t=t(q_{\rm v})+e(u-4d)$, $0\le u\le4d$, and spatial part
\[
   \eta\bigl(\nu\min\{u,d,4d-u\}\bigr),\qquad 0\le\nu\le1 .
\]
These paths are co-directed timelike, restore both real angular
coordinates and have the same two endpoints for all $\nu$.
At $\nu=0$ this is the stationary segment. At $\nu=1$ the path
stays at its chosen spatial target for $d<u<3d$.

For these two fixed tips the union contains the product of the time
interval $t(q_{\rm v})+e(-3d,-d)$ with
\[
 (0,R/2)\times(\alpha(q_{\rm v})-1/4,\alpha(q_{\rm v})+1/4)
              \times(\psi(q_{\rm v})-w,\psi(q_{\rm v})+w)
\]
in $(R',\alpha,\psi)$. Both angular intervals embed in their circles.
The density in these coordinates is $1/R'$.
The part with $\varepsilon<R'<R/2$ thus has volume
$2dw\log(R/(2\varepsilon))$, arbitrarily large with both tips
and both angular intervals fixed. Proposition~\ref{prop:fixed-tip-obstruction},
applied to the lift from the actual reference segment, excludes an
endpoint in either case. In particular the pairs furnished by this
argument on the late radial geodesic also obey its full-class
proper-time estimate.

\paragraph{Continuation and global inextendibility.}
Suppose a connected cover with the pullback of $h$ has a continuous
Lorentzian extension. The boundary-access argument in the proof of
Theorem~\ref{thm:global-direct} supplies an endpoint of a unit timelike
geodesic with finite remaining proper time. Its projection is a unit
timelike geodesic of $h$. The ring-visit argument disposes of the case
of zero terminal lower limit of $\Sigma$. Otherwise choose a terminal
interval on which $R=\sqrt\Sigma\ge\delta>0$, reducing $\delta$
below $R_0$. Stationarity on the whole source gives a conserved
$P=h(T,\dot\gamma)$. On the compact spatial annulus
$\delta\le R\le3R_0$ of the selected block, $T$ is timelike,
the coefficients are independent of $t$, and
\[
 Q_T\equiv h+2h(T,\cdot)^2/[-h(T,T)]
\]
is positive definite. Its smallest eigenvalue in the frame dual to
$(dt,dR,d\alpha,d\psi)$ has a positive lower bound there, as does
$-h(T,T)$. The identity
$Q_T(\dot\gamma,\dot\gamma)=-1+2P^2/[-h(T,T)]$
bounds all four velocity components, in particular $|\dot R|\le D$
with $D>0$.

If a tail avoids the selected region $R\le2R_0$, it follows a
background geodesic. Theorem~\ref{thm:KNAdS-completeness} gives its
terminal data in the regular Carter atlas, and the smooth $h$-equation
continues it from those data. Otherwise choose a visit there with
remaining proper time less than $R_0/D$. A first exit through $R=3R_0$
would spend at least $R_0/D$ crossing the regular buffer. There is no
other exit from the closed transverse annulus in this block, which is
away from axes and horizons and contains its regular disk points.
The tail stays in this block. Bounded $\dot t$ on a finite interval
bounds $t$. The spatial annulus, the angle circles and the velocity
bounds now put the tangent lift in a compact subset of the regular
tangent bundle. Lemma~\ref{lem:escape} continues the base geodesic.
In both cases lift the continuation from an actual point of the
given lifted geodesic before the terminal parameter. Uniqueness of
lifting gives an interior endpoint for that same lift, incompatible
with its boundary limit in a Hausdorff extension. This proves
Proposition~\ref{prop:expanding-circle} for the identity cover and
for every connected cover.
\end{proof}

\paragraph{Stationary perturbations of the core.}
On the same spatial core let $N>0$, $\beta$ and $H$ be a smooth
function, one-form and Riemannian metric, respectively, independent of
$t$. They may depend on both angles. Replace $h_0$ by
\begin{equation}\label{eq:stationary-core-bounds}
 h_1\equiv -N^2(dt+\beta)^2+H,\qquad
 \tfrac34\le N\le\tfrac54,\quad |\beta|_{H_0}\le\tfrac18,\quad
 \tfrac34 H_0\le H\le\tfrac54 H_0 .
\end{equation}
Require $(N,\beta,H)=(1,0,H_0)$ for $3R_0/4\le R\le R_0$.
Use the metric of Proposition~\ref{prop:expanding-circle} outside the
core. These conditions give a smooth stationary metric on the full
spacetime, with the same regular buffer. They allow uniform variation
in the displayed norms all the way to the puncture.

\begin{proposition}[Stability under stationary changes of the core]
\label{prop:stationary-core-stability}
Every metric~\eqref{eq:stationary-core-bounds} and its pullback to
every connected cover are $C^0$-inextendible. In either time
direction every $C^1$ timelike curve with terminal $\liminf\Sigma=0$
has no continuous extension endpoint.

Fix the two angles and $t_*$, and approach $R=0$ on either line
$t=t_*\pm16R$. Write $p_L,q_L$ for its points of radii $L,L/2$,
in that order. For every sufficiently small $L>0$, the timelike
homotopy class of this segment sweeps an open set of infinite
four-volume. Every path in its fixed-endpoint directed causal homotopy
class in the full source has proper time at most $16L$. More generally,
on every sufficiently late segment of the same line this supremum is
at most twice the absolute difference of the endpoint times. These assertions
hold for every lift, with the tips of that lift fixed.
\end{proposition}

\begin{proof}
Write a tangent vector as $v=(s,z)$ and put $u\equiv|z|_{H_0}$.
For a causal vector,
\[
 \sqrt{3/4}\,u\le N|s+\beta(z)|\le\tfrac54(|s|+u/8).
\]
Thus $u\le2|s|$ and $\sqrt{-h_1(v,v)}\le 2|s|$. In particular $t$
is temporal in the core. Conversely $s\ne0$ and $u\le|s|/2$ imply
$|z|_H\le\sqrt{5/4}\,|s|/2<(3/4)(15/16)|s|\le N|s+\beta(z)|$.
Such vectors are timelike, directed according to the sign of $s$
relative to $T$. Replacing $dt$ by $dt+\beta$ in the coframe has unit
determinant, so in $(t,R,\alpha,\psi)$ the density satisfies
\[
 \sqrt{|\det h_1|}=N\sqrt{\det H}\ \ge\ (3/4)^{5/2}R^{-1}.
\]

In particular the specified lines are timelike. They approach the
missing ring in finite proper time and have no interior limit since
$\Sigma=R^2\to0$. On a causal slice between $p_L,q_L$ contained in
the open core, time is monotone. Hence $R\le L+2|\Delta t|=17L$.
Take $17L<R_0$. In a fixed-endpoint causal homotopy starting at the
line, containment in the core is open by compactness of each slice.
It is also closed, since the only boundary in the source is the shell
$R=R_0$ and the radius bound excludes it. Integration on each slice
now gives the full-class bound $2|\Delta t|=16L$. Projection proves
it for any such homotopy on a cover. For arbitrary tips $p,q$ ordered
toward the ring, $|\Delta t|\le16R(p)$. The same argument confines
every slice to $R\le33R(p)$ once $33R(p)<R_0$, giving the stated
bound for every late segment.

For the volume assertion use elapsed time $v=|t-t(p_L)|\in[0,8L]$
and put $b=L/2$. Deform the radial segment to one that first moves
from $L$ to $b$ at speed $1/4$ and then waits for $6L$ at $b$.
Linear interpolation of the two radial graphs has speed at most
$1/4$ throughout. Subdivide the waiting interval into three intervals
of length $2L$. In the first, move at radius $b$ through angular
increments $|A|<1/4$, $|B|<w\equiv\min\{P_\psi/4,Lb^2/8\}$
in time $L$, then move radially to $0<r_*<b/2$ in time $L$.
The respective $H_0$-speeds are bounded by
$(b|A|+b^{-2}|B|)/L\le1/4$ and $b/L=1/2$.
Wait there for $2L$, then retrace the spatial path in reverse.
To deform the original waiting slot to this excursion, run each
outward path only to a fraction $\nu\in[0,1]$ of its parameter
interval, wait at that point and reverse, keeping all three time
intervals fixed. Speeds do not increase. All slices are co-directed
timelike and fix the two given tips.

During the middle interval these excursions cover an open time
interval of length $2L$ times the spatial box
$(0,b/2)\times(\alpha(p_L)-1/4,\alpha(p_L)+1/4)
\times(\psi(p_L)-w,\psi(p_L)+w)$. Its two angular intervals embed,
and its four-volume is infinite by the density bound.
On a cover lift the construction from the actual radial segment.
The excursions and their homotopies depend continuously on
$(r_*,A,B)$ in a rectangular parameter domain. Lifting the family
from its common initial tip gives a continuous evaluation map at
each elapsed time in the middle interval. On the box this map is
a section of the covering. Its image is open, projects
diffeomorphically to the box and lies in the swept set of the actual
lift. Both endpoint tracks of each homotopy are constant in discrete
fibers.

For arbitrary ring visits, use the stationary prefix deformation in
Proposition~\ref{prop:expanding-circle}. Its initial slice is the
actual projected segment, and the choice of $d$ uses only timelikeness
on a compact subinterval and the global stationary isometries.
At unchanged visits the same background strip applies. At changed
visits take $R<\min\{R_0,d/8\}$ and use the angular and radial
excursions in that proof. Their $H_0$-speeds are at most $1/2$;
the cone inclusion above preserves every slice, including the
homotopy from the stationary segment. The density lower bound gives
infinite volume on the very same box down to radius zero.
Proposition~\ref{prop:fixed-tip-obstruction} therefore excludes an
endpoint on either time traversal, including for each actual lift.

Finally a putative extension supplies a unit timelike geodesic with
finite remaining proper time by the boundary-access argument of
Theorem~\ref{thm:global-direct}. If its projected tail has
$\liminf\Sigma>0$, use $P=h_1(T,\dot\gamma)$, constant by global
stationarity. On each annulus $\delta\le R\le3R_0$ in the selected
block $T$ is timelike and the coefficients are smooth and independent
of $t$. The positive definite form
$h_1+2h_1(T,\cdot)^2/[-h_1(T,T)]$ therefore has a uniform positive
lower eigenvalue there, and its value on $\dot\gamma$ is
$-1+2P^2/[-h_1(T,T)]$, uniformly bounded. The buffer-crossing and
continuation argument of Proposition~\ref{prop:expanding-circle}
applies because a sufficiently late visit to $R\le2R_0$ leaves
too little proper time to cross out to $3R_0$. The bounded velocity
then confines both position and tangent on the remaining interval. A tail avoiding
$R\le2R_0$ follows the regular background. In either case the
projected geodesic continues and its continuation lifts from the
given geodesic. This contradicts its boundary endpoint.
\end{proof}

For an explicit perturbation let $0\le\chi(R)\le1$ be smooth, equal
to one for $R\le R_0/2$ and zero for $R\ge3R_0/4$. Take
$0<\varepsilon<1/8$ and
\[
 H=H_0,\qquad N=1+\varepsilon\chi\sin^2\alpha,\qquad
 \beta=\varepsilon\chi R^{-2}\sin^4\alpha\,d\psi .
\]
Since $|d\psi|_{H_0}=R^2$, the bounds~\eqref{eq:stationary-core-bounds}
hold. At $\alpha=\pi/2$, $R<R_0/2$, the vector
$T+R^{-1}\partial_\alpha$ is $h_0$-null and $h_1$-timelike, and
$h_1(T,\partial_\psi)\ne0$.
The equatorial rays $\alpha=0,\pi$ on both radial sides remain
incomplete timelike geodesics after constant proper-time
reparametrization, since the first jets there agree with those of $h_0$.
The change of metric cannot be given by a local coordinate change
along either ray. Indeed the two-jet at $\alpha=0,\pi$, $R<R_0/2$,
is that of the static metric $-N^2dt^2+H_0$. The sectional curvatures
of $H_0$ on the $(R,\alpha),(R,\psi),(\alpha,\psi)$ planes are
$0,-6/R^2,2/R^2$, respectively, from the warping functions $R$ and
$R^{-2}$. The only nonzero orthonormal entry of
$\operatorname{Hess}_{H_0}N$ there is $2\varepsilon/R^2$ in the
$\alpha$ direction. For a static metric the additional connection
coefficients are $\Gamma^t_{ti}=N^{-1}\partial_iN$ and
$\Gamma^i_{tt}=N(\nabla_{H_0}N)^i$. Contracting the curvature gives time and spatial Ricci
blocks $N\Delta_{H_0}N$ and
$\operatorname{Ric}_{H_0}-N^{-1}\operatorname{Hess}_{H_0}N$, with
zero mixed block. In the orthonormal frame at these points
$R^2\operatorname{Ric}_{h_1}$ has diagonal
$(2\varepsilon,-6,2-2\varepsilon,-4)$ and full rank. The
ultrastatic metric has its parallel time direction in the Ricci kernel.

\subsection{An expanding circle with time-dependent cones}
\label{subsec:time-dependent-core}

Keep the selected block, $R_0$ and the outer metric of
Proposition~\ref{prop:expanding-circle}. Use the radial cutoff $\chi$ just defined. Thus $\chi=1$ for
$R\le R_0/2$, $\chi=0$ for $R\ge3R_0/4$ and $0\le\chi\le1$.
Fix $\tau_0>0$ and $0<|\varepsilon|<1/8$. On $0<R<R_0$ set
\begin{equation}\label{eq:time-dependent-core}
 \begin{split}
 m(t,R)&\equiv 1+\varepsilon\chi(R)\sin(t/\tau_0),\\
 h&\equiv -dt^2+dR^2+R^2d\alpha^2+m(t,R)R^{-4}d\psi^2 .
 \end{split}
\end{equation}
In particular $1-|\varepsilon|\le m\le1+|\varepsilon|$ and
$|\partial_t m|\le |\varepsilon|/\tau_0$. This changes only the
length of the axial circle. The metric agrees with
\eqref{eq:ultrastatic-core} near the edge of the core and with the
Carter metric for $R\ge2R_0$ in the chosen block and on all other
blocks. The coordinate formulas are smooth across both regular disks.
At $R<R_0/2$ the squared norm of $T+R^2\partial_\psi$ is
$\varepsilon\sin(t/\tau_0)$, so the cones vary at every such radius.

\begin{proposition}[Time-dependent expansion of the axial circle]
\label{prop:time-dependent-core}
Every metric~\eqref{eq:time-dependent-core} on the full realization
and its pullback to every connected cover are $C^0$-inextendible.
For each fixed pair of angles, the lines $t=t_*\pm16R$ in the core
are timelike geodesics after affine proper-time reparametrization.
In either time direction, let $p_L,q_L$ approach the deleted ring on
one such line at radii $L,L/2$, respectively. For every sufficiently
small $L>0$, timelike homotopies of this segment with those two tips
fixed sweep an open set of infinite four-volume. The maximum proper
time in its entire fixed-endpoint directed causal homotopy class is
$\sqrt{255}\,L/2$. More generally, for any sufficiently late pair
$p,q$ on the line, this maximum is $\sqrt{255}\,|t(q)-t(p)|/16$.
These assertions hold in the full source and for the class of every
lift with its own endpoints fixed.
\end{proposition}

\begin{proof}
Write $v=sT+z$, where $z$ is spatial, and put $u=|z|_{H_0}$.
If $s\ne0$ and $u\le |s|/2$, then
\[
 h(v,v)\le -\bigl(1-(1+|\varepsilon|)/4\bigr)s^2<0 .
\]
The direction is that of $sT$. On all causal vectors in the core,
$|dR(v)|\le|dt(v)|$, and $t$ is temporal. The volume density in these
coordinates is $\sqrt m/R\ge\sqrt{1-|\varepsilon|}/R$.
The Christoffel symbols with two lower indices in $\{t,R\}$ vanish
there. Thus the lines are geodesics, and their proper-time element is
$\sqrt{255}\,|dt|/16$. They reach $R=0$ in finite proper time and
cannot have an interior endpoint since $\Sigma\to0$.

\emph{The two measurements on one segment.}
Denote elapsed time on the segment by $v=|t-t(p_L)|\in[0,8L]$,
and write $b=L/2$. During a fixed-endpoint causal homotopy in the
full source, the parameters for which the slice lies in the open core
form an open set containing the initial parameter. On each such slice
$t$ is monotone, so $R\le L+8L$. For $9L<R_0$ this excludes the only
boundary of the core within the source, the regular shell $R=R_0$.
The parameter set is therefore also closed. On every confined slice,
Cauchy-Schwarz gives
\[
 L_h\le\int\sqrt{(|\dot t|-\dot R)(|\dot t|+\dot R)}\,d\lambda
 \le\sqrt{|\Delta t|^2-(\Delta R)^2}=\sqrt{255}\,L/2 .
\]
Here the dot denotes differentiation in the slice parameter $\lambda$. The radial segment
attains equality. For arbitrary tips ordered toward the ring one has
$|\Delta t|=16|\Delta R|\le16R(p)$, so $17R(p)<R_0$ suffices for
the same confinement and equality argument. Projecting an entire causal homotopy proves the
same bound on a cover, with equality on the actual lifted segment.

For the volume, first interpolate the radial graph linearly to one
which reaches $b$ with speed $1/4$ in time $2L$ and then waits.
All intermediate radial speeds are at most $1/4$. Split the wait
into three intervals of length $2L$. Set
$w\equiv\min\{P_\psi/4,Lb^2/8\}>0$. In the first interval let
$\eta:[0,2L]\to\{0<R\le b\}$ move at radius $b$ through real angular
increments $|A|<1/4$, $|B|<w$ in time $L$, then radially to
$0<r_*<b/2$ in time $L$, using affine coordinates on each piece.
Its $H_0$-speeds are bounded by $(b/4+b^{-2}w)/L\le1/4$ and
$b/L=1/2$. For $0\le\nu\le1$, run $\eta$ to parameter
$2\nu L$ at the original speed, wait there until time $6L-2\nu L$
of the slot, and retrace the path. This continuous homotopy begins
at the original wait and fixes both tips. Each slice is timelike by
the preceding margin, at the actual time of each moving or waiting
piece, for either choice of direction.

Taking $\nu=1$ and varying $(r_*,A,B)$ sweeps, during the middle
interval, a product of a time interval of length $2L$ with the box
\[
 (0,b/2)\times(\alpha(p_L)-1/4,\alpha(p_L)+1/4)
           \times(\psi(p_L)-w,\psi(p_L)+w).
\]
Both angular intervals embed. Truncation at $R=\delta<b/2$ has
four-volume at least $2Lw\sqrt{1-|\varepsilon|}\log(b/(2\delta))$.
To see the same open set on a cover, start with the chosen lifted
segment, lift the radial interpolation, then lift the excursion
homotopies. Their common starting point is fixed, and both endpoint
tracks stay in discrete fibers. The family depends continuously on
the three target parameters by the covering homotopy property.
Evaluation in the middle interval consequently gives a continuous
section over this box in spacetime. Its image is open by local
triviality and projects diffeomorphically and isometrically onto the
box. It lies in the swept set of the chosen lift.

\emph{Time dependence in the inner core.}
In fact there is no timelike conformal Killing field on
$\mathbb R\times(0,R_0/2)\times\mathbb T^2$. If one existed, choose
its future orientation and average its translates under the isometric
angular torus. Convexity of the future timelike cones and compactness
give an invariant timelike conformal Killing field. Let $A,B$ be
its $t,R$ components and write $\mathcal L_Kh=2\sigma h$.
The $tt,RR,\alpha\alpha,tR,\psi\psi$ components respectively give
\[
 \partial_t A=\partial_R B=B/R=\sigma,\qquad
 \partial_R A=\partial_t B,\qquad A\,\partial_t m/m=6B/R .
\]
It follows that $B=Rc(t)$ and $Rc''(t)=\partial_R\partial_t A=0$.
At two successive extrema of $m$, the last equation gives $c=0$.
Hence $c$ vanishes identically, and at every time with $\partial_t m\ne0$
we get $A=0$, contradicting timelikeness.

\emph{Translations along a boundary geodesic.}
Suppose a connected cover admits a continuous Lorentzian extension.
The boundary-access argument in the proof of Theorem~\ref{thm:global-direct}
gives, in one of the two time directions, an added endpoint of a unit
timelike geodesic $\widehat\gamma:[0,S)\to\widehat{\mathcal M}$,
$S<\infty$. This applies also to a target without a time orientation,
by taking its time-orientation double cover as in that proof. Write
$\gamma\equiv\pi\widehat\gamma$ and $v\equiv d\gamma/ds$ in proper
time directed toward $S$. The global axial field $Y\equiv\XiC X$ equals
$\partial_\psi$ on the core. Its flow preserves the metric there, in
the interpolation and on the Carter exterior. The geodesic identity
$d h(Y,v)/ds=(\mathcal L_Y h)(v,v)/2$ makes
$J\equiv h(Y,v)$ constant on the entire geodesic.
On the core $J=mR^{-4}\dot\psi$. Consequently, with
$P\equiv h(T,v)$ and
$B\equiv |\varepsilon|R_0^4J^2/[\tau_0(1-|\varepsilon|)^2]$, we have
\begin{equation}\label{eq:periodic-energy-drift}
 \frac{dP}{ds}=\tfrac12(\mathcal L_T h)(v,v)
       =\frac{J^2R^4}{2m^2}\,\partial_t m,
 \qquad |P(s)|\le |P(0)|+BS/2 .
\end{equation}
The displayed derivative formula holds in the core and the derivative
vanishes outside it. The bound is global, including repeated passages
through the modified region.

Let $P_x$ denote the time translation by $x$ in Lemma~\ref{lem:ring-visits}.
It acts on the entire manifold. For $v$ on this geodesic the change
in its squared norm under pushforward by $P_x$ is zero outside
the core. At a core point it is
\begin{equation}\label{eq:periodic-translation-margin}
 \big((P_x)^*h-h\big)(v,v)
 =\big(m(t+x,R)-m(t,R)\big)\frac{J^2R^4}{m(t,R)^2},
 \qquad \left|\big((P_x)^*h-h\big)(v,v)\right|\le B|x|.
\end{equation}
Thus $B|x|<1/2$ preserves a strict timelike margin along the whole
geodesic. The pushed tangent has the original time direction by
continuity in $x$ starting at zero. This estimate replaces
preservation of cones by the stationary translations used in
Proposition~\ref{prop:stationary-core-stability}.

Suppose $\liminf_{s\uparrow S}\Sigma(\gamma(s))=0$. Take a first tip
$s_0$ with the remaining lifted segment in the small inner box of a
boundary chart from Proposition~\ref{prop:fixed-tip-obstruction}.
Choose a smooth cutoff $\zeta$ rising from zero to one on a fixed compact
interval $I\Subset(s_0,S)$ and constant on either side. Choose $d>0$
with $d<|a|P_\psi$ and $7Bd<1/2$. On $I$ decrease $d$ so that, for
every $|x|\le7d$, the tangent
$(P_{x\zeta})_*(v+x\zeta' T)$ stays timelike and co-directed. This
follows by compactness and continuity at $x=0$ for the actual metric
at the translated point. Off $I$ use~\eqref{eq:periodic-translation-margin}.
The choice of $d$ precedes the choice of a deeper visit.

At a later visit $q=\gamma(s_1)$, choose $e=\pm1$ so that $eT$ is
co-directed at $q$. Follow the prefix $P_{-e\lambda b\zeta}\gamma$
and append the $eT$ segment of duration $\lambda b$ to $q$,
$0\le\lambda\le1$. Both tips are fixed and the initial slice is the
actual segment with a terminal pause. For a sufficiently deep visit
in the modified core use $b=4d$ and $R(q)<\min\{R_0,d/8\}$.
The angular and radial excursion in the proof of
Proposition~\ref{prop:expanding-circle} has $H_0$-speed at most $1/2$
at unit absolute time speed, including all its truncations.
The strict cone bound above applies at its actual times. The waiting
interval at its target sweeps a product with fixed positive time
and angular widths and all radii $0<R'<R(q)/2$.
The lower density $\sqrt{1-|\varepsilon|}/R'$ gives infinite volume.
If the deep visits instead occur at unchanged rings, use $b=7d$.
The slot~\eqref{eq:volume-class-sweep} is in an unchanged Carter
collar and sweeps the infinite-volume strip of
Proposition~\ref{prop:class-volume}. Its constants are common to
the copies of the ring block, so successive visits may be in distinct
blocks. These alternatives exhaust sequences with radii tending to
zero. The choice of $e$ permits either traversal in both constructions.
Lift each homotopy from the original lifted segment, with its two
tip tracks constant in discrete fibers. The projection of the swept
set contains the indicated infinite-volume subset, contradicting the
chart bound in Proposition~\ref{prop:fixed-tip-obstruction}.

\emph{Continuation away from the rings.}
Otherwise $R=\sqrt\Sigma\ge\delta>0$ on a terminal interval, with
$\delta<R_0$. In the selected block on $\delta\le R\le3R_0$,
$-h(T,T)$ has a uniform positive lower bound. In the coframe
$(dt,dR,d\alpha,d\psi)$ the positive definite form
\[
 Q_T\equiv h+2 h(T,\cdot)\otimes h(T,\cdot)/[-h(T,T)]
\]
has a uniform positive lower eigenvalue. Indeed, time is periodic in
the coefficients with period $2\pi\tau_0$, and the spatial annulus
with its two angular circles is compact. By~\eqref{eq:periodic-energy-drift},
$Q_T(v,v)=-1+2P^2/[-h(T,T)]$ is bounded there. This bounds all four
velocity components on the annulus, including $|\dot R|\le D$ for
some $D>0$.

If a tail avoids $R\le2R_0$ in the selected block, it is a background
geodesic. Theorem~\ref{thm:KNAdS-completeness} gives terminal position
and velocity in the regular Carter atlas, and the smooth deformed
geodesic equation continues it through those data. Otherwise choose
a visit to this set with less than $R_0/D$ of proper time left.
Reaching the shell $R=3R_0$ requires crossing the buffer from
$2R_0$ to $3R_0$ and takes at least $R_0/D$. This is the only exit
from the outer collar within the source on this tail, since $R\ge\delta$
and the annulus in the marked block is away from axes and horizons.
The bounded $\dot t$ on the remaining finite interval bounds $t$,
so the tangent lift stays in a compact subset of the regular tangent
bundle. Lemma~\ref{lem:escape} gives continuation. In both cases lift
the extended base geodesic starting on the actual lift before $S$.
Uniqueness of path lifting gives an interior limit of
$\widehat\gamma$ at $S$, contradicting the added limit in the
Hausdorff target.
\end{proof}

\appendix

\section{Regular charts and full extensions}
\label{app:regular-charts}
\subsection{The axes and the regular disks}\label{app:axes}

\begin{lemma}[Regular polar charts]\label{lem:axis-regular}
Assume~\eqref{eq:axis-condition}. The metric~\eqref{eq:carter-metric}
extends real analytically and nondegenerately across both components
of the rotation axis. A northern chart is given by
\begin{equation}\label{eq:axis-w}
 w\equiv\sin\theta\,e^{i\phi},\qquad
 \omega\equiv\operatorname{Im}(\bar w\,dw)=\sin^2\theta\,d\phi,
 \qquad
 c\equiv\sqrt{1-\abs w^2}=\cos\theta.
\end{equation}
For the southern chart use $w'=\sin\theta e^{-i\phi}$ and
$c=-\sqrt{1-\abs{w'}^2}$. Along curves in the northern chart,
\begin{equation}\label{eq:w-velocity}
 \abs{\dot w}^2=\cos^2\theta\,\dot\theta^2
 +\sin^2\theta\,\dot\phi^2.
\end{equation}
The two disks $r=0$, $\theta\ne\pi/2$ are analytic subsets of the
block containing $r=0$.
\end{lemma}

\begin{proof}
On the northern cap the identities are
\begin{equation}\label{eq:axis-basic-identities}
 d\theta^2+\sin^2\theta\,d\phi^2=|dw|^2+(dc)^2,
 \qquad \sin^2\theta\,d\phi=\omega .
\end{equation}
On the southern cap the second identity becomes
$\sin^2\theta\,d\phi=-\operatorname{Im}(\overline{w'}\,dw')$.
The mixed orbit term contains $\sin^2\theta$. The functions
$g_{\phi\phi}/\sin^2\theta$ and $g_{\theta\theta}$ both have value
$\varpi^2/\XiC$ on the axis, and their difference is analytic in
$(r,\cos^2\theta)$ and divisible by $\sin^2\theta$.
Thus the polar part extends analytically, with value
$(\varpi^2/\XiC)|dw|^2$ at the pole. The complementary block is
$-A\,dt^2/\varpi^2+\varpi^2dr^2/A$, with determinant $-1$.
Differentiating $w$ gives~\eqref{eq:w-velocity}. The metric is
regular on the disks since $\Sigma=a^2\cos^2\theta>0$ there and
$A(0)>0$.
\end{proof}
\subsection{Existence of full extensions}
\label{app:full-construction}

We glue the charts from Sections~\ref{subsec:horizon-coordinates}
and~\ref{app:axes} to construct a full extension in the sense of
Definition~\ref{def:full-extension}. In general there are several
such extensions.

\begin{lemma}[Separation of degenerate horizon branches]
\label{lem:multiple-branch-separation}
Let $r_{\mathrm h}$ be a zero of $A$ of order $m\ge2$. On one side
of $r_{\mathrm h}$, attach an ingoing and an outgoing chart to the
same block collar by the horizon transition maps. Keep the sectors
on the other side distinct. In the quotient, any point of the
ingoing horizon and any point of the outgoing horizon have disjoint
saturated neighborhoods.
\end{lemma}

\begin{proof}
Write $A=(r-r_{\mathrm h})^mA_h$, with $A_h(r_{\mathrm h})\ne0$.
Integrating the leading term of
$r_*'=(r^2+a^2)/((r-r_{\mathrm h})^mA_h)$ gives $|r_*|\to\infty$
as $r\to r_{\mathrm h}$. Since $v-u=2r_*$, a sequence in the common
collar cannot converge to a finite horizon point in each chart.
If the two horizon points had no disjoint saturated neighborhoods,
nested coordinate balls would give such a sequence.
\end{proof}

Choose disjoint radial collars of the horizons that avoid zero and
all other roots. At a simple root, let $r=f_h(UV)$ on
$|UV|<\epsilon_h$ as in~\eqref{eq:UV-r}, and let
$J_h=f_h((-\epsilon_h,\epsilon_h))$. Take the double-null domain
with all four sectors, both horizon axes and the polar charts,
\begin{equation}\label{eq:simple-star-domain}
 \mathcal S_h\equiv\{(U,V,\theta,\varphi_h):|UV|<\epsilon_h\}.
\end{equation}
At a multiple root use the full ingoing and outgoing domains with
their polar charts, namely
\begin{equation}\label{eq:multiple-star-domains}
 \mathcal S_h^+=\R_v\times(r_{\mathrm h}-\delta_h,r_{\mathrm h}+\delta_h)_r\times\Sph,
 \qquad
 \mathcal S_h^-=\R_u\times(r_{\mathrm h}-\delta_h,r_{\mathrm h}+\delta_h)_r\times\Sph .
\end{equation}
Here $0<\delta_h<|r_{\mathrm h}|$. A \emph{full end collar} is
one block component over $J_h\setminus\{r_{\mathrm h}\}$ or over
$0<|r-r_{\mathrm h}|<\delta_h$, respectively, with unrestricted
Killing coordinate.

\begin{lemma}[Gluing along a tree]\label{lem:tree-gluing}
Let $\{\mathcal B_i\}$ be a countable family of Carter blocks and let
$\{\mathcal H_j\}$ be a countable family of horizon neighborhoods.
At simple roots these are double-null stars, and at multiple roots
they are distinct ingoing and outgoing Eddington stars.
Suppose the following conditions hold.
\begin{enumerate}[label=(\alph*)]
 \item Identify each nonhorizon sector with exactly one full end
 collar of a block by the horizon isometry. Each collar at a simple
 root is used once. A collar at a multiple root is used at most once
 by an ingoing star and at most once by an outgoing star.
 \item Collars at distinct ends of a block are disjoint. Each star
 sector is used once, and each horizon locus belongs only to its star.
 \item The bipartite incidence graph of blocks and stars is a connected
 locally finite tree.
\end{enumerate}
Then the quotient is a connected, Hausdorff, second-countable analytic
spacetime, and its block and star charts form a locally finite atlas.
A choice of time orientation on one block extends uniquely.
\end{lemma}

\begin{proof}
Let $\mathsf X$ be the disjoint union of the pieces. By (a) and (b),
each equivalence class has at most one block representative and at
most one star representative of each admissible kind. On any product
of pieces the relation is a finite union of diagonals, attaching
graphs, their inverses and the composites between ingoing and
outgoing charts. The attaching graphs are closed. In fact, at the
horizon the block coordinate has no limit in the block, and the
other boundary lies outside the star.
Lemma~\ref{lem:multiple-branch-separation} proves closedness for
the composites. Thus the relation is closed in $\mathsf X^2$.

Saturations are open since the attaching maps are homeomorphisms between
open sets. Thus $q$ and $q\times q$ are open, and the quotient has closed
diagonal. The pieces embed as open analytic submanifolds. Their countable
bases give a countable base, and the tree gives connectedness. Disjointness
of the collars gives local finiteness off the horizons. At a horizon only
the star, its finitely many incident blocks and adjoining Eddington stars
meet a sufficiently small neighborhood.

On a block with $A>0$, the field
$X=(r^2+a^2)\partial_t+a\XiC\partial_\phi$ is timelike, since
$g(X,X)=-A\Sig<0$. For $A<0$ the field $\partial_r$ is timelike.
The horizon stars are simply connected because each is the product of
$\Sph$ with a star-shaped double-null domain or an Eddington strip.
The overlaps are connected, so the chosen orientation extends
uniquely along the tree.
\end{proof}
\begin{proposition}[Existence of full Carter extensions]
\label{prop:full-extension-exists}
Under~\eqref{eq:axis-condition} and~\eqref{eq:A-zero-growth},
there is a full Carter extension whose incidence graph is a tree.
This holds also when $A$ has infinitely many real zeros.
\end{proposition}

\begin{proof}
Begin with one block and disjoint end collars. At each end
corresponding to a simple root, attach a new double-null star and
one new block at each of its other three sectors. At an end of
higher multiplicity, attach a new star and one new block for
each ingoing or outgoing branch that has yet to be filled.
Repeat the construction in order of distance from the first block.
Each new star meets one existing block and otherwise only new
blocks, so the incidence graph is a tree. Each block has at most
two radial ends, and each star has at most four sectors. The levels
are consequently finite, and their union is countable and fills
every branch. By Lemma~\ref{lem:tree-gluing}, with axes and disks
completed and rings deleted, the quotient satisfies
Definition~\ref{def:full-extension}.
\end{proof}

\section*{Acknowledgements}
The author thanks his family for their support and encouragement.

\section*{Funding}
Funding was provided by the Indonesian Endowment Fund for Education (LPDP),
on behalf of the Indonesian Ministry of Higher Education, Science and
Technology, through the EQUITY Program
(Contract No. 4298/B3/DT.03.08/2025).

\section*{Data availability}
All results and data are included in this paper.


\end{document}